\documentclass[prd,showpacs,letterpaper,10pt,aps,notitlepage,nofootinbib]{revtex4-2}

\usepackage[utf8]{inputenc}
\usepackage{amsfonts}
\usepackage{amsmath}
\usepackage{graphicx}
\usepackage{hyperref}
\usepackage{placeins}
\usepackage{mathrsfs}
\usepackage{bm}
\usepackage[utf8]{inputenc}
\usepackage{multirow}
\usepackage{slashed}
\usepackage[export]{adjustbox}

\hypersetup{colorlinks, linkcolor = [rgb]{0,0.0,0.75}, citecolor = [rgb]{0,0.0,0.75}, urlcolor = [rgb]{0,0.0,0.75}}

\renewcommand{\hat}{\widehat}
\renewcommand{\tilde}{\widetilde}

\newcommand{\wm}{\phantom{-}}

\newcommand{\cf}[1]{$\bm{#1}$} 
\newcommand{\tfitprocess}[1]{\makebox[0.9\linewidth]{\hspace{20pt}#1\rule[-9pt]{0pt}{0pt}}}
\newcommand{\tfitcolumn}[2]{\makebox[0.3\linewidth]{\hspace{20pt}\small #1,\: $|\mathbf{p}^\prime|^2=#2\,(2\pi/L)^2$}} 
\usepackage{orcidlink}

\begin{document}

\title{Improved \texorpdfstring{$\bm{\Lambda_b \to p}$}{Lambdab to p} and \texorpdfstring{$\bm{\Lambda_b \to \Lambda_c}$}{Lambdab to Lambdac} form factors from lattice QCD \texorpdfstring{\\ }{}and application to \texorpdfstring{$\bm{|V_{ub}/V_{cb}|}$}{|V(ub)/V(cb)|} and \texorpdfstring{$\bm{R(\Lambda_c)}$}{R(Lambdac)}}

\author{Stefan Meinel \orcidlink{0000-0003-1034-1004}}
\affiliation{Department of Physics, University of Arizona, Tucson, AZ 85721, USA}

\date{\today}

\begin{abstract}
I present new lattice-QCD determinations of the $\Lambda_b \to p$ and $\Lambda_b \to \Lambda_c$ vector and axial-vector form factors, based on RBC/UKQCD gauge configurations with 2+1 flavors of domain-wall fermions. Compared to the work published in 2015, the new calculations include three additional ensembles (one with an approximately physical pion mass, one with a finer lattice spacing, and one with another volume) and use only unitary light-quark masses with large $m_\pi L$. Further improvements include a more accurate tuning of the charm and bottom anisotropic clover action parameters, the use of model averaging in the correlation-function-ratio fits, and the use of Gopal-Gubernari $z$-expansion parametrizations with dispersive bounds and asymptotic-behavior constraints. From the LHCb measurement of the ratio of partially integrated $\Lambda_b \to p \mu^-\bar{\nu}_\mu$ and $\Lambda_b \to \Lambda_c \mu^-\bar{\nu}_\mu$ decay rates with an updated normalization branching fraction that includes a new BESIII result, I obtain $|V_{ub}/V_{cb}|=0.0905 \pm 0.0045$, which yields $|V_{ub}|=(3.68\pm 0.22)\times 10^{-3}$ when multiplied by the 2026 Particle Data Group average of $|V_{cb}|$. The Standard-Model prediction of the $\tau$-vs-$\mu$ ratio $R(\Lambda_c)$ using the new form factors is $0.3131\pm0.0085$, which is consistent with the LHCb measurement. The $\Lambda_b \to \Lambda_c$ form factors at zero recoil are also compared to the operator-product expansion, and are found to have central values slightly below the sum-rule bounds, while being consistent with saturating them within the uncertainties.
\end{abstract}

\maketitle

\makeatletter
\def\l@f@section{\vskip 4pt}
\makeatother

\tableofcontents

\FloatBarrier
\section{Introduction}
\FloatBarrier

Measurements of the semileptonic decays $\Lambda_b \to p\ell^-\bar{\nu}_\ell$ and $\Lambda_b \to \Lambda_c\ell^-\bar{\nu}_\ell$, combined with calculations of the relevant form factors, provide valuable information on $|V_{ub}|$, $|V_{cb}|$, and possible beyond-the-Standard-Model contributions in the $b\to u\ell^-\!+\!\text{inv}$ and $b\to c\ell^-\!+\! \text{inv}$ transitions. The LHCb collaboration has measured a ratio of partially integrated $\Lambda_b \to p\mu^-\bar{\nu}_\mu$ and $\Lambda_b \to \Lambda_c\mu^-\bar{\nu}_\mu$ decay rates \cite{LHCb:2015eia}, the shape of the  $\Lambda_b \to \Lambda_c\mu^-\bar{\nu}_\mu$ differential decay rate \cite{LHCb:2017vhq}, and the ratio $R(\Lambda_c)$ of the $\Lambda_b \to \Lambda_c\tau^-\bar{\nu}_\tau$ and $\Lambda_b \to \Lambda_c\mu^-\bar{\nu}_\mu$ decay rates \cite{LHCb:2022piu}. The $\Lambda_b \to p$ and $\Lambda_b \to \Lambda_c$ form factors have been calculated or constrained using a variety of continuum approaches \cite{Hussain:1990mh,Georgi:1990cx,Isgur:1990pm,Mannel:1990vg,Georgi:1990ei,Singleton:1990ye,Wu:1990jg,Efimov:1991qj,Grozin:1992mk,Korner:1992uw,Neubert:1992qq,Cho:1992nw,Grozin:1992td,Guo:1992tt,Jenkins:1992se,Falk:1992ws,Mannel:1992km,Konig:1993ze,Sadzikowski:1993iv,Neubert:1993qj,Holdom:1993yn,Savage:1994ti,Korner:1994jh,Chow:1994ni,Loinaz:1995wz,Hussain:1995xs,Ebert:1995fp,Brahm:1995yq,Boyd:1995tg,Guo:1996eg,Chow:1996xf,Dai:1996xv,Guo:1996jj,Ivanov:1996fj,Chakraverty:1996sb,Boyd:1997kz,Liu:1997ki,Cardarelli:1997sx,Dosch:1997zx,Kondratyuk:1998qx,Chakraverty:1998vd,Huang:1998rq,Ivanov:1998ya,Shih:1998pb,Cardarelli:1998tq,Carvalho:1999ia,Shih:1999yh,Chiang:1999hj,Ivanov:1999bu,Guo:1999ss,Das:2002zs,Huang:2004vf,Albertus:2004wj,Guo:2005qa,Huang:2005mea,Pervin:2005ve,Ebert:2006rp,Ke:2007tg,LeYaouanc:2008pq,Yaouanc:2009xe,Wang:2009yma,Wang:2009hra,Azizi:2009wn,Khodjamirian:2011jp,Jia:2012vt,Hassanabadi:2014kka,Hassanabadi:2014cla,Gutsche:2014zna,Gutsche:2015mxa,Liu:2015kaa,Mannel:2015osa,Faustov:2016pal,Azizi:2018axf,Zhao:2018zcb,Gutsche:2018nks,Chua:2018lfa,Chua:2019yqh,Faustov:2020thr,Becirevic:2020nmb,Thakkar:2020vpv,Zhao:2020mod,Han:2020sag,Li:2021qod,Han:2022srw,Zhang:2022iun,Duan:2022uzm,Huang:2022lfr,Miao:2022bga,Zhang:2022bvl,Zhao:2023yuk,Thakkar:2023gik,Lu:2025gol,Li:2025rsm,Zhou:2026fui,Lih:2026uhh} and lattice QCD \cite{Bowler:1997ej,Gottlieb:2003yb,Detmold:2013nia,Detmold:2015aaa,Datta:2017aue}. Many phenomenological studies of $\Lambda_b \to p\ell^-\bar{\nu}_\ell$, $\Lambda_b \to \Lambda_c\ell^-\bar{\nu}_\ell$, and other processes related to the same form factors have been carried out  \cite{Guberina:1981qz,Rudaz:1990aj,Acker:1990cq,Mannel:1991fg,Grinstein:1991kw,Mannel:1991bs,Korner:1991ph,Bialas:1992ny,Amundson:1992fx,Gronau:1992rn,Mannel:1992ti,Tanaka:1992de,Hioki:1992nq,Hioki:1993as,Hioki:1993kt,Gronau:1993hc,Hioki:1993yr,Konig:1993wz,Datta:1995mv,Cheng:1996cs,Giri:1997te,Ivanov:1997ra,Ivanov:1997hi,Giri:1997pa,Fayyazuddin:1998ap,Lee:1998bj,Guo:1998at,Guo:1998eg,Sinha:1998ad,Datta:1998ex,Mohanta:1998iu,Kaur:1999tr,Kaur:1999ur,Khodja:1999es,Mohanta:1999zs,Mohanta:2000dw,Mohanta:2000uv,Mohanta:2000za,Korner:2000zn,Mohanta:2000nk,Shih:2001ai,Bensalem:2002pz,Bensalem:2002ys,Datta:2003yk,Leibovich:2003tw,Kaur:2006yr,Ramazanov:2008ph,Sharma:2009zzg,Lu:2009cm,Wei:2009np,Zhang:2010jc,Zhang:2013jw,Wang:2013kaq,Woloshyn:2013cev,Hsiao:2014mua,Shivashankara:2015cta,Zhang:2015wba,Dutta:2015ueb,Huber:2016xod,DiSalvo:2016rfi,Li:2016pdv,Celis:2016azn,Datta:2017aue,Alioli:2017ces,Hsiao:2017umx,Mejia-Guisao:2017nzx,Zhu:2018zxb,Bhattacharya:2018kig,Hsiao:2018zqd,Bernlochner:2018kxh,Hu:2018veh,Blanke:2018yud,Bernlochner:2018bfn,Ray:2018hrx,Murgui:2019czp,Yan:2019hpm,Blanke:2019qrx,Wang:2019trs,Moscati:2019unl,Boer:2019zmp,Penalva:2019rgt,Ferrillo:2019owd,Cohen:2019zev,Mu:2019bin,Sahoo:2019hbu,MartinCamalich:2020dfe,Penalva:2020xup,Hu:2020axt,Zhang:2021wjj,Das:2021prm,Groote:2021ayy,Penalva:2021gef,Hsiao:2021tyq,Dekens:2021bro,Penalva:2021wye,Das:2021kzi,He:2021qnc,Penalva:2022vxy,Tang:2022nqm,Becirevic:2022tsj,Bernlochner:2022hyz,Ge:2022xrv,Khan:2022ylv,Becirevic:2022bev,Becirevic:2022cxo,Fedele:2022iib,Ho:2022ipo,Datta:2023mmb,Das:2023gfz,Karmakar:2023rdt,Arslan:2023wgk,Bernlochner:2023jkp,Yasmeen:2024cki,Nandi:2024aia,Sain:2024qhg,Iguro:2024hyk,Eguren:2024oov,DiSalvo:2024amu,Becirevic:2024vwy,Han:2024kgz,Duan:2024ayo,Bhattacharya:2024clv,Duan:2024zjv,Endo:2025fke,Deng:2025hio,Rahmani:2025rmu,Fortuna:2025lrx,Melic:2025tsr,Endo:2025lvy,Endo:2025set,Boubaa:2025zja,Arslan:2025zph,Geng:2025gtd,Arslan:2026jck,Zouhair:2026wwc,Jain:2026vvk,Li:2026zrs,Ziegler:2026kis,Ray:2026tyy,Sahoo:2026jmr,Li:2026szn,Cabibbo:2026pln,Beneito:2026ssg,Geng:2026ypg,Kats:2026qwa}.

The uncertainties in the first determination of $|V_{ub}/V_{cb}|$ from $\Lambda_b \to p\mu^-\bar{\nu}_\mu$ and $\Lambda_b \to \Lambda_c\mu^-\bar{\nu}_\mu$ in 2015 were approximately evenly split between the total experimental uncertainty \cite{LHCb:2015eia,Belle:2013jfq} and the uncertainty from the lattice-QCD calculation of the form factors \cite{Detmold:2015aaa}. Given the continued data taking of the LHC, and given a recent more precise measurement of the $\Lambda_c\to p K^-\pi^+$ normalization branching fraction by BESIII \cite{BESIII:2026qbp}, a higher-precision lattice-QCD calculation of the $\Lambda_b \to p$ and $\Lambda_b \to \Lambda_c$ form factors is timely. Here I present such a new calculation, which supersedes Ref.~\cite{Detmold:2015aaa}. The new calculation uses only unitary light-quark masses with large $m_\pi L$, includes three additional ensembles of lattice gauge configurations (one with an approximately physical pion mass, one with a finer lattice spacing, and one with another volume; see Sec.~\ref{sec:latticeparams} for details), and employs several other improvements. Among them are a more accurate tuning of the charm and bottom anisotropic clover action parameters \cite{Meinel:2023wyg} (already used in Refs.~\cite{Meinel:2020owd,Meinel:2021rbm,Meinel:2021grq,Farrell:2025gis,Farrell:2026swf}), Bayesian model averaging \cite{Jay:2020jkz} over multiple Euclidean-time fit ranges in the extraction of the form factors from correlation-function ratios, discussed in Sec.~\ref{sec:ffextract} (already used in Refs.~\cite{Farrell:2025gis,Farrell:2026swf}), and the implementation of dispersive bounds and asymptotic-behavior constraints in the chiral-continuum-kinematic extrapolations of the form factors. The latter was also previously done in our lattice calculation of the $\Xi_b\to\Xi$ form factors \cite{Farrell:2026swf}, but here I improve further upon the methodology by switching from the quasi-bounded $z$-expansion parametrization  developed in Refs.~\cite{Blake:2022vfl,Flynn:2023qmi} to the strictly bounded Gopal-Gubernari parametrization \cite{Gopal:2024mgb,Gubernari:2026sqc}, which I generalize to the baryon transitions considered here (Sec.~\ref{sec:ccextrap}). With the new form-factor results, I then determine $|V_{ub}/V_{cb}|$ and update the Standard-Model predictions of $R(\Lambda_c)$ and other quantities (Sec.~\ref{sec:dGamma}). In addition, I compare the $\Lambda_b \to \Lambda_c$ form-factor results with zero-recoil sum rules using the operator-product expansion (Sec.~\ref{sec:ZRSR}). Conclusions are given in Sec.~\ref{sec:conclusions}. The appendices contain further details, plots, and tables, including comparisons of the form factors with those obtained using the approach of Ref.~\cite{Farrell:2026swf} for the dispersive bounds (Appendix~\ref{sec:comparison_arcbounded}) and with the 2015 results of Ref.~\cite{Detmold:2015aaa} (Appendix~\ref{sec:comparison_2015}).

\FloatBarrier
\section{Form-factor definitions}
\FloatBarrier

The form-factor definitions used in this work are the same as in Ref.~\cite{Detmold:2015aaa} and are included here for completeness. Denoting the final-state baryon by $X$ ($X=p,\Lambda_c$), the helicity-based definition \cite{Feldmann:2011xf} reads
\begin{eqnarray}
 \nonumber \langle X(p^\prime,s^\prime) | \bar{q} \,\gamma^\mu\, b | \Lambda_b(p,s) \rangle &=&
 \bar{u}_X(p^\prime,s^\prime) \bigg[ f_0(q^2)\: (m_{\Lambda_b}-m_X)\frac{q^\mu}{q^2} \\
 \nonumber && + f_+(q^2) \frac{m_{\Lambda_b}+m_X}{(m_{\Lambda_b} + m_X)^2-q^2}\left( p^\mu + p^{\prime \mu} - (m_{\Lambda_b}^2-m_X^2)\frac{q^\mu}{q^2}  \right) \\
 && + f_\perp(q^2) \left(\gamma^\mu - \frac{2m_X}{(m_{\Lambda_b} + m_X)^2-q^2} p^\mu - \frac{2 m_{\Lambda_b}}{(m_{\Lambda_b} + m_X)^2-q^2} p^{\prime \mu} \right) \bigg] u_{\Lambda_b}(p,s), \\
 \nonumber \langle X(p^\prime,s^\prime) | \bar{q} \,\gamma^\mu\gamma_5\, b | \Lambda_b(p,s) \rangle &=&
 -\bar{u}_X(p^\prime,s^\prime) \:\gamma_5 \bigg[ g_0(q^2)\: (m_{\Lambda_b}+m_X)\frac{q^\mu}{q^2} \\
 \nonumber && + g_+(q^2)\frac{m_{\Lambda_b}-m_X}{(m_{\Lambda_b} - m_X)^2-q^2}\left( p^\mu + p^{\prime \mu} - (m_{\Lambda_b}^2-m_X^2)\frac{q^\mu}{q^2}  \right) \\
 && + g_\perp(q^2) \left(\gamma^\mu + \frac{2m_X}{(m_{\Lambda_b} - m_X)^2-q^2} p^\mu - \frac{2 m_{\Lambda_b}}{(m_{\Lambda_b} - m_X)^2-q^2} p^{\prime \mu} \right) \bigg]  u_{\Lambda_b}(p,s).
\end{eqnarray}
In these expressions, $q=p-p^\prime$ is the four-momentum transfer, whereas $\bar{q}$ is the $\bar{u}$ or $\bar{c}$ quark field. The helicity form factors satisfy the endpoint relations (see also Ref.~\cite{Hiller:2021zth})
\begin{eqnarray}
 f_0(0) &=& f_+(0), \label{eq:FFC1} \\
 g_0(0) &=& g_+(0), \label{eq:FFC2} \\
 g_\perp(q^2_{\rm max}) &=& g_+(q^2_{\rm max}), \label{eq:FFC3}
\end{eqnarray}
where $q^2_{\rm max}=(m_{\Lambda_b}-m_X)^2$. An alternative definition (see, e.g., Ref.~\cite{Gutsche:2014zna}), which decomposes the matrix elements into form factors of the first and second class according to Weinberg's classification \cite{Weinberg:1958ut} and which I refer to as the Weinberg basis, is additionally used in intermediate stages of the analysis:
\begin{eqnarray}
 \langle X(p^\prime,s^\prime) | \bar{q} \,\gamma^\mu\, b | \Lambda_b(p,s) \rangle &=& \bar{u}_X(p^\prime,s^\prime) \left[ f_1^V(q^2)\: \gamma^\mu - \frac{f_2^V(q^2)}{m_{\Lambda_b}} i\sigma^{\mu\nu}q_\nu + \frac{f_3^V(q^2)}{m_{\Lambda_b}} q^\mu \right] u_{\Lambda_b}(p,s),  \label{eq:WeinbergFF1} \\
 \langle X(p^\prime,s^\prime) | \bar{q} \,\gamma^\mu\gamma_5\, b | \Lambda_b(p,s) \rangle &=& \bar{u}_X(p^\prime,s^\prime) \left[ f_1^A(q^2)\: \gamma^\mu - \frac{f_2^A(q^2)}{m_{\Lambda_b}} i\sigma^{\mu\nu}q_\nu + \frac{f_3^A(q^2)}{m_{\Lambda_b}} q^\mu \right]\gamma_5\: u_{\Lambda_b}(p,s),  \label{eq:WeinbergFF2}
\end{eqnarray}
where $\sigma^{\mu\nu}=\frac{i}{2}(\gamma^\mu\gamma^\nu-\gamma^\nu\gamma^\mu)$. The relations between the helicity and Weinberg form factors are given in Ref.~\cite{Detmold:2015aaa}.

\FloatBarrier
\section{\label{sec:latticeparams}Lattice actions and currents}
\FloatBarrier

This work uses six different ensembles of lattice gauge configurations, generated with the Iwasaki gauge action \cite{Iwasaki:1983ck,Iwasaki:1984cj} and $2+1$ flavors of dynamical domain-wall fermions \cite{Kaplan:1992bt,Furman:1994ky,Shamir:1993zy,Brower:2005qw} by the RBC and UKQCD collaborations \cite{RBC-UKQCD:2008mhs,RBC:2010qam,RBC:2014ntl,Boyle:2018knm}. The main parameters and the resulting lattice spacings and pion masses are listed in Table \ref{tab:ensembles}. The valence light quarks are implemented with the same domain-wall action and same mass as the sea quarks. All-mode averaging over multiple source positions on each configuration is used \cite{Blum:2012uh,Shintani:2014vja}, where the sloppy light-quark propagators were computed with conjugate-gradient iteration counts lower than needed for the exact propagators, and low-mode deflation was used for both.

The actions used for the bottom and charm quarks have the form
\begin{equation}
 S_Q = a^4 \!\sum_x \bar{Q} \bigg[ {m_Q} + \gamma_0 \nabla_0 - \frac{a}{2} \nabla^{(2)}_0 + {\nu}\!\sum_{i=1}^3\left(\gamma_i \nabla_i - \frac{a}{2} \nabla^{(2)}_i\right)
- {c_E}  \frac{a}{2}\! \sum_{i=1}^3 \sigma_{0i}F_{0i} - {c_B} \frac{a}{4}\! \sum_{i,\, j=1}^3 \! \sigma_{ij}F_{ij}  \bigg] Q,
\end{equation}
where the derivatives and gluon field-strength tensor are defined as in Ref.~\cite{RBC:2012pds}. By appropriately tuning the parameters $am_Q$, $\nu$, $c_E$, and $c_B$ for each lattice spacing, heavy-quark discretization errors that scale as powers of $am_Q$ can be removed \cite{El-Khadra:1996wdx,Chen:2000ej,Aoki:2001ra,Aoki:2003dg,Christ:2006us,Lin:2006ur}. For the calculation published in 2015 \cite{Detmold:2015aaa}, I used the bottom-quark parameters from Ref.~\cite{RBC:2012pds} (which uses the notation $m_0=m_Q$, $\zeta=\nu$ and $c_P=c_{E}=c_{B}$), which were tuned nonperturbatively using the $B_s^{(*)}$ dispersion relation and hyperfine splitting, and charm-quark parameters from Ref.~\cite{Brown:2014ena}, where the mass and anisotropy were tuned using the charmonium dispersion relation and $c_{E}$, $c_B$ were set to the tadpole-improved tree-level values \cite{Chen:2000ej}. For the calculations in the present work (and for Refs.~\cite{Meinel:2020owd,Meinel:2021rbm,Meinel:2021grq,Farrell:2025gis,Farrell:2026swf}), I used new values of the heavy-quark action parameters, which I tuned nonperturbatively using updated lattice-spacing determinations from RBC/UKQCD \cite{RBC:2014ntl,Boyle:2018knm}, and using the heavy-strange meson dispersion relations and hyperfine splittings for both bottom and charm, as described in detail in Ref.~\cite{Meinel:2023wyg}. The parameters are given in Table \ref{tab:HQparams}.

\begin{table}[h]
 \begin{tabular}{lccccccccccccccccc}
\hline\hline
Label & $N_s^3\times N_t \times N_5$ & $\beta$  & DW action   & $a^{-1}$ [GeV]  &  $am_{u,d}$ & $am_{s}$ &  $m_\pi$ [GeV]  & $N_{\rm ex}$ & $N_{\rm sl}$ \\
\hline
CP     & $48^3\times96\times24$ & $2.13$  & M\"obius & $1.7295(38)$  & $0.00078$  & $0.0362$   & $0.13917(35)$  & $80+78$  & $2560+2496$ \\
C005LV & $32^3\times64\times16$ & $2.13$  & Shamir   & $1.7848(50)$  & $0.005$    & $0.04$     & $0.3398(12)$   & 186 & 5022 \\
C005   & $24^3\times64\times16$ & $2.13$  & Shamir   & $1.7848(50)$  & $0.005$    & $0.04$     & $0.3398(12)$   & 311 & 4976 \\
F004   & $32^3\times64\times16$ & $2.25$  & Shamir   & $2.3833(86)$  & $0.004$    & $0.03$     & $0.3036(14)$   & 251 & 4016 \\
F006   & $32^3\times64\times16$ & $2.25$  & Shamir   & $2.3833(86)$  & $0.006$    & $0.03$     & $0.3607(16)$   & 223 & 3568 \\
F1M    & $48^3\times96\times12$ & $2.31$  & M\"obius & $2.708(10)$   & $0.002144$ & $0.02144$  & $0.2320(10)$   & 226 & 7232 \\
\hline\hline
\end{tabular}
\caption{\label{tab:ensembles}Main properties of the six ensembles of gauge configurations used in this work \cite{RBC-UKQCD:2008mhs,RBC:2010qam,RBC:2014ntl,Boyle:2018knm}, and numbers of exact (ex) and sloppy (sl) correlation-function samples (these samples are combined to obtain an unbiased average with reduced computational cost \cite{Blum:2012uh,Shintani:2014vja}). The lattice-spacing values are taken from Ref.~\cite{RBC:2014ntl}, except for that of the F1M ensemble, which is taken from Ref.~\cite{Boyle:2018knm}. All pion masses are taken from Ref.~\cite{Boyle:2018knm}. In the case of the CP ensemble, the two numbers of each type of sample refer to two different data sets (denoted CP and CPB in the remainder of the paper) from distinct subsets of configurations that use different quark smearing widths in the baryon interpolating fields. }
\end{table}

\begin{table}[h]
\begin{center}
\small
\begin{tabular}{lllllllllllll}
\hline\hline
Ensemble          & \hspace{2ex} & $\wm am_Q^{(c)}$  & \hspace{2ex} & $\nu^{(c)}$    & \hspace{2ex} &  $c_{E,B}^{(c)}$    & \hspace{6ex} & $am_Q^{(b)}$  & \hspace{2ex} & $\nu^{(b)}$    & \hspace{2ex} &  $c_{E,B}^{(b)}$     \\
\hline
  CP            && $\wm0.27514$ && $1.1883$ && $2.0712$ && $8.1476$ && $3.3743$ && $5.3944$  \\[0.2ex]
  C005, C005LV  && $\wm0.15410$ && $1.2004$ && $1.8407$ && $7.3258$ && $3.1918$ && $4.9625$  \\ [0.2ex]
  F004, F006    && $-0.05167$   && $1.1021$ && $1.4483$ && $3.2823$ && $2.0600$ && $2.7960$  \\ [0.2ex]
  F1M           && $-0.05874$   && $1.0941$ && $1.5345$ && $2.3867$ && $1.8323$ && $2.4262$  \\[0.2ex]
\hline\hline
\end{tabular}
\caption{\label{tab:HQparams} Heavy-quark action parameters \cite{Meinel:2023wyg}.}
\end{center}
\end{table}

\begin{table}
\begin{center}
\small
\begin{tabular}{lllllllllll}
\hline\hline
Ensemble          & \hspace{2ex} & $Z_V^{(uu)}$  & \hspace{2ex} & $Z_V^{(cc)}$    & \hspace{2ex} &  $Z_V^{(bb)}$     \\
\hline
  CP            &&  $0.71076(25)$ \cite{RBC:2014ntl}                  &&  $1.40756(17)$   && $9.9128(81)$       \\[0.2ex]
  C005, C005LV  &&  $0.71273(26)$ \cite{RBC:2014ntl}     &&  $1.35761(16)$   && $9.0631(84)$  \\[0.2ex]
  F004, F006    &&  $0.7440(18)$  \cite{RBC:2014ntl}      &&  $1.160978(74)$  && $4.7449(21)$  \\[0.2ex]
  F1M           &&  $0.7639(42)$ \cite{Marshall:2024pfg}   &&  $1.112316(61)$  && $3.7777(23)$  \\[0.2ex]
\hline\hline
\end{tabular}
\caption{\label{tab:ZV} Nonperturbative results for the renormalization factors of the temporal flavor-conserving vector currents.}
\end{center}
\end{table}

\begin{table}
\begin{center}
\begin{tabular}{cllllllll}
\hline\hline
Parameter         & \hspace{2ex}         &  \hspace{1ex} CP    & \hspace{2ex} & \hspace{1ex}  C005, C005LV     & \hspace{2ex} & \hspace{1ex} F004, F006   & \hspace{2ex} & \hspace{1ex} F1M   \\
\hline
 $\rho_{V_0}$      & & $\wm1.027(10)$    & & $\wm1.027(10)$    & & $\wm1.0166(51)$   & & $\wm1.0112(74)$   \\[0.5ex]
 $\rho_{A_0}$      & & $\wm1.027(10)$    & & $\wm1.027(10)$    & & $\wm1.0166(51)$   & & $\wm1.0112(74)$   \\[0.5ex]
 $\rho_{V_i}$      & & $\wm0.9975(11)$   & & $\wm0.9972(11)$   & & $\wm0.9940(18)$   & & $\wm0.9922(25)$   \\[0.5ex]
 $\rho_{A_i}$      & & $\wm0.9975(11)$   & & $\wm0.9972(11)$   & & $\wm0.9940(18)$   & & $\wm0.9922(25)$   \\[0.5ex]
 $c_{V_0}^R$       & & $\wm0.0559(73)$   & & $\wm0.0558(73)$   & & $\wm0.0547(57)$   & & $\wm0.0541(58)$   \\[0.5ex]
 $c_{A_0}^R$       & & $\wm0.0559(73)$   & & $\wm0.0558(73)$   & & $\wm0.0547(57)$   & & $\wm0.0541(58)$   \\[0.5ex]
 $c_{V_0}^L$       & & $-0.0099(39)$     & & $-0.0099(39)$     & & $-0.0095(29)$     & & $-0.0093(29)$     \\[0.5ex]
 $c_{A_0}^L$       & & $-0.0099(39)$     & & $-0.0099(39)$     & & $-0.0095(29)$     & & $-0.0093(29)$     \\[0.5ex]
 $c_{V_i}^R$       & & $\wm0.0485(45)$   & & $\wm0.0485(45)$   & & $\wm0.0480(37)$   & & $\wm0.0477(37)$   \\[0.5ex]
 $c_{A_i}^R$       & & $\wm0.0485(45)$   & & $\wm0.0485(45)$   & & $\wm0.0480(37)$   & & $\wm0.0477(37)$   \\[0.5ex]
 $c_{V_i}^L$       & & $-0.0034(13)$     & & $-0.0033(13)$     & & $-0.00200(61)$    & & $-0.00129(93)$    \\[0.5ex]
 $c_{A_i}^L$       & & $-0.0034(13)$     & & $-0.0033(13)$     & & $-0.00200(61)$    & & $-0.00129(93)$    \\[0.5ex]
 $d_{V_i}^R$       & & $-0.00075(31)$    & & $-0.00079(31)$    & & $-0.00120(37)$    & & $-0.00142(43)$    \\[0.5ex]
 $d_{A_i}^R$       & & $\wm0.00075(31)$  & & $\wm0.00079(31)$  & & $\wm0.00120(37)$  & & $\wm0.00142(43)$  \\[0.5ex]
 $d_{V_i}^L$       & & $\wm0.00192(71)$  & & $\wm0.00180(70)$  & & $\wm0.00047(14)$  & & $-0.00025(74)$    \\[0.5ex]
 $d_{A_i}^L$       & & $-0.00192(71)$    & & $-0.00180(70)$    & & $-0.00047(14)$    & & $\wm0.00025(74)$  \\[0.5ex]
\hline\hline
\end{tabular}\vspace{-2ex}
\end{center}
\caption{\label{tab:Pmatchingfactorsbu} Residual matching factors and $O(a)$-improvement coefficients for the $b\to u$ currents.}
\end{table}

\begin{table}
\begin{center}
\begin{tabular}{cllllllll}
\hline\hline
Parameter         & \hspace{2ex}         &  \hspace{1ex} CP    & \hspace{2ex} & \hspace{1ex}  C005, C005LV     & \hspace{2ex} & \hspace{1ex} F004, F006   & \hspace{2ex} &  \hspace{1ex} F1M   \\
\hline
 $\rho_{V_0}$      & & $\wm0.9793(79)$   & & $\wm0.9798(79)$   & & $\wm0.9848(46)$   & & $\wm0.9875(54)$   \\[0.5ex]
 $\rho_{A_0}$      & & $\wm1.0200(76)$   & & $\wm1.0193(75)$   & & $\wm1.0112(34)$   & & $\wm1.0068(56)$   \\[0.5ex]
 $\rho_{V_i}$      & & $\wm1.0186(72)$   & & $\wm1.0184(72)$   & & $\wm1.0162(49)$   & & $\wm1.0150(51)$   \\[0.5ex]
 $\rho_{A_i}$      & & $\wm0.9863(52)$   & & $\wm0.9866(52)$   & & $\wm0.9896(32)$   & & $\wm0.9912(36)$   \\[0.5ex]
 $c_{V_0}^R$       & & $\wm0.0255(44)$   & & $\wm0.0258(44)$   & & $\wm0.0287(22)$   & & $\wm0.0303(27)$   \\[0.5ex]
 $c_{A_0}^R$       & & $\wm0.03520(81)$  & & $\wm0.03500(79)$  & & $\wm0.03285(93)$  & & $\wm0.0317(15)$   \\[0.5ex]
 $c_{V_0}^L$       & & $-0.0187(14)$     & & $-0.0183(14)$     & & $-0.0135(13)$     & & $-0.0109(29)$     \\[0.5ex]
 $c_{A_0}^L$       & & $-0.02096(70)$    & & $-0.02050(52)$    & & $-0.01550(69)$    & & $-0.0128(28)$     \\[0.5ex]
 $c_{V_i}^R$       & & $\wm0.0321(20)$   & & $\wm0.0319(20)$   & & $\wm0.0305(16)$   & & $\wm0.0297(18)$   \\[0.5ex]
 $c_{A_i}^R$       & & $\wm0.0220(58)$   & & $\wm0.0221(58)$   & & $\wm0.0237(37)$   & & $\wm0.0246(38)$   \\[0.5ex]
 $c_{V_i}^L$       & & $\wm0.009(12)$    & & $\wm0.009(12)$    & & $\wm0.0027(62)$   & & $-0.0006(71)$     \\[0.5ex]
 $c_{A_i}^L$       & & $\wm0.0000(84)$     & & $-0.0002(84)$     & & $-0.0020(48)$     & & $-0.0030(49)$     \\[0.5ex]
 $d_{V_i}^R$       & & $-0.0054(21)$     & & $-0.0055(21)$     & & $-0.0067(20)$     & & $-0.0074(21)$     \\[0.5ex]
 $d_{A_i}^R$       & & $\wm0.0061(23)$   & & $\wm0.0060(23)$   & & $\wm0.0044(13)$   & & $\wm0.0035(16)$   \\[0.5ex]
 $d_{V_i}^L$       & & $-0.0188(70)$     & & $-0.0176(69)$     & & $-0.0043(13)$     & & $\wm0.0029(73)$   \\[0.5ex]
 $d_{A_i}^L$       & & $\wm0.0137(52)$   & & $\wm0.0134(52)$   & & $\wm0.0106(32)$   & & $\wm0.0091(36)$   \\[0.5ex]
\hline\hline
\end{tabular}\vspace{-2ex}
\end{center}
\caption{\label{tab:Pmatchingfactorsbc} Residual matching factors and $O(a)$-improvement coefficients for the $b\to c$ currents.}
\end{table}

As in Ref.~\cite{Detmold:2015aaa}, the renormalized and $O(a)$-improved vector and axial-vector currents have the form
\begin{eqnarray}
 V_0 &=& \sqrt{Z_V^{(qq)} Z_V^{(bb)}} \rho_{V_0} \left[ \bar{q} \gamma_0 b + 2a \left( c^R_{V_0}\, \bar{q} \gamma_0 \gamma_j \overrightarrow{\nabla}_j  b + c^L_{V_0}\, \bar{q} \overleftarrow{\nabla}_j \gamma_0 \gamma_j   b \right)  \right], \label{eq:V0} \\
 A_0 &=& \sqrt{Z_V^{(qq)} Z_V^{(bb)}} \rho_{A_0} \left[ \bar{q} \gamma_0 \gamma_5 b + 2a \left( c^R_{A_0}\, \bar{q} \gamma_0\gamma_5 \gamma_j \overrightarrow{\nabla}_j  b + c^L_{A_0}\, \bar{q} \overleftarrow{\nabla}_j \gamma_0\gamma_5 \gamma_j   b \right)  \right], \\
 V_i &=& \sqrt{Z_V^{(qq)} Z_V^{(bb)}} \rho_{V_i} \left[ \bar{q} \gamma_i b + 2a \left( c^R_{V_i}\, \bar{q} \gamma_i \gamma_j \overrightarrow{\nabla}_j  b + c^L_{V_i}\, \bar{q} \overleftarrow{\nabla}_j \gamma_i \gamma_j   b + d^R_{V_i}\, \bar{q} \overrightarrow{\nabla}_i  b + d^L_{V_i}\, \bar{q} \overleftarrow{\nabla}_i b \right)   \right], \\
 A_i &=& \sqrt{Z_V^{(qq)} Z_V^{(bb)}} \rho_{A_i} \left[ \bar{q} \gamma_i \gamma_5 b + 2a \left( c^R_{A_i}\, \bar{q} \gamma_i\gamma_5 \gamma_j \overrightarrow{\nabla}_j  b + c^L_{A_i}\, \bar{q} \overleftarrow{\nabla}_j \gamma_i\gamma_5 \gamma_j   b + d^R_{A_i}\, \bar{q} \gamma_5 \overrightarrow{\nabla}_i  b + d^L_{A_i}\, \bar{q} \label{eq:Ai} \overleftarrow{\nabla}_i\gamma_5 b \right)   \right],
\end{eqnarray}
where $q=u,c$ and the summation convention is used for the repeated spatial index $j$. This uses the ``mostly nonperturbative'' method \cite{Hashimoto:1999yp,ElKhadra:2001rv}, where $Z_V^{(qq)}$ and $Z_V^{(bb)}$ are the renormalization factors of the temporal flavor-conserving vector currents $\bar{q}\gamma^0 q$ and  $\bar{b}\gamma^0 b$, computed nonperturbatively using charge conservation, and the residual matching coefficients $\rho_\Gamma$ as well as the $O(a)$-improvement coefficients are computed to one loop in lattice perturbation theory \cite{Detmold:2015aaa}.
The values of $Z_V^{(qq)}$ and $Z_V^{(bb)}$ are given in Table \ref{tab:ZV}, where the $Z_V^{(uu)}$ values are from Refs.~\cite{RBC:2014ntl,Marshall:2024pfg}. I determined $Z_V^{(cc)}$ and  $Z_V^{(bb)}$ for the newly tuned heavy-quark parameters from ratios of zero-momentum $D_s$ and $B_s$ two-point and three-point functions (see Fig.~2 in Ref.~\cite{Meinel:2023wyg} for an example).

The values of the perturbative coefficients are given in Tables \ref{tab:Pmatchingfactorsbu} and \ref{tab:Pmatchingfactorsbc}. I took the central values for the C005(LV) and F004, F006 ensembles from Ref.~\cite{Detmold:2015aaa}, but changed the method for estimating the uncertainties to be more conservative. For the C005(LV) and F004, F006  ensembles, the uncertainties now correspond to the change in the central value when changing the strong coupling from a mean-field lattice $\overline{\rm MS}$ coupling $\alpha_{s,{\rm lat}}^{\overline{\rm MS}}(a^{-1})$ to the continuum $\overline{\rm MS}$ coupling $\alpha_{s,{\rm ctm}}^{\overline{\rm MS}}(a^{-1})$ \cite{Flynn:2023nhi}. For the newer CP and F1M ensembles, perturbative results were not available, and the coefficients were obtained through an extrapolation of the values from the C005/C005LV and F004/F006 ensembles, done linearly in the lattice spacing. For F1M, the uncertainties given in the table are the sum (in quadrature) of the F004 uncertainties and the shifts in the central values between F004 and F1M; for CP, the uncertainties given in the table are the sum (in quadrature) of the C005(LV) uncertainties and the shifts in the central values between C005(LV) and CP. Doing the extrapolation of the coefficients quadratically instead of linearly in the lattice spacing changes the values much less than the estimated uncertainties. The minor changes in the heavy-quark action parameters relative to Ref.~\cite{Detmold:2015aaa} are also expected to affect the perturbative coefficients much less than the estimated uncertainties.

\FloatBarrier
\section{\label{sec:ffextract}Extraction of the form factors from correlation functions}
\FloatBarrier

I used baryon interpolating fields of the same form as in Ref.~\cite{Detmold:2015aaa}, with the new smearing parameters listed in Table \ref{tab:smearingparams}, and used the same construction of ratios of products of correlation functions as in Ref.~\cite{Detmold:2015aaa}. Denoting the interpolating field for the final-state baryon as $X_\alpha$ and the source position of the light- and charm-quark propagators as $(x_0,\mathbf{x})$, I computed the three-point functions
\begin{eqnarray}
 C^{(3,\mathrm{fw})}_{\delta\alpha}(\Gamma,\:\mathbf{p^\prime}, t, t^\prime) &=& \sum_{\mathbf{y},\mathbf{z}} e^{-i\mathbf{p^\prime}\cdot(\mathbf{x}-\mathbf{y})}
 \Big\langle X_{\delta}(x_0,\mathbf{x})\:\:\:\: J_\Gamma(x_0-t+t^\prime,\mathbf{y})
 \:\:\:\: \overline{\Lambda}_{b\alpha} (x_0-t,\mathbf{z}) \Big\rangle, \hspace{4ex} \label{eq:threept} \\
C^{(3,\mathrm{bw})}_{\alpha\delta}(\Gamma,\:\mathbf{p^\prime}, t, t-t^\prime) &=& \sum_{\mathbf{y},\mathbf{z}}
e^{-i\mathbf{p^\prime}\cdot(\mathbf{y}-\mathbf{x})} \Big\langle \Lambda_{b\alpha}(x_0+t,\mathbf{z})\:\:\:\: J_\Gamma^\dag(x_0+t^\prime,\mathbf{y})
\:\:\:\: \overline{X}_{\delta} (x_0,\mathbf{x}) \Big\rangle, \label{eq:threeptbw}
\end{eqnarray}
where
\begin{eqnarray}
 J_{\gamma_\mu} &=& V_\mu, \\
 J_{\gamma_\mu \gamma_5} &=& A_\mu,
\end{eqnarray}
with $V_\mu$ and $A_\mu$ given by Eqs.~(\ref{eq:V0}-\ref{eq:Ai}), as well as the two-point functions
\begin{eqnarray}
 C^{(2,X,\mathrm{fw})}_{\delta\alpha}(\mathbf{p^\prime}, t) &=&  \sum_{\mathbf{y}} e^{-i\mathbf{p^\prime}\cdot (\mathbf{y}-\mathbf{x})} \left\langle X_{\delta}(x_0+t,\mathbf{y})\: \overline{X}_{\alpha}(x_0,\mathbf{x})  \right\rangle, \label{eq:X2pt}\\
C^{(2,X,\mathrm{bw})}_{\delta\alpha}(\mathbf{p^\prime}, t) &=& \sum_{\mathbf{y}} e^{-i\mathbf{p^\prime}\cdot (\mathbf{x}-\mathbf{y})} \left\langle X_{\delta}(x_0,\mathbf{x})\: \overline{X}_{\alpha}(x_0-t,\mathbf{y}) \right\rangle,\\
 C^{(2,\Lambda_b,\mathrm{fw})}_{\delta\alpha}(t) &=&  \sum_{\mathbf{y}} \left\langle \Lambda_{b\delta}(x_0+t,\mathbf{y})\: \overline{\Lambda}_{b\alpha}(x_0,\mathbf{x})  \right\rangle, \label{eq:Lambdab2pt}\\
C^{(2,\Lambda_b,\mathrm{bw})}_{\delta\alpha}(t) &=& \sum_{\mathbf{y}}  \left\langle \Lambda_{b\delta}(x_0,\mathbf{x})\: \overline{\Lambda}_{b\alpha}(x_0-t,\mathbf{y}) \right\rangle.
\end{eqnarray}
The computations made use of Chroma \cite{Edwards:2004sx,Chroma}, QLUA \cite{QLUA}, and related USQCD software \cite{USQCD}.

I then construct the quantities $R_{f_0}(|\mathbf{p}^\prime|, t)$, $R_{f_+}(|\mathbf{p}^\prime|, t)$, $R_{f_\perp}(|\mathbf{p}^\prime|, t)$, $R_{g_0}(|\mathbf{p}^\prime|, t)$, $R_{g_+}(|\mathbf{p}^\prime|, t)$, and $R_{g_\perp}(|\mathbf{p}^\prime|, t)$, which contain square roots of ratios of products of correlation functions that are designed to isolate individual helicity form factors and to cancel the time dependence and overlap factors for the ground-state contribution \cite{Detmold:2015aaa}. For example,
\begin{eqnarray}
 R_{f_0}(|\mathbf{p}^\prime|, t)      &=& \frac{2}{ m_{\Lambda_b}-m_X}  \sqrt{\frac{ E_X}{E_X+m_X } \mathscr{R}_{0}^V(|\mathbf{p}^\prime|, t, t/2)}\, , \label{eq:Rf0}
\end{eqnarray}
where $\mathscr{R}_{0}^V(|\mathbf{p}^\prime|, t, t^\prime)$ denotes the average over momentum directions of the ratio
\begin{eqnarray}
\mathscr{R}_{0}^V(\mathbf{p}^\prime,t,t^\prime) &=& \frac{ q_\mu \, q_\nu \,
\mathrm{Tr}\Big[   C^{(3,{\rm fw})}(\gamma^\mu,\mathbf{p^\prime}, t, t^\prime) \:    C^{(3,{\rm bw})}(\gamma^\nu,\mathbf{p^\prime}, t, t-t^\prime)  \Big] }
{\mathrm{Tr}\Big[C^{(2,X,{\rm av})}(\mathbf{p^\prime}, t)\Big] \mathrm{Tr}\Big[C^{(2,\Lambda_b,{\rm av})}(t)\Big] }, \label{eq:RV0}
\end{eqnarray}
with $C^{(2,\Lambda_b,{\rm av})}$ and $C^{(2,X,{\rm av})}$ the averages of the forward and backward two-point functions. This gives
\begin{equation}
 R_{f_0}(|\mathbf{p}^\prime|, t)  = f_0(q^2)+(\text{excited-state contributions}),
\end{equation}
with the excited-state contributions decaying exponentially as a function of the source-sink separation, $t$. I also construct the quantities $R_{f_1^V}(|\mathbf{p}^\prime|, t)$, $R_{f_2^V}(|\mathbf{p}^\prime|, t)$, $R_{f_3^V}(|\mathbf{p}^\prime|, t)$, $R_{f_1^A}(|\mathbf{p}^\prime|, t)$, $R_{f_2^A}(|\mathbf{p}^\prime|, t)$, and $R_{f_3^A}(|\mathbf{p}^\prime|, t)$, which are linear combinations of the helicity-basis quantities that yield individual Weinberg form factors for large $t$; for example,
\begin{eqnarray}
 R_{f_1^V}(|\mathbf{p}^\prime|, t)      &=& \frac{(m_{\Lambda_b}+m_X)^2 R_{f_+}(|\mathbf{p}^\prime|, t) - q^2 R_{f_\perp}(|\mathbf{p}^\prime|, t) }{(m_{\Lambda_b} + m_X)^2-q^2}.
\end{eqnarray}
In all of the quantities defined in this section, $m_{\Lambda_b}$ and $m_X$ are the hadron masses obtained on each ensemble from single-exponential fits to the two-point functions, which are listed in Table \ref{tab:hadronmasses}. The energy $E_X$, and hence $q^0=m_{\Lambda_b}-E_X$, is obtained from $m_X$ using the relativistic continuum dispersion relation. The uncertainties are propagated using statistical bootstrap.

I computed the three-point functions and derived quantities for all source-sink separations in the ranges $t/a=4\, ...\, 15$ for C005, C005LV, CP, and CPB,  $t/a=5\, ...\, 15$ for F004, $t/a=5\, ...\, 17$ for F006, and $t/a=6\, ...\, 20$ for F1M. Unlike in Ref.~\cite{Detmold:2015aaa}, the full $O(a)$ improvement was computed for every separation. I generated data for final-state momenta up to $|\mathbf{p}'|\sim 1.5$ GeV, with components in steps of $2\pi/L$, except for the CP and CPB data sets, where I used steps of $4\pi/L$ due to the large $L$. Some of the highest momenta are excluded from the data analysis because the growth in statistical noise with $t$ is worse for larger $|\mathbf{p}'|$.

\begin{table}
	\begin{tabular}{lccccccccc} \hline \hline 
		Data set   & \multicolumn{2}{c}{Up and down quarks} & \hspace{2ex} & \multicolumn{2}{c}{Charm quarks} & \hspace{2ex} & \multicolumn{2}{c}{Bottom quarks} \\
               & $N_\textrm{Gauss}$ & $\sigma_\textrm{Gauss}/a$ & \hspace{2ex}  &  $N_\textrm{Gauss}$ & $\sigma_\textrm{Gauss}/a$ &  \hspace{2ex} & $N_\textrm{Gauss}$ & $\sigma_\textrm{Gauss}/a$  \\ \hline
    CP            & $100$ & $7.171$ & \hspace{2ex}  & $70$ & $3.0$ & \hspace{2ex}  & $10$ & $2.0$ \\
    CPB           & $25$  & $3.586$ & \hspace{2ex}  & $70$ & $3.0$ & \hspace{2ex}  & $10$ & $2.0$ \\
    C005, C005LV  & $30$  & $4.350$ & \hspace{2ex}  & $70$ & $3.0$ & \hspace{2ex}  & $10$ & $2.0$ \\
    F004, F006    & $60$  & $5.728$ & \hspace{2ex}  & $70$ & $4.0$ & \hspace{2ex}  & $16$ & $2.667$ \\ 
    F1M           & $130$ & $8.9$   & \hspace{2ex}  & $35$ & $4.5$ & \hspace{2ex}  & $20$ & $3.0$ \\ \hline \hline
	\end{tabular}
	\caption{\label{tab:smearingparams}Parameters for the smearing of the quark fields in the baryon interpolating fields. The Gaussian smearing is defined as in Eq.~(8) of Ref.~\cite{Leskovec:2019ioa}. For the up and down quarks, APE-smeared gauge links \cite{Bonnet:2000dc} with $N_{\rm APE}=25$ and $\alpha_{\rm{APE}}=2.5$ were used in the Gaussian smearing kernel. For the charm and bottom quarks, Stout-smeared \cite{Morningstar:2003gk} gauge links with $N_{\rm Stout}=10$ and $\rho_{\rm Stout}=0.08$ were used in the Gaussian smearing.}
\end{table}

\begin{table}
\begin{tabular}{ccccccccccccc}
\hline\hline
Ensemble  & \hspace{1ex} & $a m_{\Lambda_b}$   & \hspace{1ex} & $a m_{\Lambda_c}$   & \hspace{1ex} & $am_p$ & \hspace{1ex} & $am_{B}$ & \hspace{1ex} & $am_{D}$ & \hspace{1ex} & $am_{\pi}$   \\
\hline
CP        && 3.259(12)    && 1.3291(64)  && 0.5454(67)  && 3.0556(44)  && 1.0825(12)  && 0.08042(12)  \\
C005LV    && 3.2116(29)  && 1.3449(17)  && 0.6473(26)  && 2.9729(13)  && 1.06124(67)  && 0.1904(6)  \\
C005      && 3.2083(37)  && 1.3468(19)  && 0.6518(49)  && 2.9707(13)  && 1.06082(61)  && 0.1904(6)  \\
F004      && 2.4014(40)  && 0.9973(32)  && 0.4700(18)  && 2.2228(17)  && 0.79391(54)  && 0.1269(4)  \\
F006      && 2.4067(36)  && 1.0111(25)  && 0.4956(17)  && 2.2282(14)  && 0.79677(35)  && 0.1512(3)  \\
F1M       && 2.0872(27)  && 0.8597(16)  && 0.3809(13)  && 1.9531(14)  && 0.69152(46)  && 0.08575(16)  \\
\hline\hline
\end{tabular}
\caption{\label{tab:hadronmasses}Hadron masses in lattice units. The meson masses are needed in the chiral-continuum-kinematic extrapolations.}
\end{table}

Similarly to Ref.~\cite{Detmold:2015aaa}, I obtain the ground-state form factors from fits of the form 
\begin{equation}
 R_{f,i,n}(t) = f_{i,n} + A_{f,i,n} \: e^{-\delta_{f,i,n}\:t},\hspace{2ex}\delta_{f,i,n}=\delta_{{\rm min},i} + e^{\,l_{f,i,n}}\:\:{\rm GeV},
\end{equation}
with fit parameters $f_{i,n}$, $A_{f,i,n}$, and $l_{f,i,n}$, where $f=f_+,f_\perp,...$ labels the different form factors, $i=\text{CP},\text{C005LV},...$ labels the different ensembles, and $n$ labels the final-state momentum via $|\mathbf{p^\prime}|^2=n\, (2\pi/L)^2$ for all ensembles except CP, where $|\mathbf{p^\prime}|^2=n\, (4\pi/L)^2$. Here, $f_{i,n}$ are the ground-state form-factor values, and the exponential term is used to model the leading excited-state contamination (in a few cases, the data show no clear excited-state contamination, and I perform constant fits of the form $ R_{f,i,n}(t) = f_{i,n} $, using only large $t$ to be conservative). Here, $\delta_{{\rm min},i}$ are constants enforcing minimum energy gaps to stabilize the fits. The lowest-lying ($\Delta E\lesssim350$ MeV) excited states that can be produced by the different baryon interpolating operators are expected to be $\Lambda_b \pi\pi$ and $\Sigma_b \pi$ for the $\Lambda_b$ operator, $\Lambda_c \pi\pi$, $\Sigma_c\pi$, and $\Lambda_c^*(2595,2625)$ for the $\Lambda_c$ operator, and $N\pi$, $N\pi\pi$ for the nucleon operator (note that the interpolating operators used here do not include parity projectors; exact parity projection is not even possible on the lattice at nonzero momentum). For ground-state-to-excited-state transition contributions, the quantities $\delta_{f,i,n}$ correspond to only half the energy gaps, since the excited state propagates over a distance $t/2$. Therefore, I set the constants $\delta_{{\rm min},i}$ to
\begin{equation}
 \delta_{{\rm min},i} = \left\{\begin{array}{ll} m_{\pi,i}/2  & \text{ for } \Lambda_b \to p, \\ \text{min}\left[2 m_{\pi,i}/2, (278\text{ MeV})/2 \right] = 139\text{ MeV} & \text{ for } \Lambda_b \to \Lambda_c, \end{array}\right.
\end{equation}
where $m_{\pi,i}$ is the pion mass of ensemble $i$.

Similarly to Ref.~\cite{Detmold:2015aaa}, for each $n$, I perform a coupled fit to the data for all vector form factors ($f_+$, $f_\perp$, $f_0$, $f_1^V$, $f_2^V$, $f_3^V$) and a coupled fit to the data for all axial-vector form factors ($g_+$, $g_\perp$, $g_0$, $f_1^A$, $f_2^A$, $f_3^A$), in which the relations between the helicity and Weinberg ground-state form-factor parameters are enforced through a tight penalty term in the $\chi^2$ function; this ensures that these relations are satisfied not only for the $R_{f,i,n}(t)$ (by construction) but also for the extracted ground-state form factors $f_{i,n}$, and helps stabilize the fits. Cross-correlations between the helicity and Weinberg $R_{f,i,n}(t)$ data are not included in the definition of $\chi^2$. Since these data are nearly 100\% correlated, which amounts to a double counting, I multiply all uncertainties of fit parameters obtained from the Hessian of $\chi^2$ by a factor of $\sqrt{2}$.

Most of these coupled fits also include multiple ensembles with approximately the same lattice size in physical units, such that the final-state momenta in physical units match approximately, with a penalty term in $\chi^2$ to keep the dependence of the energy gaps on the lattice spacing and pion mass within reasonable limits \cite{Detmold:2015aaa}. For the $\Lambda_b \to p$ form factors, I performed coupled fits to the data from the (C005, F004, F006) ensembles for each momentum $n$. For the vector form factors, the total penalty term added to the $\chi^2$ function at momentum $n$ in this case is 
\begin{eqnarray}
\nonumber && \sum_{f=f_+,f_\perp,f_0} \left[ \frac{[\Delta_{f,n}^{\text{F004},\text{F006}}]^2}{[\sigma_m^{\text{F004},\text{F006}}]^2}
\nonumber + \frac{[\Delta_{f,n}^{\text{C005},\text{F006}}]^2}{[\sigma_m^{\text{C005},\text{F006}}]^2+\sigma_a^2} \right] \\
\nonumber && + \sum_{i=\text{C005,F004,F006}} \left( f_{+,i,n} -  f_{1,i,n}^V - \frac{q^2_{i,n}}{m_{\Lambda_b,i}(m_{\Lambda_b,i}+m_{X,i})} f_{2,i,n}^V \right)^2 / \sigma_f^2 \\
\nonumber && + \sum_{i=\text{C005,F004,F006}} \left( f_{\perp,i,n} -  f_{1,i,n}^V - \frac{m_{\Lambda_b,i}+m_{X,i}}{m_{\Lambda_b,i}} f_{2,i,n}^V \right)^2 / \sigma_f^2 \\
&& + \sum_{i=\text{C005,F004,F006}} \left( f_{0,i,n} -  f_{1,i,n}^V - \frac{q^2_{i,n}}{m_{\Lambda_b,i}(m_{\Lambda_b,i}-m_{X,i})} f_{3,i,n}^V \right)^2 / \sigma_f^2, \label{eq:chisqr}
\end{eqnarray}
where
\begin{equation}
 \Delta_{f,n}^{i,j}=\frac{\delta_{f,i,n}-\delta_{f,j,n}}{ (\delta_{f,i,n}+\delta_{f,j,n})/2}
\end{equation}
and
\begin{equation}
 [\sigma_m^{i,j}]^2 = w_m^2 [ (m_\pi^i)^2-(m_\pi^j)^2 ]^2,
\end{equation}
with $w_m = 4\:{\rm GeV}^{-2}$, $\sigma_a=0.1$, and $\sigma_f=10^{-4}$. With these widths, the first line in Eq.~(\ref{eq:chisqr}) implements the constraint that the energy gaps at the given momentum should not change by more than 10\% when going from the fine to the coarse lattice spacing and not more than 400\% times the change in $m_\pi^2$ (in ${\rm GeV}^2$), and the last three lines tightly enforce the helicity-Weinberg relations. The penalty term for the axial form-factor fits is analogous, with the axial helicity-Weinberg relations. For $\Lambda_b\to p$, I also performed coupled fits to the (C005LV, F1M) data, which have approximately equal $L$, where the first line of the penalty term contains only one term,
\begin{equation}
 \frac{[\Delta_{f,n}^{\text{C005LV},\text{F1M}}]^2}{[\sigma_m^{\text{C005LV},\text{F1M}}]^2+\sigma_a^2},
\end{equation}
and to the (CP, CPB) data with the two different smearing widths. The latter uses common energy gap parameters but individual amplitude parameters, and only the helicity-Weinberg constraints are included as a penalty term in $\chi^2$. For $\Lambda_b \to \Lambda_c$, I performed coupled fits for (F004, F006), (C005LV, F1M), and (CP, CPB); the C005 fits were not combined with the other ensembles because I used constant fits in the case of the vector form factors.

I made the initial choices of the fit ranges for $t$ manually, based on visual inspections of plots and based on $\chi^2/{\rm dof}$. I typically started with non-coupled fits of individual form factors on individual ensembles and then transferred these choices to the coupled fits, followed by possible further adjustments. The resulting initial choices, $t_{\rm min}^{(0)}/a$, for the coupled fits are listed in Tables~\ref{tab:tmin_proton} and \ref{tab:tmin_Lambdac} in Appendix~\ref{sec:tmin}. I then ran each coupled fit for 10,000 randomly chosen new combinations of $t_{\rm min}/a$ values, which were sampled uniformly (for each $f$, $i$, $n$) from the ranges $[t_{\rm min}^{(0)}/a-2, t_{\rm min}^{(0)}/a+2]$, where random choices with $t_{\rm min}/a$ below the minimum value where data exist were rejected. I then computed the ``perfect-model'' Akaike information criterion (AIC) averages and total uncertainties \cite{Jay:2020jkz,Neil:2023pgt} from these 10,000 fits (excluding some fits that did not converge) for each $f_{i,n}$. The expressions for the averages and uncertainties can also be found in Eqs.~(21)-(24) of Ref.~\cite{Farrell:2025gis}. In addition, to be more conservative, I replaced any AIC uncertainties below the median uncertainty, computed separately for each form factor and ensemble over the momenta $n$, by this median. The resulting AIC-averaged form factors are given in Tables~\ref{tab:FF_proton_vector}--\ref{tab:FF_Lambdac_axial} in Appendix~\ref{sec:FFresults}.

To evaluate the off-diagonal covariances of the AIC-averaged form factors $f_{i,n}$ and $f^\prime_{i,n^\prime}$ from a common ensemble, I repeated the highest-AIC-weight fits for $f_{i,n}$ and $f^\prime_{i,n^\prime}$ for all bootstrap samples, and computed the bootstrap correlation coefficient. I then obtained the covariance as
\begin{equation}
 \mathrm{cov}(f_{i,n},\,f^\prime_{i,n^\prime}) = \mathrm{corr}(f^{\rm HW}_{i,n},\,f^{\prime{\rm HW}}_{i,n^\prime})\sigma^{\rm AIC}_{f_{i,n}}\sigma^{\rm AIC}_{f^\prime_{i,n^\prime}},
\end{equation}
where $\sigma^{\rm AIC}$ are the AIC uncertainties before median clipping (the median clipping is applied to the diagonal elements of the covariance matrix only).

\begin{figure}
\tfitprocess{$\Lambda_b \to p$}

\tfitcolumn{C005}{3}
\tfitcolumn{F004}{3}
\tfitcolumn{F006}{3}

\includegraphics[width=0.3\linewidth]{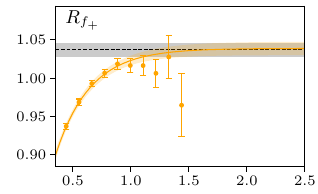}
\includegraphics[width=0.3\linewidth]{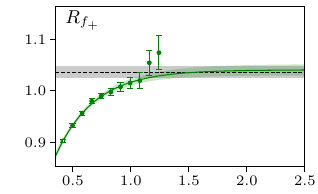}
\includegraphics[width=0.3\linewidth]{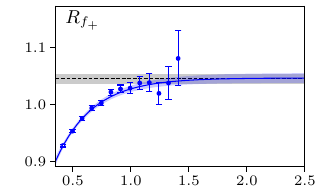}

\includegraphics[width=0.3\linewidth]{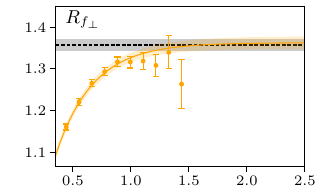}
\includegraphics[width=0.3\linewidth]{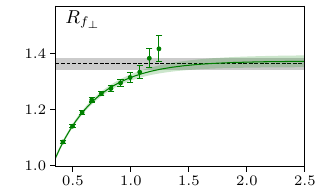}
\includegraphics[width=0.3\linewidth]{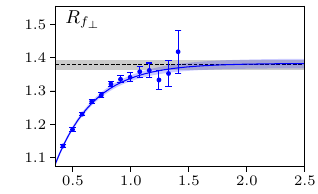}

\includegraphics[width=0.3\linewidth]{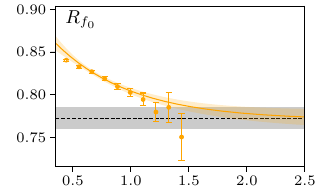}
\includegraphics[width=0.3\linewidth]{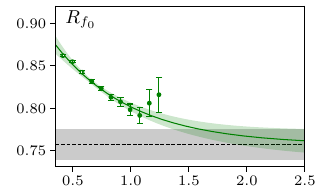}
\includegraphics[width=0.3\linewidth]{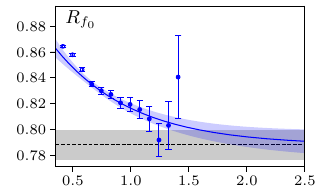}

\includegraphics[width=0.3\linewidth]{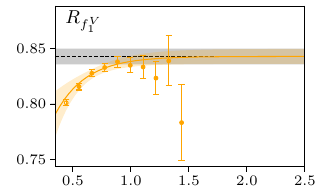}
\includegraphics[width=0.3\linewidth]{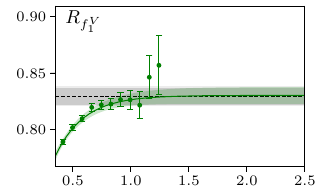}
\includegraphics[width=0.3\linewidth]{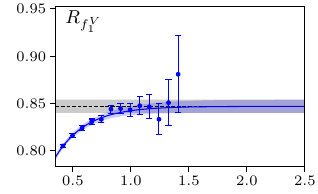}

\includegraphics[width=0.3\linewidth]{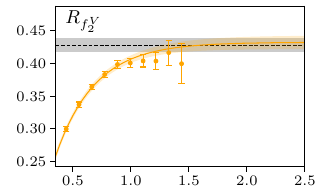}
\includegraphics[width=0.3\linewidth]{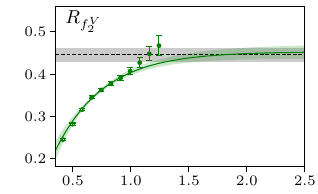}
\includegraphics[width=0.3\linewidth]{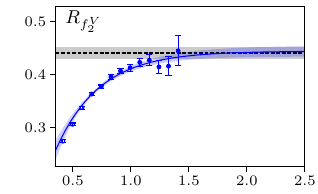}

\includegraphics[width=0.3\linewidth]{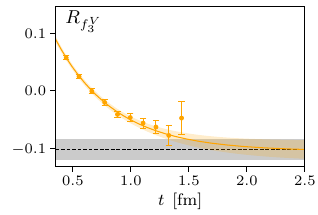}
\includegraphics[width=0.3\linewidth]{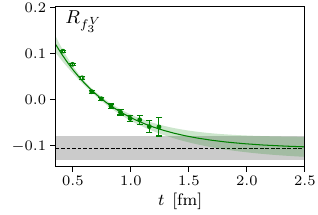}
\includegraphics[width=0.3\linewidth]{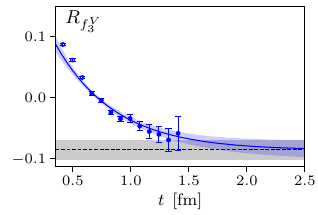}
\caption{\label{fig:tfits_proton_vector_1}Fits of the ratios $R_{f,i,n}(t)$ for the vector $\Lambda_b \to p$ form factors at $|\mathbf{p}^\prime|^2=3\,(2\pi/L)^2$, using the data from the C005, F004, and F006 ensembles. The solid curves with colored bands show the coupled fit with the highest AIC weight and its $1\sigma$ uncertainty. Data points shown with filled symbols are included in this fit, while those shown with open symbols are excluded. The dashed lines and dark gray bands show the AIC averages of the ground-state form factors $f_{i,n}$ and their total uncertainties before median clipping; where median clipping increases the uncertainty, the result is shown by the wider, light gray bands.}
\end{figure}

\begin{figure}
\tfitprocess{$\Lambda_b \to p$}

\tfitcolumn{C005LV}{5}
\tfitcolumn{F1M}{5}
\tfitcolumn{CP, CPB}{8}

\includegraphics[width=0.3\linewidth]{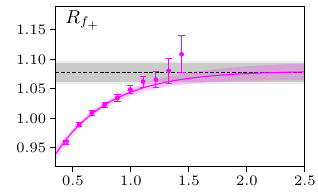}
\includegraphics[width=0.3\linewidth]{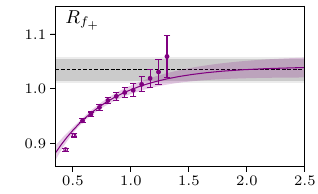}
\includegraphics[width=0.3\linewidth]{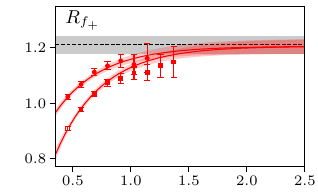}

\includegraphics[width=0.3\linewidth]{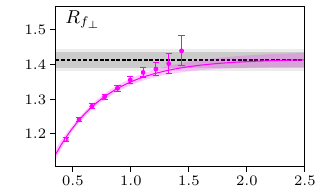}
\includegraphics[width=0.3\linewidth]{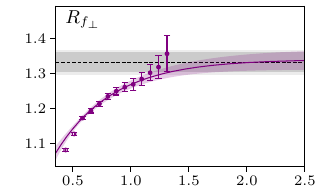}
\includegraphics[width=0.3\linewidth]{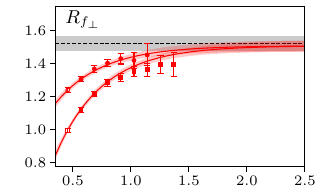}

\includegraphics[width=0.3\linewidth]{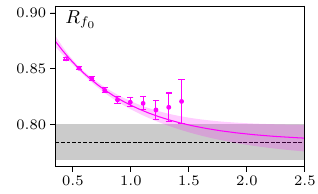}
\includegraphics[width=0.3\linewidth]{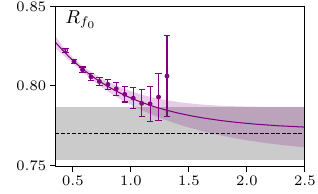}
\includegraphics[width=0.3\linewidth]{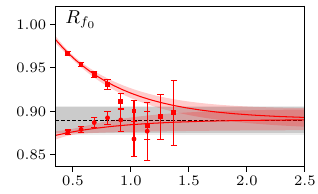}

\includegraphics[width=0.3\linewidth]{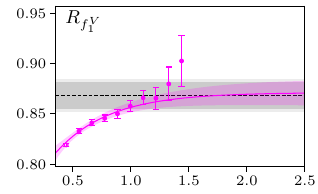}
\includegraphics[width=0.3\linewidth]{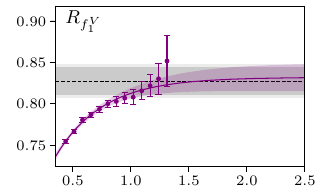}
\includegraphics[width=0.3\linewidth]{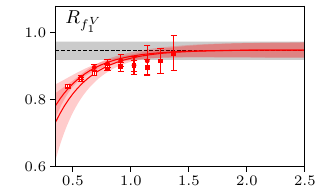}

\includegraphics[width=0.3\linewidth]{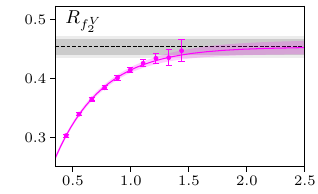}
\includegraphics[width=0.3\linewidth]{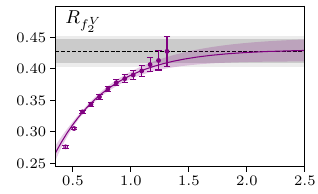}
\includegraphics[width=0.3\linewidth]{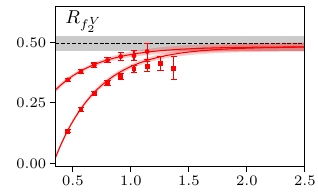}

\includegraphics[width=0.3\linewidth]{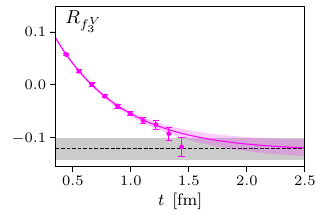}
\includegraphics[width=0.3\linewidth]{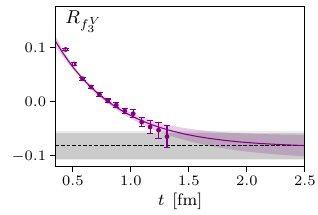}
\includegraphics[width=0.3\linewidth]{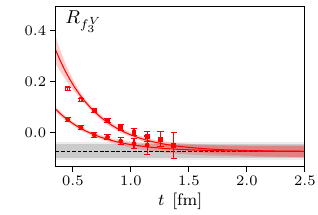}
\caption{\label{fig:tfits_proton_vector_2}Like Fig.~\protect\ref{fig:tfits_proton_vector_1}, but for the coupled fits to the (C005LV, F1M) and (CP, CPB) data. In the right column, the circles and squares show the CP and CPB data, respectively, which have different excited-state contributions due to the different quark smearing widths but share the same ground-state form factors.}
\end{figure}

\begin{figure}
\tfitprocess{$\Lambda_b \to \Lambda_c$}

\tfitcolumn{C005}{3}
\tfitcolumn{F004}{3}
\tfitcolumn{F006}{3}

\includegraphics[width=0.3\linewidth]{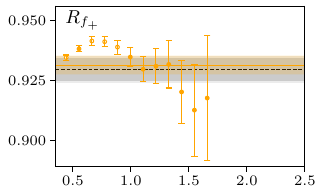}
\includegraphics[width=0.3\linewidth]{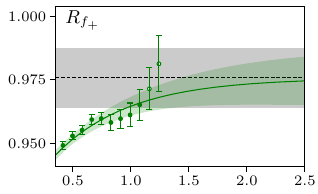}
\includegraphics[width=0.3\linewidth]{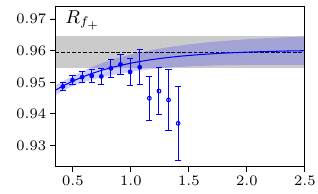}

\includegraphics[width=0.3\linewidth]{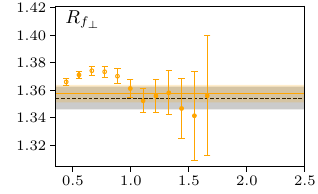}
\includegraphics[width=0.3\linewidth]{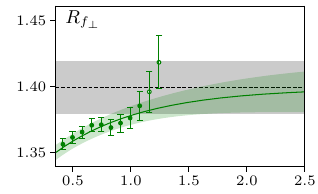}
\includegraphics[width=0.3\linewidth]{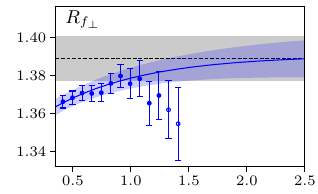}

\includegraphics[width=0.3\linewidth]{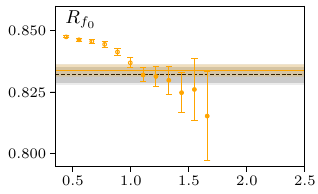}
\includegraphics[width=0.3\linewidth]{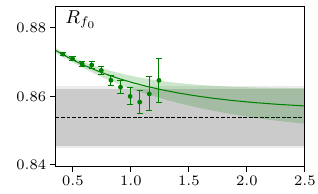}
\includegraphics[width=0.3\linewidth]{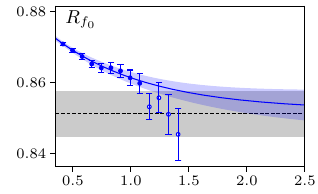}

\includegraphics[width=0.3\linewidth]{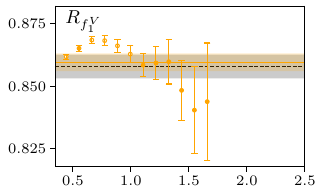}
\includegraphics[width=0.3\linewidth]{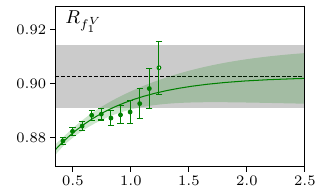}
\includegraphics[width=0.3\linewidth]{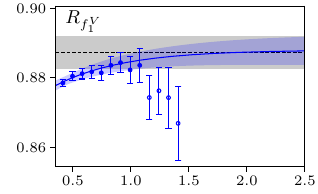}

\includegraphics[width=0.3\linewidth]{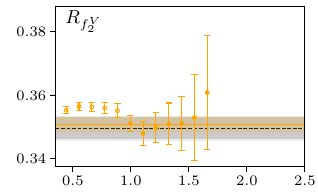}
\includegraphics[width=0.3\linewidth]{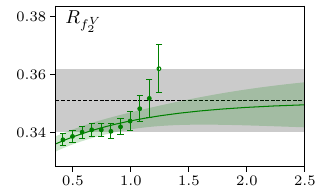}
\includegraphics[width=0.3\linewidth]{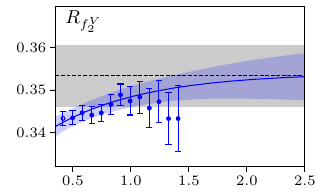}

\includegraphics[width=0.3\linewidth]{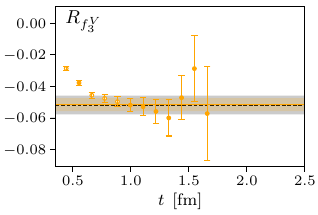}
\includegraphics[width=0.3\linewidth]{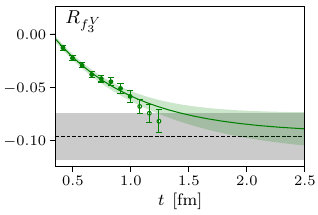}
\includegraphics[width=0.3\linewidth]{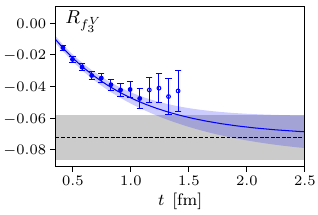}
\caption{\label{fig:tfits_Lambdac_vector_1}Like Fig.~\protect\ref{fig:tfits_proton_vector_1}, but for the vector $\Lambda_b \to \Lambda_c$ form factors. Here, only the fits to the F004 and F006 data are coupled, while constant fits are used for C005.}
\end{figure}

\begin{figure}
\tfitprocess{$\Lambda_b \to \Lambda_c$}

\tfitcolumn{C005LV}{5}
\tfitcolumn{F1M}{5}
\tfitcolumn{CP, CPB}{8}

\includegraphics[width=0.3\linewidth]{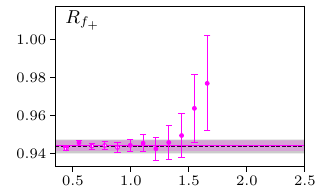}
\includegraphics[width=0.3\linewidth]{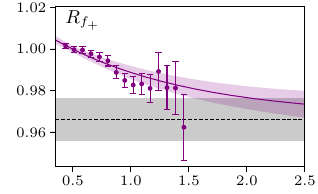}
\includegraphics[width=0.3\linewidth]{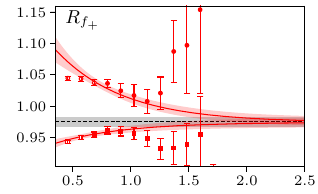}

\includegraphics[width=0.3\linewidth]{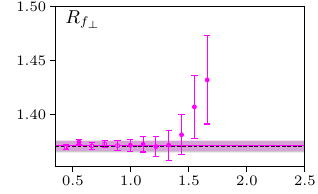}
\includegraphics[width=0.3\linewidth]{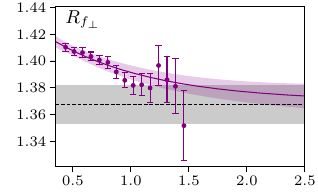}
\includegraphics[width=0.3\linewidth]{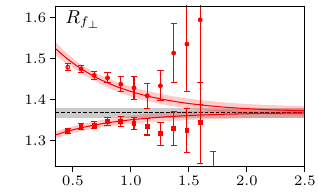}

\includegraphics[width=0.3\linewidth]{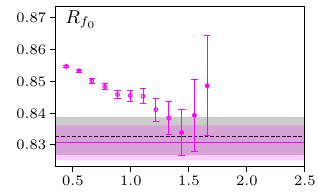}
\includegraphics[width=0.3\linewidth]{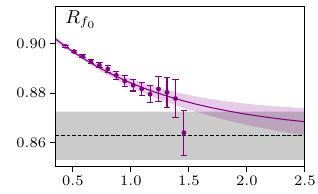}
\includegraphics[width=0.3\linewidth]{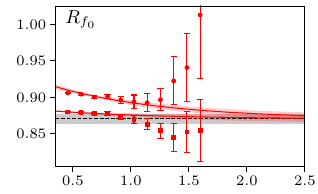}

\includegraphics[width=0.3\linewidth]{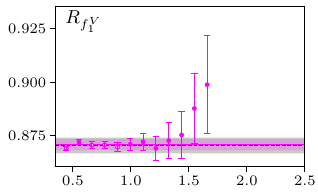}
\includegraphics[width=0.3\linewidth]{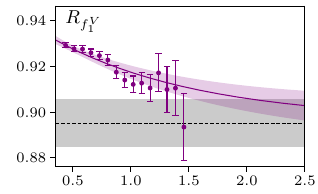}
\includegraphics[width=0.3\linewidth]{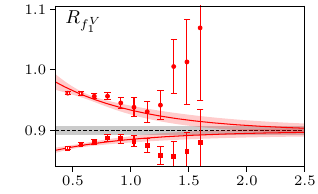}

\includegraphics[width=0.3\linewidth]{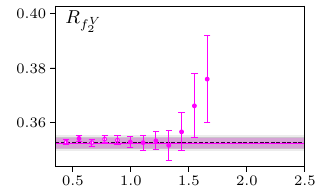}
\includegraphics[width=0.3\linewidth]{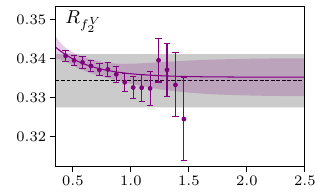}
\includegraphics[width=0.3\linewidth]{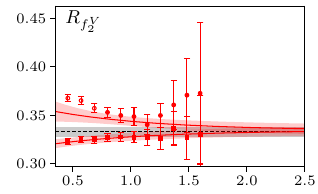}

\includegraphics[width=0.3\linewidth]{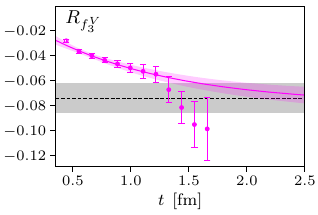}
\includegraphics[width=0.3\linewidth]{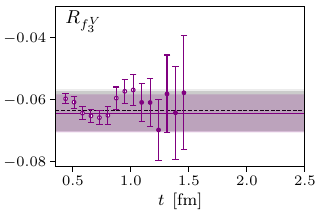}
\includegraphics[width=0.3\linewidth]{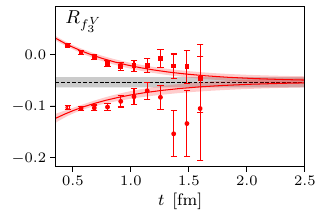}
\caption{\label{fig:tfits_Lambdac_vector_2}Like Fig.~\protect\ref{fig:tfits_proton_vector_2}, but for the vector $\Lambda_b \to \Lambda_c$ form factors.}
\end{figure}

Plots of the ratios $R_{f,i,n}(t)$ for the vector form factors, along with the highest-AIC-weight fits and the AIC-averaged results, are shown for one momentum per ensemble in Figs.~\ref{fig:tfits_proton_vector_1} and \ref{fig:tfits_proton_vector_2} for $\Lambda_b \to p$ and in Figs.~\ref{fig:tfits_Lambdac_vector_1} and \ref{fig:tfits_Lambdac_vector_2} for $\Lambda_b \to \Lambda_c$.

\FloatBarrier
\section{\label{sec:ccextrap}Chiral-continuum-kinematic extrapolation of the form factors}

\subsection{\label{sec:GGparam}The Gopal-Gubernari parametrization for \texorpdfstring{$\Lambda_b \to p$}{Lambdab to p} and \texorpdfstring{$\Lambda_b \to \Lambda_c$}{Lambdab to Lambdac}}
\FloatBarrier

\begin{table}
\centering
\renewcommand{\arraystretch}{1.25}
\begin{tabular}{ccccccccc}
\hline\hline
$f$ ($\Gamma, J$)      &  $K_f$ & $A_f$ & $B_f$ & $C_f$ & $D_f$ \\
\hline
$f_+$ ($V$, 1)         &  $24/(m_{\Lambda_b}+m_X)^2$ & 1 & 3 & 2 & 3 \\
$f_\perp$ ($V$, 1)     &  $12$     & 1 & 3 & 1 & 3 \\
$f_0$ ($V$, 0)         &  $8/(m_{\Lambda_b}-m_X)^2$  & 3 & 1 & 1 & 2 \\
$g_+$ ($A$, 1)         &  $24/(m_{\Lambda_b}-m_X)^2$ & 3 & 1 & 2 & 3 \\
$g_\perp$ ($A$, 1)     &  $12$     & 3 & 1 & 1 & 3 \\
$g_0$ ($A$, 0)         &  $8/(m_{\Lambda_b}+m_X)^2$  & 1 & 3 & 1 & 2 \\
\hline\hline
\end{tabular}
\caption{\label{tab:weights}Parameters of the weight functions and outer functions.}
\end{table}

This subsection explains the construction of the Gopal-Gubernari $z$-expansion parametrization \cite{Gopal:2024mgb,Gubernari:2026sqc} (see also Refs.~\cite{Simula:2025lpc,Simula:2025fft} for similar work) for $\Lambda_b \to p$ and $\Lambda_b \to \Lambda_c$ form factors in the continuum.

As usual, the starting point is a dispersion relation for the current-current correlator with the vector current ($\Gamma=V$) or the axial current ($\Gamma=A$), which is decomposed into contributions with angular momentum $J=0$ and $J=1$. In the channel $(\Gamma,J)$ and with $k$ subtractions, the dispersive bound on the $\Lambda_b \to X$ form factors in the time-like region becomes (writing $t=q^2$)
\begin{equation}
\chi_\Gamma^J(Q^2;k)\big|_{\rm OPE}\ \ge\ \chi_\Gamma^J(Q^2;k)\big|_{\rm 1pt} + \frac1\pi\sum_{f\in(\Gamma,J)}
 \int_{(m_{\Lambda_b}+m_X)^2}^\infty dt\,W_f(t)\,|f(t)|^2 ,
 \label{eq:chiLL}
\end{equation}
where possible one-particle contributions from bound states coupling to the current are also included, and $-Q^2$ is the subtraction point (note that Ref.~\cite{Blake:2022vfl} denotes the subtraction point as $Q^2$). The $(\Gamma,J)$ channels to which the different form factors belong are shown in Table \ref{tab:weights}. The weight functions $W_f(t)$ for the $\Lambda_b \to X$ form factors were derived in Ref.~\cite{Blake:2022vfl} and are given by
\begin{equation}
W_f(t)=\frac{1}{K_f\:\pi}\,\big|t-(m_{\Lambda_b}+m_X)^2\big|^{A_f/2}\,\big|t-(m_{\Lambda_b}-m_X)^2\big|^{B_f/2}\,
 t^{-(C_f+3)}\left(\frac{t}{t+Q^2}\right)^{D_f}
 \label{eq:W}
\end{equation}
with the values of $K_f$ and the exponents $A_f$, $B_f$, $C_f$, and $D_f$ in Table \ref{tab:weights} (the exponents have been renamed to match the notation of Ref.~\cite{Gubernari:2026sqc}, except for using upper-case letters and adding the $f$ subscripts). The exponent $D_f$ is related to the number of subtractions as
\begin{equation}
 D_f = k+1.
\end{equation}
The one-particle contribution from a single bound state at $t=m_{\rm pole}^2$ is given by
\begin{equation}
 \chi_\Gamma^J(Q^2;k)\big|_{\rm 1pt} = \frac{m_{\rm pole}^2\, f_{\rm pole}^2}{(m_{\rm pole}^2+Q^2)^{k+1}}, \label{eq:chi1pt}
\end{equation}
with the decay constant of the bound state, $f_{\rm pole}$.

The $\Lambda_b\to X$ form factors have subthreshold branch cuts at $t\ge t_{\rm cut}^f$. I use
\begin{align}
t_{\rm cut}^{f_+,f_\perp,f_0} &= \left\{\begin{array}{ll} (m_B + m_\pi)^2 & \text{ for }\Lambda_b\to p, \\ (m_B + m_D)^2 & \text{ for }\Lambda_b\to \Lambda_c \end{array}\right., \\
t_{\rm cut}^{g_+,g_\perp,g_0} &= \left\{\begin{array}{ll} (m_{B^*} + m_\pi)^2 & \text{ for }\Lambda_b\to p, \\ (m_{B^*} + m_D)^2 & \text{ for }\Lambda_b\to \Lambda_c \end{array}\right., \label{eq:tplus}
\end{align}
which neglects the $B_c^{(*)}$+multi-pion cuts, as is common practice for $b\to c$ form factors.

When introducing the conformal mapping of the cut $t$ plane onto the interior of the unit disk through
\begin{equation}
z(t, t_0, t_{\rm cut}^f) = \frac{\sqrt{t_{\rm cut}^f-t}-\sqrt{t_{\rm cut}^f-t_0}}{\sqrt{t_{\rm cut}^f-t}+\sqrt{t_{\rm cut}^f-t_0}},
\end{equation}
the integral in Eq.~(\ref{eq:chiLL}) becomes an integral over an \emph{arc} of the unit circle. In Ref.~\cite{Blake:2022vfl}, the form factors (times the Blaschke factors and outer functions) were expanded in terms of Szeg\H{o} polynomials $p_n(z)$  \cite{Simon2004OrthogonalPO} that are orthonormal on this arc, such that the dispersive bounds can be written in terms of the sums of squares of the expansion coefficients. Equivalently, one may use an expansion in the monomials $z^n$, in which case the dispersive bounds become non-diagonal quadratic forms of the coefficients \cite{Flynn:2023qmi}, as done in our recent lattice-QCD determination of the $\Xi_b\to\Xi$ form factors \cite{Farrell:2026swf}. The problem with these approaches is that there is no simple bound on the truncation error when the series is truncated, because the Szeg\H{o} polynomials $p_n(z)$ are not uniformly bounded inside the unit disk, and because the non-diagonal bounds in the monomial expansion mix retained and omitted coefficients \cite{Gopal:2024mgb,Gubernari:2026sqc,Simula:2025lpc,Simula:2025fft}.

To avoid these issues, one may add the integral over the subthreshold region \cite{Gopal:2024mgb,Gubernari:2026sqc},
\begin{equation}
 \Delta\chi_\Gamma^J(Q^2;k)=\frac1\pi\sum_{f\in(\Gamma,J)}\int_{t_{\rm cut}^f}^{(m_{\Lambda_b}+m_X)^2} dt\,W_f(t)\,|f(t)|^2 ,
 \label{eq:dchi}
\end{equation}
to both sides of Eq.~(\ref{eq:chiLL}), resulting in (after additionally moving the one-particle contribution to the left-hand side)
\begin{equation}
 \mathcal{X}_\Gamma^J = \chi_\Gamma^J(Q^2;k)\big|_{\rm OPE}+\Delta\chi_\Gamma^J(Q^2;k) - \chi_\Gamma^J(Q^2;k)\big|_{\rm 1pt}\ \ge\  \frac1\pi\sum_{f\in(\Gamma,J)}  \int_{t_{\rm cut}^f}^\infty dt\,W_f(t)\,|f(t)|^2 ,
 \label{eq:chiLLfull}
\end{equation}
with the integral over $t$ now corresponding to an integral over the complete unit circle when mapped to $z$, on which the $z^n$ monomials are orthogonal and have a norm squared equal to $2\pi$. The subthreshold integral $\Delta\chi_\Gamma^J(Q^2;k)$ may be replaced by a suitable \emph{upper bound}: an overestimate weakens the inequality but does not invalidate it. Following Refs.~\cite{Gopal:2024mgb,Gubernari:2026sqc}, I use
\begin{equation}
 |f(t)|^2\simeq\mathcal{K}\left(\frac{t_{\rm cut}^f}{t}\right)^2, \label{eq:fsubthresholdest}
\end{equation}
to calculate this integral. This form was inspired by the perturbative large-$q^2$ scaling of pseudoscalar-to-pseudoscalar meson form factors, with $\mathcal{K}$ expected to be of order unity. As in Refs.~\cite{Gopal:2024mgb,Gubernari:2026sqc}, I set $\mathcal{K}=100$ to obtain a conservative upper bound. Baryon form factors are expected to fall off as a higher power of $q^2$ \cite{Feldmann:2011xf,Wang:2011uv,Khodjamirian:2011jp,Mannel:2011xg,Zhou:2026fui}, which would lower the value of the integral, so the above choice is conservative also in this respect. However, the smooth estimate (\ref{eq:fsubthresholdest}) may be unreliable if $|f|$ is enhanced on part of the subthreshold interval by a narrow resonance inside it, or by a bound-state pole just below it. Following
Refs.~\cite{Gopal:2024mgb,Gubernari:2026sqc}, one may multiply the spectral function of a channel by a
non-negative factor before deriving the bound to damp such enhancements. For a set of suppression masses, $\mathcal{M}_{\rm supp}^f$ (taken to be the same for all form factors $f$ in a given channel), I define \cite{Gopal:2024mgb,Gubernari:2026sqc}
\begin{equation}
 \rho_{\mathcal{M}_{\rm supp}^f}(t)=\prod_{m\in\mathcal{M}_{\rm supp}^f}\Big(\frac{m^2-t}{t+Q^2}\Big)^2,\qquad
 \hat{W}_f(t)=\rho_{\mathcal{M}_{\rm supp}^f}(t)\,W_f(t).
 \label{eq:rho}
\end{equation}
The dispersive bound with the factor $\rho_{\mathcal{M}_{\rm supp}^f}(t)$ included becomes
\begin{equation}
\hat{\mathcal{X}}_\Gamma^J=\hat{\chi}_\Gamma^J(Q^2;k)\big|_{\rm OPE}+\Delta\hat{\chi}_\Gamma^J(Q^2;k)-\hat{\chi}_\Gamma^J(Q^2;k)\big|_{\rm 1pt}
 \ \ge\ \frac1\pi\sum_{f\in(\Gamma,J)}\int_{t_{\rm cut}^f}^{\infty}dt\,\hat{W}_f(t)\,|f(t)|^2,
 \label{eq:ubhat}
\end{equation}
where
\begin{equation}
 \Delta\hat{\chi}_\Gamma^J(Q^2;k)=\frac1\pi\sum_{f\in(\Gamma,J)}\int_{t_{\rm cut}^f}^{(m_{\Lambda_b}+m_X)^2}dt\,\hat{W}_f(t)\,|f(t)|^2
\end{equation}
and
\begin{equation}
 \hat{\chi}_\Gamma^J(Q^2;k)\big|_{\rm 1pt}=\rho_{\mathcal{M}_{\rm supp}^f}(m_{\rm pole}^2)\,\chi_\Gamma^J(Q^2;k)\big|_{\rm 1pt}. \label{eq:chihat1pt}
\end{equation}
The quantities $\hat{\chi}_\Gamma^J(Q^2;k)\big|_{\rm OPE}$ in Eq.~(\ref{eq:ubhat}) are linear combinations involving additional higher moments:
\begin{equation}
 \hat{\chi}_\Gamma^J(Q^2;k)\big|_{\rm OPE} =\sum_{j=0}^{2|\mathcal{M}_{\rm supp}^f|}c_j\,\chi_\Gamma^J(Q^2;k+j)\big|_{\rm OPE},
\end{equation}
with the coefficients $c_j$ determined by matching the coefficients of all powers of $x$ in the relation
\begin{equation}
\prod_{m\in\mathcal{M}_{\rm supp}^f}\left[1-(m^2+Q^2) x\right]^2=\sum_j c_j x^j.
\end{equation}
For a single mass, this gives $c_0=1$, $c_1=-2(m^2+Q^2)$, and $c_2=(m^2+Q^2)^2$, such that
\begin{equation}
\hat{\chi}_\Gamma^J(Q^2;k)\big|_{\rm OPE}=\chi_\Gamma^J(Q^2;k)\big|_{\rm OPE}-2(m^2+Q^2)\,\chi_\Gamma^J(Q^2;k+1)\big|_{\rm OPE}+(m^2+Q^2)^2\,\chi_\Gamma^J(Q^2;k+2)\big|_{\rm OPE}. \label{eq:chiOPEhat}
\end{equation}

The form factors are then written as
\begin{equation}
 f(t) = \frac{1}{\mathcal{P}_f(t)\hat{\phi}_f(t)}\sum_{n=0}^\infty a_n^f [z(t, t_0, t_{\rm cut}^f)]^n, \label{eq:GGparaminf}
\end{equation}
where
\begin{equation}
\mathcal{P}_f(t) = \prod_{m\in\mathcal{M}_{\rm pole}^f} z(t, m^2, t_{\rm cut}^f)
\end{equation}
are the Blaschke factors that account for any subthreshold poles and have unit modulus on the cut, and $\hat{\phi}_f(t)$ are the outer functions. The latter must satisfy
\begin{equation}
 \big|\hat{\phi}_f(t)\big|^2=\frac{\hat{W}_f(t)}{\hat{\mathcal{X}}_\Gamma^J}\,\Big|\frac{dz}{dt}\Big|^{-1}
 \qquad\text{for all } t>t_{\rm cut}^f  \label{eq:phicond}
\end{equation}
and must be analytic and free of zeros in the cut $t$ plane (i.e., for $|z|<1$). The dispersive bound (\ref{eq:ubhat}) then becomes
\begin{equation}
 \sum_{f\in(\Gamma,J)} \sum_{n=0}^\infty (a_n^f)^2 \le 1.
\end{equation}
To construct the outer functions, the various factors in Eq.~(\ref{eq:phicond}) are replaced as shown in Table \ref{tab:outerfuncreplacements}. Several of these replacements make use of the identity
\begin{equation}
 \left|\sqrt{t_{\rm cut}^f-t}+\sqrt{t_{\rm cut}^f-y}\,\right|^2=t-y\qquad\text{for } t>t_{\rm cut}^f,\ y\leq t_{\rm cut}^f ,
 \label{eq:id}
\end{equation}
where $\sqrt{t_{\rm cut}^f-t}+\sqrt{t_{\rm cut}^f-y}$ has no zero in the cut plane.
\begin{table}
\renewcommand{\arraystretch}{1.35}
\begin{tabular}{lll}
\hline\hline
Factor of $|\hat{\phi}_f|^2$ on the cut & \hspace{2ex} & Factor of $\hat{\phi}_f$\\
\hline \\[-2.5ex]
$|dz/dt|^{-1}=\left|t_{\rm cut}^f-t\right|^{1/2}\,\left|\sqrt{t_{\rm cut}^f-t}+\sqrt{t_{\rm cut}^f-t_0}\right|^2/\sqrt{t_{\rm cut}^f-t_0}$ &&
$\left(\tfrac{t_{\rm cut}^f-t}{t_{\rm cut}^f-t_0}\right)^{1/4}\left(\sqrt{t_{\rm cut}^f-t}+\sqrt{t_{\rm cut}^f-t_0}\right)$\\
$\left|t-(m_{\Lambda_b}-m_X)^2\right|^{B_f/2}$  && $\left(\sqrt{t_{\rm cut}^f-t}+\sqrt{t_{\rm cut}^f-(m_{\Lambda_b}-m_X)^2}\right)^{B_f/2}$\\
$t^{-(C_f+3)}$ && $\left(\sqrt{t_{\rm cut}^f-t}+\sqrt{t_{\rm cut}^f}\right)^{-(C_f+3)}$\\
$\big(t/(t+Q^2)\big)^{D_f}$ && $\left[\left(\sqrt{t_{\rm cut}^f-t}+\sqrt{t_{\rm cut}^f}\right)/\left(\sqrt{t_{\rm cut}^f-t}+\sqrt{t_{\rm cut}^f+Q^2}\right)\right]^{D_f}$\\
$\left|t-(m_{\Lambda_b}+m_X)^2\right|^{A_f/2}$ && $\left((m_{\Lambda_b}+m_X)^2-t\right)^{A_f/4}$\\
$\big((m^2-t)/(t+Q^2)\big)^2$ && $N_m^f(t)/\left(\sqrt{t_{\rm cut}^f-t}+\sqrt{t_{\rm cut}^f+Q^2}\right)^{2}$\\
\hline\hline
\end{tabular}
\caption{\label{tab:outerfuncreplacements}Replacements used in the construction of the outer functions. In the last row, $m$ denotes a suppression mass, and $N_m^f(t)$ is defined in Eq.~(\protect\ref{eq:Nm}).}
\end{table}
The last row of the table makes a case distinction for suppression masses on the cut versus below the cut. For $m^2\ge t_{\rm cut}^f$, one may replace $(m^2-t)^2$ by $(m^2-t)$, which is analytic and non-vanishing in the cut plane. For $m^2<t_{\rm cut}^f$, the zero would lie inside the $|z|\leq 1$ disk, and Eq.~(\ref{eq:id}) is used instead:
\begin{equation}
 N_m^f(t)=\begin{cases} m^2-t, & m^2\ge t_{\rm cut}^f,\\[2pt]
 \left(\sqrt{t_{\rm cut}^f-t}+\sqrt{t_{\rm cut}^f-m^2}\,\right)^2, & m^2<t_{\rm cut}^f.
 \end{cases}
 \label{eq:Nm}
\end{equation}
From now on, I set $Q^2=0$. The final form of the outer functions then becomes
\begin{eqnarray}
\nonumber \hat{\phi}_f(t)&=&\sqrt{\frac{1}{K_f\pi\,\hat{\mathcal{X}}_f}}\,
 \left(\frac{t_{\rm cut}^f-t}{t_{\rm cut}^f-t_0}\right)^{\!1/4}\left(\sqrt{t_{\rm cut}^f-t}+\sqrt{t_{\rm cut}^f-t_0}\right)\,
 ((m_{\Lambda_b}+m_X)^2-t)^{A_f/4}\\
\nonumber &&\times\left(\sqrt{t_{\rm cut}^f-t}+\sqrt{t_{\rm cut}^f-(m_{\Lambda_b}-m_X)^2}\right)^{B_f/2}\left(\sqrt{t_{\rm cut}^f-t}+\sqrt{t_{\rm cut}^f}\right)^{-(C_f+3)} \\
 &&\times \prod_{m\in\mathcal{M}_{\rm supp}^f}\frac{N_m^f(t)}{\left(\sqrt{t_{\rm cut}^f-t}+\sqrt{t_{\rm cut}^f}\right)^2},
\label{eq:outer}
\end{eqnarray}
where $\hat{\mathcal{X}}_f=\hat{\mathcal{X}}_\Gamma^J$ for the channel $(\Gamma, J)$ in which the form factor $f$ appears.

The values of the bound-state and suppression-factor masses used in this work for $\Lambda_b \to p$ are given in Table \ref{tab:MLbp}. For $\Lambda_b \to p$, subthreshold bound states exist only for $J^P=0^-$ and $J^P=1^-$ (the $B$ and $B^*$ mesons \cite{ParticleDataGroup:2026mpi}). The $B$ and $B^*$ contributions are included in the calculation of $\hat{\mathcal{X}}_f$ through Eqs.~(\ref{eq:chihat1pt}) and (\ref{eq:chi1pt}) for the form factors with $J^P=0^-$ and $J^P=1^-$, using $f_{B}=190$ MeV \cite{FlavourLatticeAveragingGroupFLAG:2024oxs} and using the heavy-quark symmetry relation $f_{B^*}=f_B$. The suppression mass for $J^P=1^+$ is set equal to the mass of the $B_1(5721)$ resonance \cite{ParticleDataGroup:2026mpi}, which is relatively narrow ($\Gamma\approx 30$ MeV) because $S$-wave decays are hindered by heavy-quark symmetry. The suppression factors in the other channels are not strictly necessary, because there are no other expected narrow resonances, but their inclusion is conservative. The suppression mass for $J^P=0^+$ is adopted from Ref.~\cite{Gubernari:2026sqc}, and lies in the vicinity of the expected lowest broad $S$-wave $B\pi$ resonance. The suppression masses for $J^P=0^-$ and $J^P=1^-$ are set to values near possible broad resonances associated with radial excitations of the $B$ and $B^*$.

For $\Lambda_b\to \Lambda_c$, the bound-state and suppression-factor masses are given in Table \ref{tab:MLbLc}. The known or predicted bound states below the open-flavor thresholds are included in the Blaschke factors (resonances below these thresholds are so narrow that they are treated as stable bound states here, which is consistent with neglecting $B_c^{(*)}$+multi-pion branch cuts). The masses of the lightest two $J^P=0^-$ states and of the lightest $J^P=1^-$ state are set close to the experimental values from the Particle Data Group \cite{ParticleDataGroup:2026mpi} and from ATLAS \cite{ATLAS:2026ubk}. The mass of the lightest $0^+$ state is taken from the lattice calculation of Ref.~\cite{Mathur:2018epb}, and the other masses listed in Table \ref{tab:MLbLc} are averages of the quark-model predictions of Refs.~\cite{Eichten:1994gt,Godfrey:2004ya}. One-particle contributions to $\hat{\mathcal{X}}_f$ are included only from the $0^-$ and $1^-$ ground states, using $f_{B_c}=400$ MeV and using the heavy-quark symmetry relation $f_{B_c^*}=f_{B_c}$; this value is somewhat lower than the results of lattice calculations \cite{McNeile:2012qf,Colquhoun:2015oha,Cai:2026xja} and of a recent sum-rule calculation \cite{CostaiReina:2026deh}, which is conservative. The suppression-factor masses in the $1^-$ and $0^-$ channels correspond to the masses of the lowest resonances above the open-flavor thresholds predicted by the quark models \cite{Eichten:1994gt,Godfrey:2004ya}; these resonances are expected to be broad but are included to be safe. In the $1^+$ and $0^+$ channels, the suppression-factor masses are set to the highest subthreshold bound-state masses predicted by the quark models \cite{Eichten:1994gt,Godfrey:2004ya}, because these masses are very close to the thresholds.

The values of the OPE moments $\chi_\Gamma^J(0;k+j)\big|_{\rm OPE}$ that are used to evaluate Eq.~(\ref{eq:chiOPEhat}) are listed in Tables \ref{tab:XLbp} and \ref{tab:XLbLc} and are taken from the supplemental material \cite{GubernariSuppl} of Ref.~\cite{Gubernari:2026sqc}. They comprise the perturbative contributions at next-to-leading order in $\alpha_s$ \cite{Djouadi:1993ss,Generet:2025hsv} and the next-to-next-to-leading-order terms of Ref.~\cite{Grigo:2012ji}, evaluated with the quark masses and strong coupling specified in Ref.~\cite{Gubernari:2026sqc}; quark- and gluon-condensate contributions are neglected.

\begin{table}
\begin{tabular}{ccccccccc}
\hline\hline
 $f$ & \hspace{1ex} & $J^P$ & \hspace{1ex} & $\mathcal{M}_{\rm pole}^f$ [GeV] & \hspace{1ex} & $\mathcal{M}_{\rm supp}^f$ [GeV] & \hspace{1ex} & $\hat{\mathcal{X}}_f$ \\
\hline
$f_+$, $f_\perp$ && $1^-$ && $\{ 5.324 \}$ && $\{ 5.850 \}$ && $2.29922\times 10^{-4}\:{\rm GeV}^{-2}$ \\
$f_0$            && $0^+$ && $\{ \}$       && $\{ 5.642 \}$ && $5.59685\times 10^{-3}$ \\
$g_+$, $g_\perp$ && $1^+$ && $\{ \}$       && $\{ 5.726 \}$ && $2.32310\times 10^{-4}\:{\rm GeV}^{-2}$ \\
$g_0$            && $0^-$ && $\{ 5.279 \}$ && $\{ 5.800 \}$ && $5.53386\times 10^{-3}$ \\
\hline\hline
\end{tabular}
\caption{\label{tab:MLbp}Pole masses, suppression masses, and values of $\hat{\mathcal{X}}_f$ for $\Lambda_b \to p$.}
\end{table}

\begin{table}[!h]
\begin{tabular}{ccccccccc}
\hline\hline
 $f$ & \hspace{1ex} & $J^P$ & \hspace{1ex} & $\mathcal{M}_{\rm pole}^f$ [GeV] & \hspace{1ex} & $\mathcal{M}_{\rm supp}^f$ [GeV] & \hspace{1ex} & $\hat{\mathcal{X}}_f$ \\
\hline
$f_+$, $f_\perp$ && $1^-$ && $\{ 6.339, 6.926, 7.02 \}$       && $\{ 7.28 \}$  && $1.66887\times 10^{-4}\:{\rm GeV}^{-2}$ \\
$f_0$            && $0^+$ && $\{ 6.712, 7.115 \}$             && $\{ 7.115 \}$ && $2.06989\times 10^{-3}$ \\
$g_+$, $g_\perp$ && $1^+$ && $\{ 6.745, 6.75, 7.145, 7.15 \}$ && $\{ 7.15 \}$  && $1.47518\times 10^{-4}\:{\rm GeV}^{-2}$ \\
$g_0$            && $0^-$ && $\{ 6.274, 6.872 \}$             && $\{ 7.25 \}$  && $5.59857\times 10^{-3}$ \\
\hline\hline
\end{tabular}
\caption{\label{tab:MLbLc}Pole masses, suppression masses, and values of $\hat{\mathcal{X}}_f$ for $\Lambda_b \to \Lambda_c$.}
\end{table}

\begin{table}[!h]
\begin{tabular}{ccccccccccccc}
\hline\hline
 $\Gamma,\,J$ && $\chi_\Gamma^J(0;k)$ && $\chi_\Gamma^J(0;k+1)$ && $\chi_\Gamma^J(0;k+2)$ && $\hat{\chi}_\Gamma^J(0;k)|_{\rm OPE}$ && $\hat{\chi}_\Gamma^J(0;k)|_{\rm 1pt}$ && $\Delta\hat{\chi}_\Gamma^J(0;k)$ \\
\hline
$V,\,1$ && $5.77646\times 10^{-4}$ && $8.01786\times 10^{-6}$ && $1.64902\times 10^{-7}$ && $2.2199\times 10^{-4}$ && $1.9319\times 10^{-6}$ && $9.8601\times 10^{-6}$ \\
$V,\,0$ && $1.50678\times 10^{-2}$ && $2.27559\times 10^{-4}$ && $4.86084\times 10^{-6}$ && $5.5058\times 10^{-3}$ && --- && $9.1018\times 10^{-5}$ \\
$A,\,1$ && $5.77646\times 10^{-4}$ && $8.01786\times 10^{-6}$ && $1.64902\times 10^{-7}$ && $2.2915\times 10^{-4}$ && --- && $3.1603\times 10^{-6}$ \\
$A,\,0$ && $1.50678\times 10^{-2}$ && $2.27559\times 10^{-4}$ && $4.86084\times 10^{-6}$ && $5.2584\times 10^{-3}$ && $5.5574\times 10^{-5}$ && $3.3104\times 10^{-4}$ \\
\hline\hline
\end{tabular}
\caption{\label{tab:XLbp}Susceptibilities for $\Lambda_b \to p$. The values of $\chi_\Gamma^J(0;k+j)$ are in units of ${\rm GeV}^{-2j}$ for $J=0$ and ${\rm GeV}^{-2(j+1)}$ for $J=1$. The values of $\hat{\chi}_\Gamma^J|_{\rm OPE}$, $\hat{\chi}_\Gamma^J|_{\rm 1pt}$, and $\Delta\hat{\chi}_\Gamma^J$ are dimensionless for $J=0$ and in units of ${\rm GeV}^{-2}$ for $J=1$. The numbers of subtractions are $k=1$ for $J=0$ and $k=2$ for $J=1$.}
\end{table}

\begin{table}[!h]
\begin{tabular}{ccccccccccccc}
\hline\hline
 $\Gamma,\,J$ && $\chi_\Gamma^J(0;k)$ && $\chi_\Gamma^J(0;k+1)$ && $\chi_\Gamma^J(0;k+2)$ && $\hat{\chi}_\Gamma^J(0;k)|_{\rm OPE}$ && $\hat{\chi}_\Gamma^J(0;k)|_{\rm 1pt}$ && $\Delta\hat{\chi}_\Gamma^J(0;k)$ \\
\hline
$V,\,1$ && $6.43682\times 10^{-4}$ && $8.61668\times 10^{-6}$ && $1.57876\times 10^{-7}$ && $1.7379\times 10^{-4}$ && $1.0079\times 10^{-5}$ && $3.1778\times 10^{-6}$ \\
$V,\,0$ && $6.44053\times 10^{-3}$ && $6.89302\times 10^{-5}$ && $1.01463\times 10^{-6}$ && $2.0618\times 10^{-3}$ && --- && $8.0965\times 10^{-6}$ \\
$A,\,1$ && $3.91151\times 10^{-4}$ && $3.64682\times 10^{-6}$ && $4.92825\times 10^{-8}$ && $1.4708\times 10^{-4}$ && --- && $4.3538\times 10^{-7}$ \\
$A,\,0$ && $2.36483\times 10^{-2}$ && $3.38577\times 10^{-4}$ && $6.43263\times 10^{-6}$ && $5.8276\times 10^{-3}$ && $4.5705\times 10^{-4}$ && $2.2805\times 10^{-4}$ \\
\hline\hline
\end{tabular}
\caption{\label{tab:XLbLc}Like Table \ref{tab:XLbp}, but for $\Lambda_b \to \Lambda_c$.}
\end{table}

\subsection{\label{sec:chiralcontinuumkinematicfits}Fits to the lattice data}

I now describe the fits to the lattice results for the form factors using truncations of the parametrization (\ref{eq:GGparaminf}) derived in the previous section, with additional sum rules on the expansion coefficients to ensure reasonable behavior for large negative $q^2$, and with modifications to account for the dependence on the lattice spacing, the pion mass, and the volume. Unlike in Ref.~\cite{Detmold:2015aaa}, here I do not perform separate ``nominal'' and ``higher-order'' fits, and instead directly use a ``higher-order'' fit to obtain the physical-limit form factors. This has the advantage that the resulting covariance matrix of the fit parameters directly gives the total (statistical plus systematic) uncertainties. One simultaneous fit is performed to all six $\Lambda_b\to p$ helicity form factors, and another simultaneous fit is performed to all six $\Lambda_b\to\Lambda_c$ helicity form factors. I set $t_0=q^2_{\rm max}=(m_{\Lambda_b} - m_X)^2$. The fits use the functions
\begin{eqnarray}
\nonumber f(q^2) &=& \frac{1}{\mathcal{P}_f(q^2)\hat{\phi}_f(q^2)}
\bigg[ a_0^f\bigg(1+c_0^f \frac{m_\pi^2-m_{\pi,{\rm phys}}^2}{\Lambda_\chi^2}+\tilde{c}_0^f \frac{m_\pi^3-m_{\pi,{\rm phys}}^3}{\Lambda_\chi^3}+v_0^f \frac{m_\pi^2}{\Lambda_\chi^2}\frac{e^{-m_\pi L}}{(m_\pi L)^{3/2}}\bigg) \\
\nonumber && \hspace{15ex} +\: a_1^f\bigg(1+c_1^f\frac{m_\pi^2-m_{\pi,{\rm phys}}^2}{\Lambda_\chi^2}+\tilde{c}_1^f \frac{m_\pi^3-m_{\pi,{\rm phys}}^3}{\Lambda_\chi^3}+v_1^f \frac{m_\pi^2}{\Lambda_\chi^2}\frac{e^{-m_\pi L}}{(m_\pi L)^{3/2}}\bigg)\:z(q^2,q^2_{\rm max},t_{\rm cut}^f) \\
\nonumber && \hspace{15ex} +\:  \sum_{n=2}^{N+M_f} a_n^f\:[z(q^2,q^2_{\rm max},t_{\rm cut}^f)]^n  \bigg] \\
 && \times\: \bigg[1  + b^f\, a^2|\mathbf{p^\prime}|^2 + d^f\, a^2\Lambda_{\rm had}^2
                     + \tilde{b}^f\, a^4 |\mathbf{p^\prime}|^4
                     + \hat{d}^f\, a^3 \Lambda_{\rm had}^3
                     + \tilde{d}^f a^4 \Lambda_{\rm had}^4
                     + j^f   a^4 |\mathbf{p^\prime}|^2\Lambda_{\rm had}^2 \bigg], \hspace{5ex}  \label{eq:FFfit}
\end{eqnarray}
which in the physical limit ($a=0$, $m_\pi=m_{\pi,{\rm phys}}$, $L=\infty$) simplify to the form
\begin{equation}
 f(q^2) = \frac{1}{\mathcal{P}_f(q^2)\hat{\phi}_f(q^2)} \sum_{n=0}^{N+M_f} a_n^f\:[z(q^2,q^2_{\rm max},t_{\rm cut}^f)]^n.\label{eq:zphys}
\end{equation}
As discussed further below, additional nuisance parameters multiplying the form factors, with Gaussian priors centered around 1, are used to incorporate systematic uncertainties from the current renormalization and improvement, and from the missing isospin-breaking effects.
The parameter $a_0^{g_\perp}$ is expressed in terms of $a_0^{g_+}$ through the endpoint relation (\ref{eq:FFC3}), which becomes
\begin{eqnarray}
a_0^{g_\perp} &=& \frac{\hat{\phi}_{g_\perp}(q^2_{\rm max})}{\hat{\phi}_{g_+}(q^2_{\rm max})} a_0^{g_+}. \label{eq:a0gperp}
\end{eqnarray}
The other two endpoint relations, Eqs.~(\ref{eq:FFC1}) and (\ref{eq:FFC2}), are instead enforced by adding the penalty term
\begin{equation}
\frac{(f_+(0)-f_0(0))^2}{\sigma_{\rm EP}^2} + \frac{(g_+(0)-g_0(0))^2}{\sigma_{\rm EP}^2} 
\end{equation}
to the $\chi^2$ function, with a small $\sigma_{\rm EP}=5\times10^{-5}$. The parameters $\{ a_{N+1}^f,...,a_{N+M_f}^f \}$, where
\begin{equation}
 M_f  = \left\{ \begin{array}{ll} 3 & \text{ for } f=f_0,f_\perp,g_0,g_\perp, \\ 4 & \text{ for } f=f_+, g_+, \end{array}  \right. \label{eq:Mf}
\end{equation}
are expressed in terms of  $\{ a_{0}^f,...,a_{N}^f \}$ using the asymptotic-behavior sum rules given in Appendix \ref{sec:asymptotic}, which ensure that the form factors fall off for $q^2\to -\infty$ at least as fast as $1/(-q^2)$.

\begin{table}
 \begin{tabular}{ccc}
\hline\hline
$f$ & $\Lambda_b \to p$ & $\Lambda_b \to \Lambda_c$ \\
\hline
$f_+$     & 0.40\% & 1.34\% \\
$f_\perp$ & 0.25\% & 2.08\% \\
$f_0$     & 0.78\% & 0.67\%  \\
$g_+$     & 0.31\% & 0.48\% \\
$g_\perp$ & 0.17\% & 0.55\% \\
$g_0$     & 0.91\% & 0.41\% \\
\hline\hline
\end{tabular}
\caption{\label{tab:matchinguncertaintiesFF} Perturbative uncertainties from the residual matching factors and $O(a)$-improvement coefficients propagated to the form factors. I obtained these estimates by computing the increases in the relative statistical uncertainties of the $R_{f,i,n}(t)$ when randomly sampling the  residual matching factors and $O(a)$-improvement coefficients from Gaussian distributions with central values and widths according to Tables \protect\ref{tab:Pmatchingfactorsbu} and \protect\ref{tab:Pmatchingfactorsbc} during the bootstrap computation of the $R_{f,i,n}(t)$, and then averaging these increases over source-sink separations, momenta, and ensembles.}
\end{table}

\begin{table}
\footnotesize
\begin{tabular}{cr@{\,$\pm$\,}lr@{\,$\pm$\,}lr@{\,$\pm$\,}lr@{\,$\pm$\,}lr@{\,$\pm$\,}lr@{\,$\pm$\,}lr@{\,$\pm$\,}lr@{\,$\pm$\,}lr@{\,$\pm$\,}l}
\hline\hline
$f$ & \multicolumn{2}{c}{$a_0^f$} & \multicolumn{2}{c}{$a_1^f$} & \multicolumn{2}{c}{$a_2^f$} & \multicolumn{2}{c}{$a_3^f$} & \multicolumn{2}{c}{$a_4^f$} & \multicolumn{2}{c}{$a_5^f$} & \multicolumn{2}{c}{$a_6^f$} & \multicolumn{2}{c}{$a_7^f$} & \multicolumn{2}{c}{$a_8^f$} \\
\hline
$f_+$ & $0.0362$ & $0.0012$ & $-0.160$ & $0.014$ & $0.31$ & $0.06$ & $-0.22$ & $0.13$ & $-0.06$ & $0.17$ & $0.04$ & $0.18$ & $0.06$ & $0.18$ & $0.04$ & $0.19$ & $0.01$ & $0.19$ \\
$f_\perp$ & $0.0795$ & $0.0028$ & $-0.256$ & $0.030$ & $0.22$ & $0.12$ & $0.01$ & $0.17$ & $-0.02$ & $0.19$ & $-0.02$ & $0.19$ & $-0.01$ & $0.19$ & $0.00$ & $0.19$ & $0.00$ & $0.19$ \\
$f_0$ & $0.0688$ & $0.0020$ & $-0.212$ & $0.028$ & $0.29$ & $0.14$ & $-0.05$ & $0.24$ & $-0.12$ & $0.26$ & $-0.07$ & $0.28$ & $-0.01$ & $0.28$ & $0.04$ & $0.27$ & $0.07$ & $0.27$ \\
$g_+$ & $0.0214$ & $0.0006$ & $-0.080$ & $0.009$ & $0.07$ & $0.06$ & $-0.03$ & $0.15$ & $0.06$ & $0.20$ & $0.02$ & $0.21$ & $-0.04$ & $0.21$ & $-0.05$ & $0.22$ & $-0.03$ & $0.22$ \\
$g_\perp$ & \multicolumn{2}{c}{} & $-0.155$ & $0.024$ & $0.06$ & $0.13$ & $0.06$ & $0.19$ & $0.03$ & $0.22$ & $0.00$ & $0.23$ & $-0.01$ & $0.22$ & $-0.02$ & $0.22$ & $-0.02$ & $0.22$ \\
$g_0$ & $0.0736$ & $0.0031$ & $-0.212$ & $0.037$ & $-0.03$ & $0.15$ & $0.22$ & $0.24$ & $0.07$ & $0.27$ & $-0.01$ & $0.29$ & $-0.05$ & $0.29$ & $-0.05$ & $0.28$ & $-0.04$ & $0.28$ \\
\hline\hline
\end{tabular}
\caption{\label{tab:zfit_params_proton}Mean values and standard deviations of the accepted samples for the $z$-expansion parameters for $\Lambda_b \to p$. A machine-readable file containing these values and their covariance matrix with more digits is provided in the Supplemental Material \cite{Supplemental}. The parameter $a_0^{g_\perp}$ must be determined from $a_0^{g_+}$ using Eq.~(\protect\ref{eq:a0gperp}), and the parameters $\{ a_{N+1}^f,...,a_{N+M_f}^f \}$ with $N=8$ and $M_f$ defined in Eq.~(\protect\ref{eq:Mf}) must be evaluated using the equations given in Appendix \ref{sec:asymptotic}.}
\end{table}

\begin{table}
\begin{tabular}{cr@{\,$\pm$\,}lr@{\,$\pm$\,}lr@{\,$\pm$\,}lr@{\,$\pm$\,}lr@{\,$\pm$\,}lr@{\,$\pm$\,}l}
\hline\hline
$f$ & \multicolumn{2}{c}{$a_0^f$} & \multicolumn{2}{c}{$a_1^f$} & \multicolumn{2}{c}{$a_2^f$} & \multicolumn{2}{c}{$a_3^f$} & \multicolumn{2}{c}{$a_4^f$} & \multicolumn{2}{c}{$a_5^f$} \\
\hline
$f_+$ & $0.00718$ & $0.00017$ & $-0.048$ & $0.008$ & $0.13$ & $0.09$ & $-0.14$ & $0.20$ & $0.01$ & $0.23$ & $0.05$ & $0.25$ \\
$f_\perp$ & $0.02391$ & $0.00071$ & $-0.124$ & $0.028$ & $0.13$ & $0.16$ & $0.02$ & $0.25$ & $-0.01$ & $0.26$ & $-0.03$ & $0.25$ \\
$f_0$ & $0.03650$ & $0.00081$ & $-0.198$ & $0.038$ & $0.23$ & $0.20$ & $0.00$ & $0.32$ & $-0.03$ & $0.33$ & $-0.04$ & $0.31$ \\
$g_+$ & $0.00176$ & $0.00004$ & $-0.011$ & $0.003$ & $0.04$ & $0.05$ & $-0.05$ & $0.14$ & $0.01$ & $0.25$ & $0.02$ & $0.25$ \\
$g_\perp$ & \multicolumn{2}{c}{} & $-0.038$ & $0.015$ & $0.00$ & $0.16$ & $0.06$ & $0.27$ & $0.01$ & $0.28$ & $-0.02$ & $0.27$ \\
$g_0$ & $0.03231$ & $0.00067$ & $-0.204$ & $0.034$ & $0.22$ & $0.20$ & $0.05$ & $0.32$ & $-0.02$ & $0.33$ & $-0.05$ & $0.32$ \\
\hline\hline
\end{tabular}
\caption{\label{tab:zfit_params_Lambdac}Like Table~\protect\ref{tab:zfit_params_proton}, but for $\Lambda_b \to \Lambda_c$, which uses $N=5$.}
\end{table}

When doing the fit, the variables $z(q^2,q^2_{\rm max},t_{\rm cut}^f)$ and the terms in $\hat{\phi}_f(q^2)$ other than the suppression-mass term are evaluated using the lattice hadron masses on each ensemble, except that the $B^*$ mass is evaluated by adding the physical hyperfine splitting of 45 MeV to the lattice $B$ mass. The Blaschke factors and the suppression-mass terms in the outer functions are always evaluated using the physical hadron masses, taken to be \cite{FlavourLatticeAveragingGroupFLAG:2024oxs,ParticleDataGroup:2026mpi}
\begin{eqnarray}
 m_{\pi,{\rm phys}} &=& 0.135\:{\rm GeV}, \\
 m_{D,{\rm phys}} &=& 1.870\:{\rm GeV}, \\
 m_{B,{\rm phys}} &=& 5.279\:{\rm GeV}, \\
 m_{B^*,{\rm phys}} &=& 5.324\:{\rm GeV}, \\
 m_{p,{\rm phys}} &=& 0.938272\:{\rm GeV}, \\
 m_{\Lambda_c,{\rm phys}} &=& 2.28646\:{\rm GeV}, \\
 m_{\Lambda_b,{\rm phys}} &=& 5.61957\:{\rm GeV},
\end{eqnarray}
and with the pole and suppression-factor masses from Tables \ref{tab:MLbp} and \ref{tab:MLbLc}. In the Blaschke factors and the suppression-mass terms, $q^2$ is calculated from $|\mathbf{p^\prime}|$ using the physical baryon masses. The endpoint relation~(\ref{eq:a0gperp}) is also evaluated with the physical hadron masses.

In Eq.~(\ref{eq:FFfit}), I use the scales $\Lambda_{\rm had} = 300$ MeV and $\Lambda_\chi = 4\pi f_\pi$ (with $f_\pi =132$ MeV) such that all parameters are dimensionless. The parameters $c_0^f$, $c_1^f$, $b^f$, and $d^f$ are free fit parameters. The higher-order parameters $\tilde{c}_0^f$, $\tilde{c}_1^f$, $\tilde{b}^f$, $\hat{d}^f$, $\tilde{d}^f$, and $j^f$, which are not needed to describe the data, were constrained with Gaussian priors with the following central values and widths:
\begin{eqnarray}
 \tilde{c}_0^f       &=& 0 \pm 10, \\
 \tilde{c}_1^f       &=& 0 \pm 10, \\
 \tilde{b}^f         &=& \left\{\begin{array}{ll} 0\pm10\,(1/3)^4, & \text{ for } \Lambda_b \to p, \\ 0\pm10\,(1/2)^4, & \text{ for } \Lambda_b \to \Lambda_c, \end{array}\right.  \\
 \hat{d}^f           &=& 0 \pm 10, \\
 \tilde{d}^f         &=& 0 \pm 10, \\
 j^f                 &=& \left\{\begin{array}{ll} 0\pm10\,(1/3)^2, & \text{ for } \Lambda_b \to p, \\ 0\pm10\,(1/2)^2, & \text{ for } \Lambda_b \to \Lambda_c. \end{array}\right.
\end{eqnarray}
The factors of $(1/3)^n$ in the prior widths of the coefficients of discretization-error terms proportional to $|\mathbf{p^\prime}|^n$ are motivated by the physical picture that the quarks/gluons in the proton on average carry only some fraction of the momentum $\mathbf{p^\prime}$, estimated to be of order $1/3$ \cite{Detmold:2016pkz}. In the $\Lambda_c$, the charm quark may carry a larger fraction of the momentum, so the prior widths are computed with a factor of $(1/2)^n$ instead.

By including the higher-order terms with priors limiting them to be not unnaturally large, systematic uncertainties from such higher-order effects are incorporated in the final form-factor results. Note that the $m_\pi^3$ terms are nonanalytic in the quark mass; such terms can arise from loop corrections in chiral perturbation theory. I do not separately include $m_\pi^2\log(m_\pi^2/\mu^2)$ terms, because their dependence on the quark mass can be reasonably well mimicked by the combination of $m_\pi^2$ and $m_\pi^3$ terms in the range considered. The terms with coefficients $v_0^f$ and $v_1^f$ are new here and are intended to describe finite-volume effects using the typical behavior expected from chiral perturbation theory. I use Gaussian priors of $0\pm200$ for these fit parameters, which allows finite-volume effects of size $\lesssim 0.15\%$ to $\lesssim1.5\%$ depending on the ensemble. The fit results for these parameters are consistent with zero.

As in Ref.~\cite{Detmold:2015aaa}, to take into account the lattice-spacing uncertainties, I promoted the lattice spacings of the different ensembles to fit parameters, constrained with Gaussian priors according to the central values and uncertainties given in Table \ref{tab:ensembles}. Similarly, the lattice hadron masses are fit parameters, with the $\Lambda_b$, $p$, $\Lambda_c$, and $B$ masses constrained by their lattice results, which enter the correlated $\chi^2$ as additional data points, and with the pion masses (and the $D$ masses for $\Lambda_c$) constrained through Gaussian priors.  To include the uncertainties from the perturbative residual matching factors and $O(a)$-improvement coefficients in the fit results, I multiplied the fit functions by nuisance parameters (one per form factor) with Gaussian priors centered around 1 and with widths equal to the uncertainties shown in Table \ref{tab:matchinguncertaintiesFF}. For $\Lambda_b \to p$, I introduced further nuisance factors to the functions used for the F004, F006, and F1M ensembles to incorporate the uncertainties from the nonperturbative $Z_V^{(uu)}$ (cf.~Table \ref{tab:ZV}), which are non-negligible only in those cases. To include estimates of the systematic uncertainties from the missing isospin-breaking corrections, I included two more nuisance parameters with Gaussian priors $1\pm0.0086$, one multiplying all vector form factors and one multiplying all axial-vector form factors (the width is taken to be the same as in Ref.~\cite{Detmold:2015aaa}). Lastly, note that heavy-quark contributions to the discretization errors may have a nontrivial dependence on the heavy-quark action parameters \cite{El-Khadra:1996wdx,Oktay:2008ex,Christ:2014uea} that is not fully captured by Eq.~(\ref{eq:FFfit}). Estimates of the size of these discretization errors for the bottom action and bottom-to-light currents used here are given in Appendix E of Ref.~\cite{Farrell:2026swf}, which indicate that residual heavy-quark discretization errors that remain after continuum extrapolation are negligible compared to the other uncertainties. For the charm quarks, the additive mass renormalization is no longer negligible compared to the heavy-quark mass and must be taken into account when evaluating the mismatch functions, and I have not determined the critical bare masses. However, given how close the anisotropy parameters are to 1 for the charm quarks, I expect that the bottom-to-light estimates are reasonable also for the bottom-to-charm case.

The dispersive bounds on the $z$-expansion coefficients are
\begin{eqnarray}
D_{V,0}\leq 1,\: D_{V,1}\leq 1,\:D_{A,0}\leq 1,\: D_{A,1}\leq 1, \label{eq:DB}
\end{eqnarray}
where
\begin{eqnarray}
 D_{V,0} &=& \sum_{n=0}^{N+3} (a_n^{f_0})^2, \\
 D_{V,1} &=& \sum_{n=0}^{N+4} (a_n^{f_+})^2 + \sum_{n=0}^{N+3} (a_n^{f_\perp})^2, \\
 D_{A,0} &=& \sum_{n=0}^{N+3} (a_n^{g_0})^2, \\
 D_{A,1} &=& \sum_{n=0}^{N+4} (a_n^{g_+})^2 + \sum_{n=0}^{N+3} (a_n^{g_\perp})^2.
\end{eqnarray}
To implement the dispersive bounds, I use a generalization of the algorithm proposed in Ref.~\cite{Flynn:2023qmi}, which I apply directly to the fit of the lattice data using Eq.~(\ref{eq:FFfit}):
\begin{enumerate}
\item An initial fit is performed using Eq.~(\ref{eq:FFfit}) in which the following term is added to the $\chi^2$ function:
\begin{equation}
\frac{D_{V,0}}{\sigma^2_{D_{V,0}}} + \frac{D_{V,1}}{\sigma^2_{D_{V,1}}}+\frac{D_{A,0}}{\sigma^2_{D_{A,0}}} + \frac{D_{A,1}}{\sigma^2_{D_{A,1}}},
\end{equation}
where $\sigma_{D_{V,0}}$, $\sigma_{D_{V,1}}$, $\sigma_{D_{A,0}}$, and $\sigma_{D_{A,1}}$ are arbitrary widths of order 1 that can be tuned to optimize the efficiency of the algorithm.
\item A large number ($\sim$ $10^6$ to $10^{8}$, depending on $N$) of multivariate Gaussian random samples is generated for the $6 (N+1)-1$ $z$-expansion coefficients that are actual fit parameters, with mean given by the best-fit point and covariance matrix computed using the Hessian of $\chi^2$ at the best-fit point.
\item For each sample, it is checked whether the dispersive bounds (\ref{eq:DB}) are satisfied [this requires computing the derived coefficients $a_0^{g_\perp}$ and $\{a_{N+1}^f,...,a_{N+M_f}^f$\} using Eqs.~(\ref{eq:a0gperp}), (\ref{eq:M4j}-\ref{eq:M4jp3}), and (\ref{eq:M3j}-\ref{eq:M3jp2})]. If not, the sample is discarded. If yes, a single uniformly distributed random number $p\in[0,1]$ is drawn. Then, the sample is accepted if
\begin{eqnarray}
p&\leq& \exp\left[ \frac{D_{V,0}-1}{2\, \sigma_{D_{V,0}}^2} +  \frac{D_{V,1}-1}{2\, \sigma_{D_{V,1}}^2} + \frac{D_{A,0}-1}{2\, \sigma_{D_{A,0}}^2} +  \frac{D_{A,1}-1}{2\, \sigma_{D_{A,1}}^2} \right].
\end{eqnarray}

\end{enumerate}

One can then compute the observable of interest (such as the value of a form factor, or a decay rate depending on the form factors) for each of the accepted samples to obtain the probability distribution for the observable. I have found that the distributions are reasonably close to Gaussian, and it is sufficient to instead evaluate the form factors using the mean vector of the accepted parameter samples, and evaluate their uncertainty with derivative-based error propagation using the covariance matrix of the $z$-expansion parameters computed from the accepted samples \cite{Farrell:2026swf}. I have performed the analyses for different $z$-expansion orders $N$, and found that the central values and uncertainties of the form factors in the full semileptonic kinematic range plateau around $N=8$ for $\Lambda_b \to p$ and $N=5$ for $\Lambda_b \to \Lambda_c$, so I choose these values of $N$ for the final results. For $\Lambda_b\to p$, I used 50,000,000 initial samples and $\sigma_{D_{V,0}}=0.40$, $\sigma_{D_{V,1}}=0.25$, $\sigma_{D_{A,0}}=0.36$, $\sigma_{D_{A,1}}=0.28$, leading to 43,399 accepted samples. For $\Lambda_b \to \Lambda_c$, I used 20,000,000 initial samples and set all $\sigma_{D_{\Gamma,J}}=0.40$, leading to 39,290 accepted samples.

\vspace{2ex}

\begin{figure}
\includegraphics[width=\linewidth]{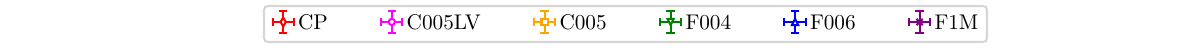}
\includegraphics[width=\linewidth]{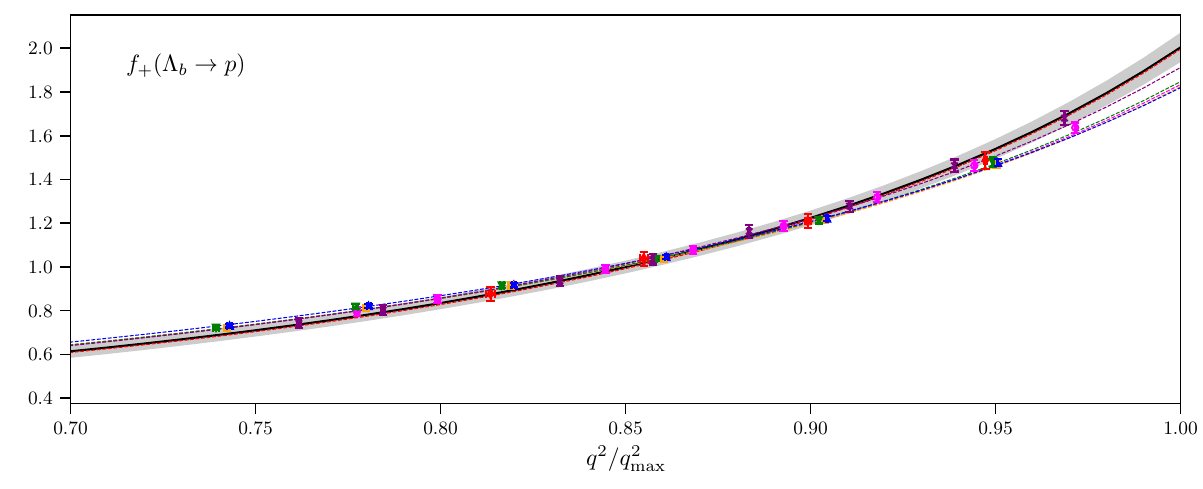}
\includegraphics[width=\linewidth]{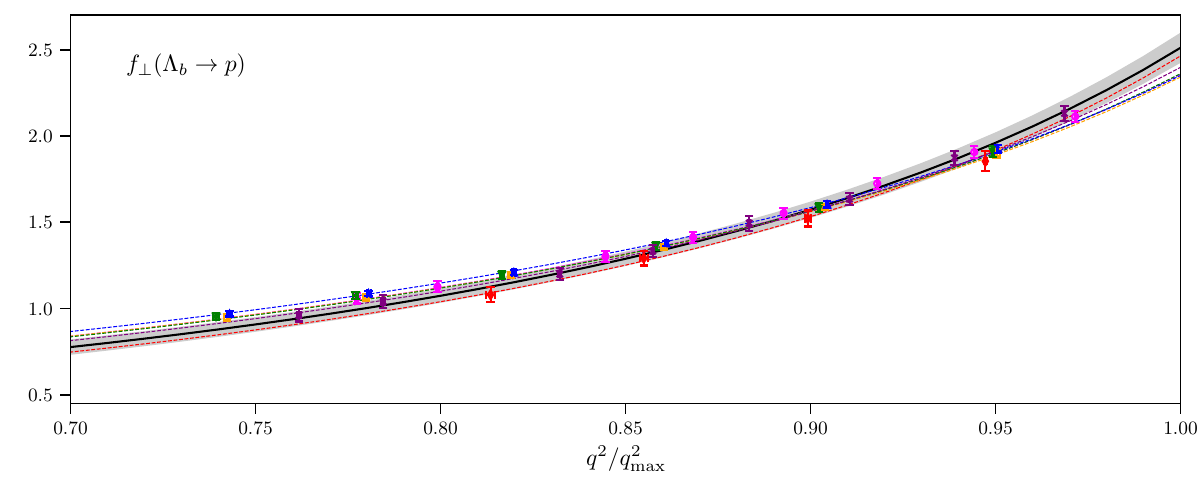}
\includegraphics[width=\linewidth]{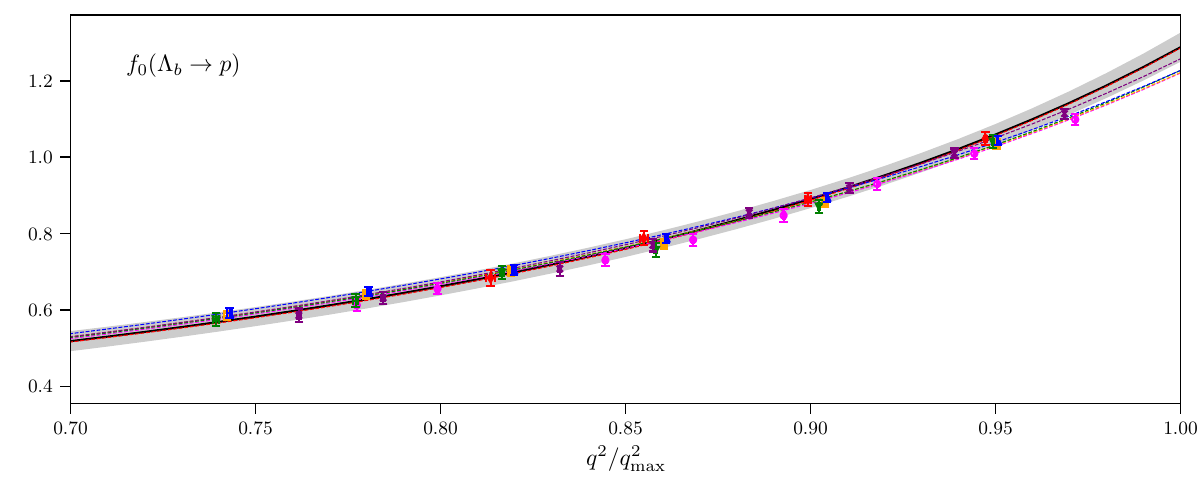}
\caption{\label{fig:vector_extrap_proton}Chiral-continuum-kinematic extrapolations of the $\Lambda_b \to p$ vector form factors. The solid black lines show the form factors in the physical limit, while the dashed lines show the fits evaluated with the individual lattice parameters and hadron masses for each ensemble. The gray bands show the total uncertainties of the physical-limit form factors.}
\end{figure}

\begin{figure}
\includegraphics[width=\linewidth]{figures/ensemble_legend.pdf}
\includegraphics[width=\linewidth]{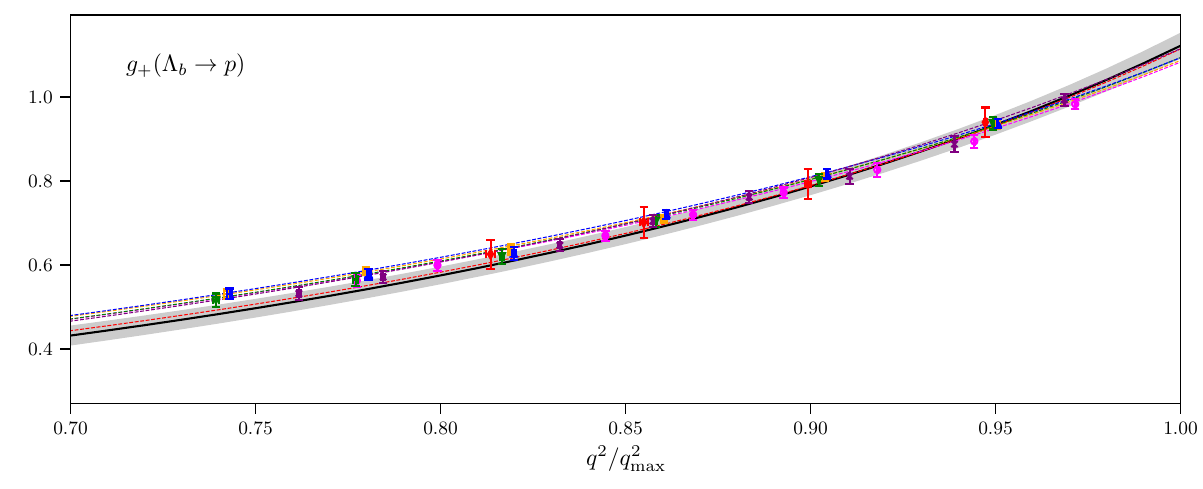}
\includegraphics[width=\linewidth]{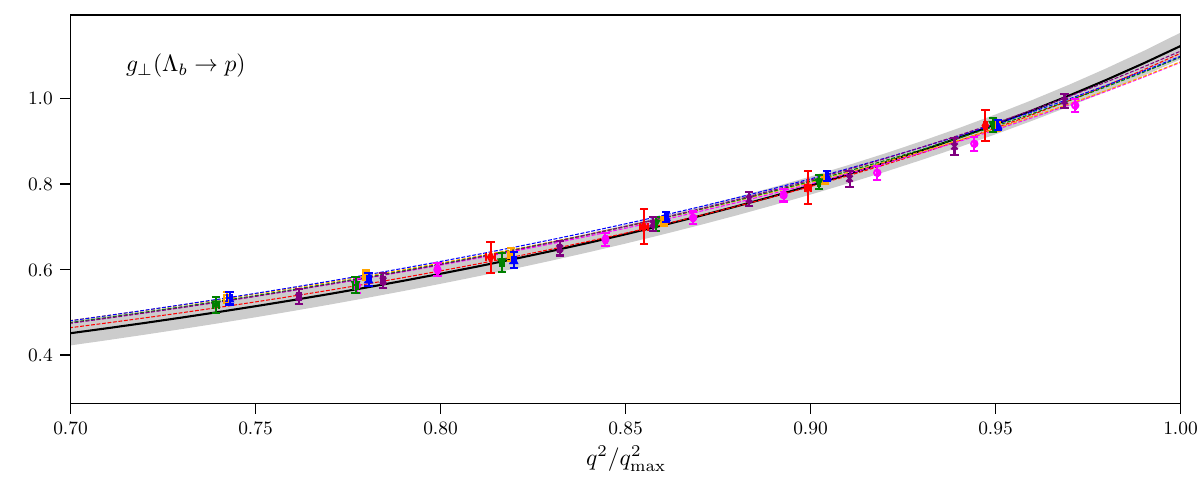}
\includegraphics[width=\linewidth]{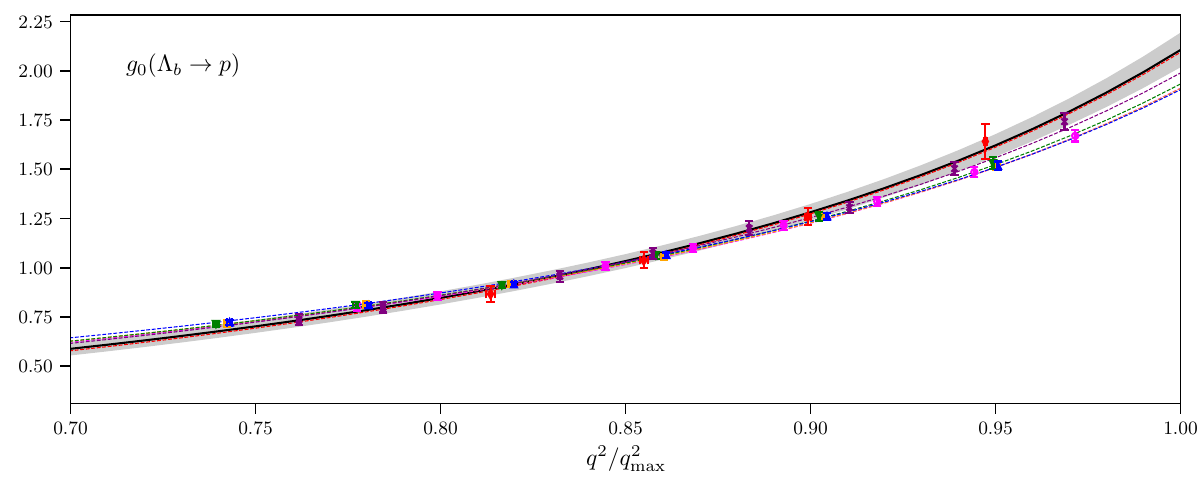}
\caption{\label{fig:axial_extrap_proton}Like Fig.~\protect\ref{fig:vector_extrap_proton}, but for the  $\Lambda_b \to p$ axial-vector form factors.}
\end{figure}

\begin{figure}
\includegraphics[width=\linewidth]{figures/ensemble_legend.pdf}
\includegraphics[width=\linewidth]{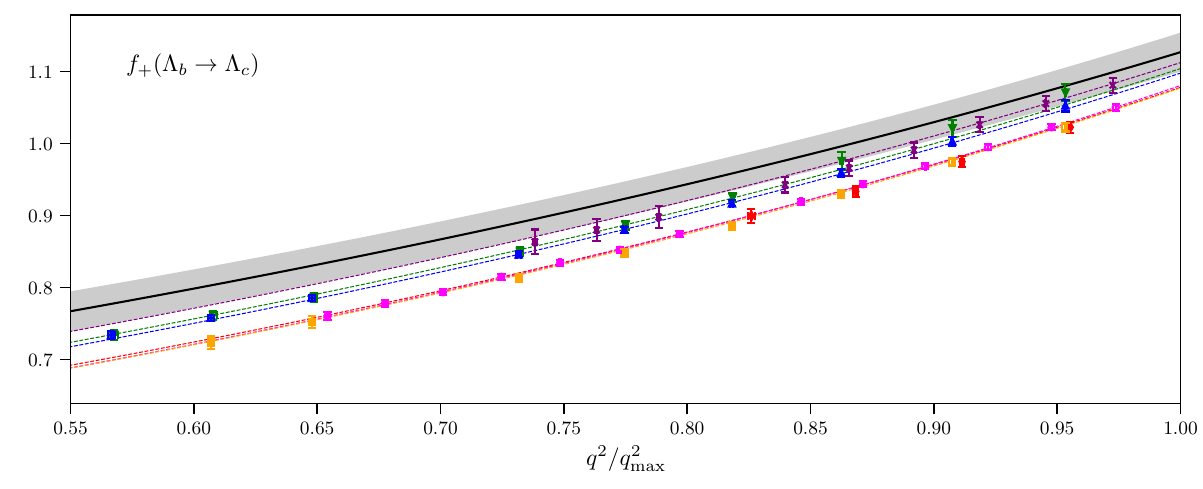}
\includegraphics[width=\linewidth]{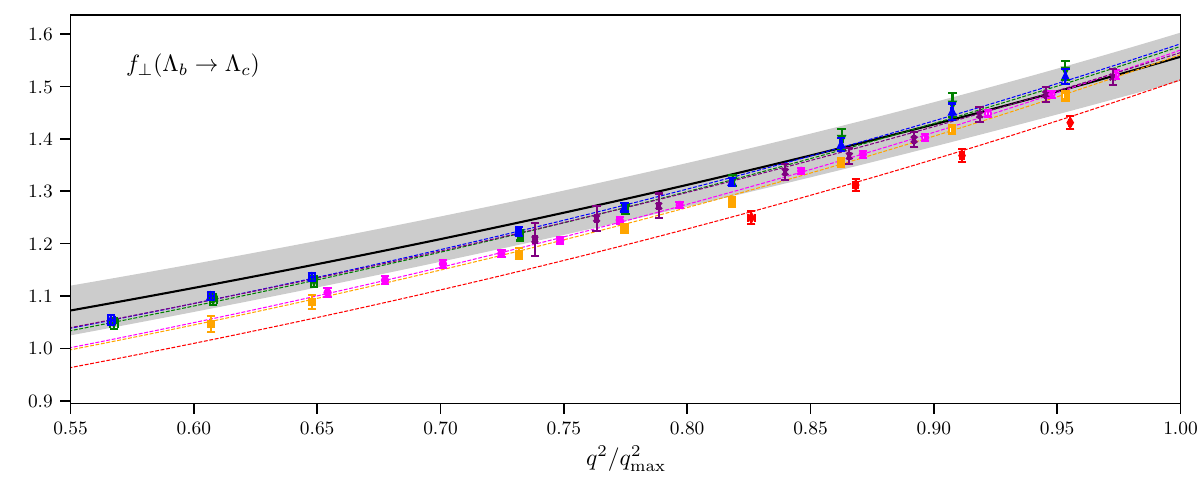}
\includegraphics[width=\linewidth]{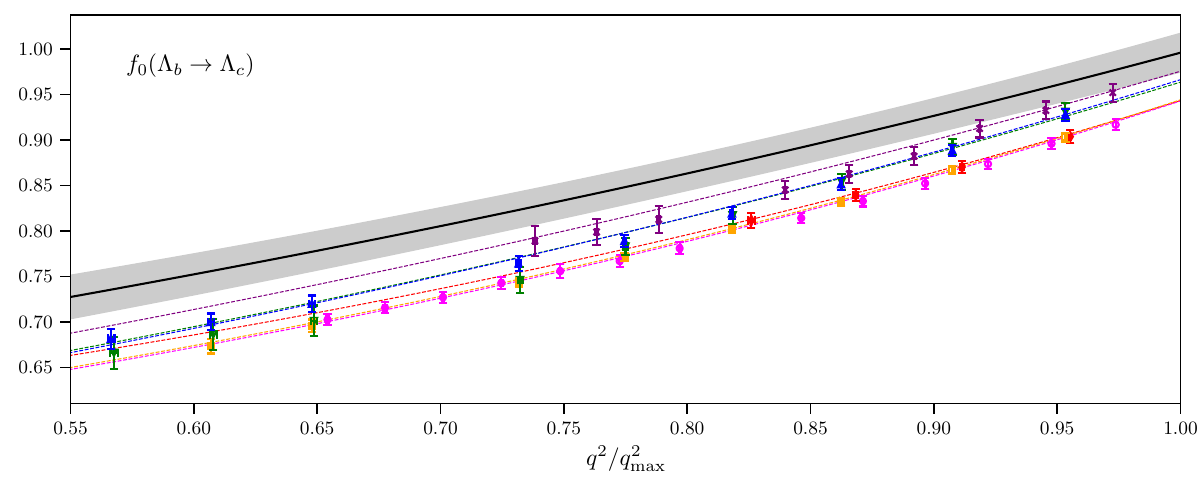}
\caption{\label{fig:vector_extrap_Lambdac}Like Fig.~\protect\ref{fig:vector_extrap_proton}, but for the $\Lambda_b \to \Lambda_c$ vector form factors.}
\end{figure}

\begin{figure}
\includegraphics[width=\linewidth]{figures/ensemble_legend.pdf}
\includegraphics[width=\linewidth]{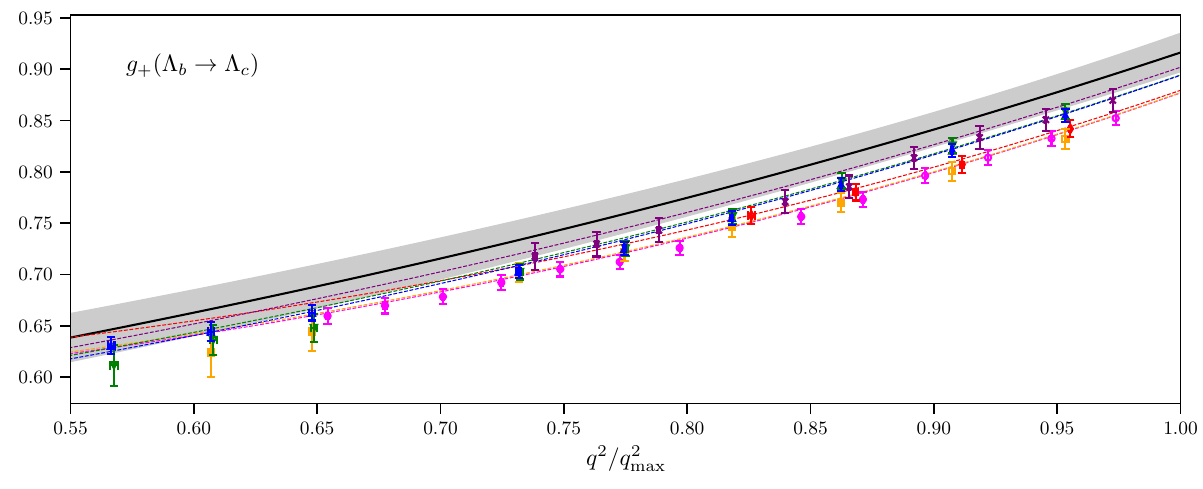}
\includegraphics[width=\linewidth]{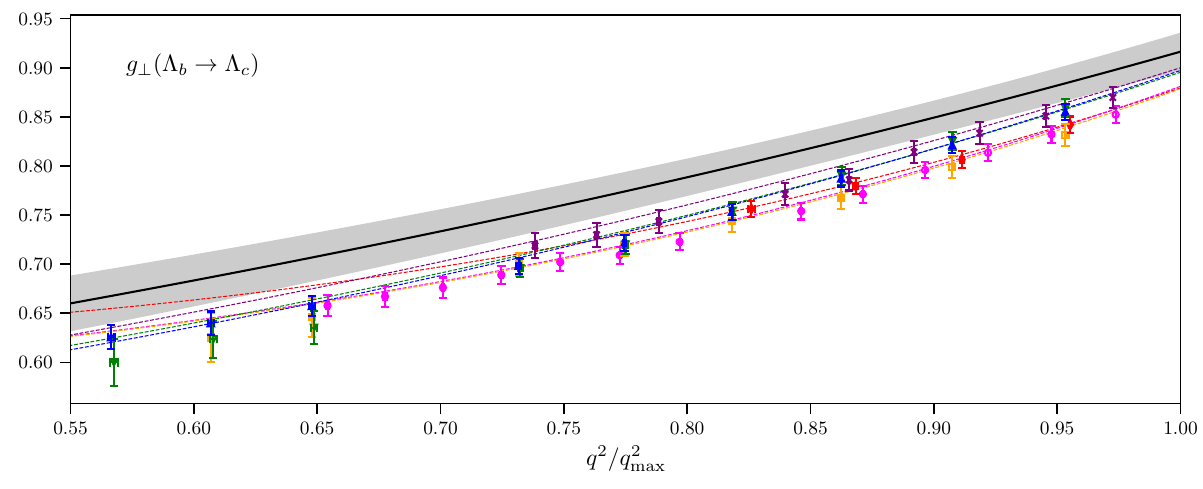}
\includegraphics[width=\linewidth]{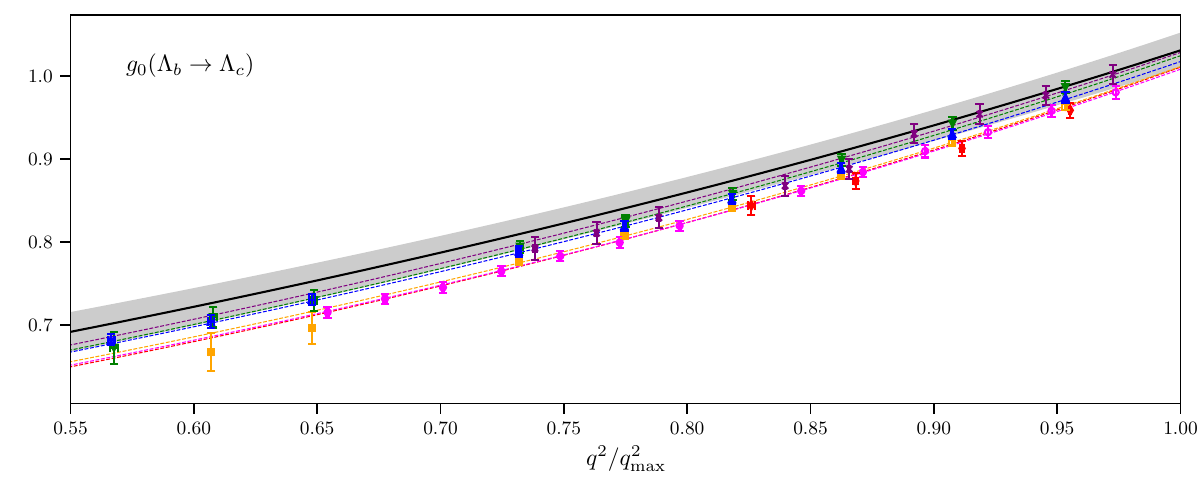}
\caption{\label{fig:axial_extrap_Lambdac}Like Fig.~\protect\ref{fig:vector_extrap_proton}, but for the $\Lambda_b \to \Lambda_c$ axial-vector form factors.}
\end{figure}

\begin{figure}
 \includegraphics[width=0.49\linewidth]{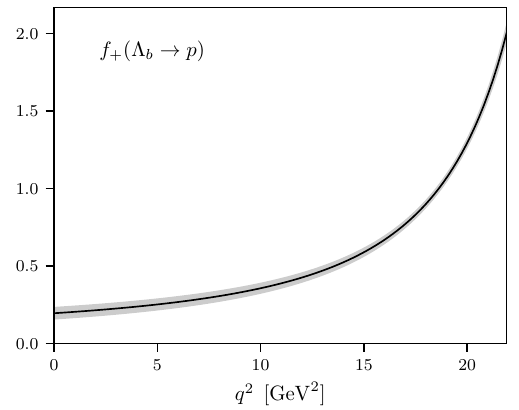}
 \includegraphics[width=0.49\linewidth]{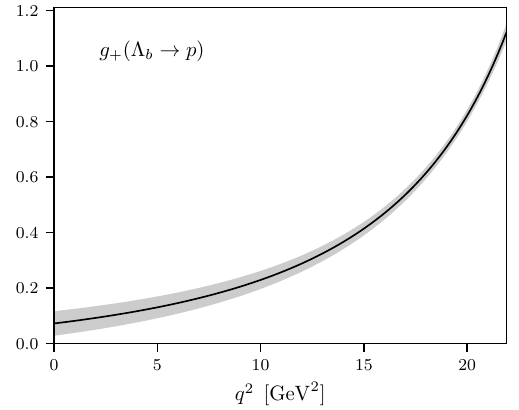}
 
 \vspace{5ex}

 \includegraphics[width=0.49\linewidth]{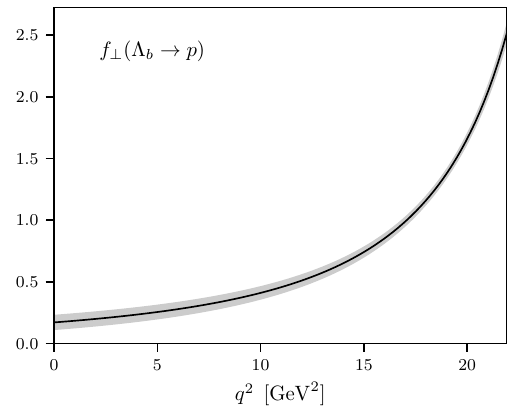}
 \includegraphics[width=0.49\linewidth]{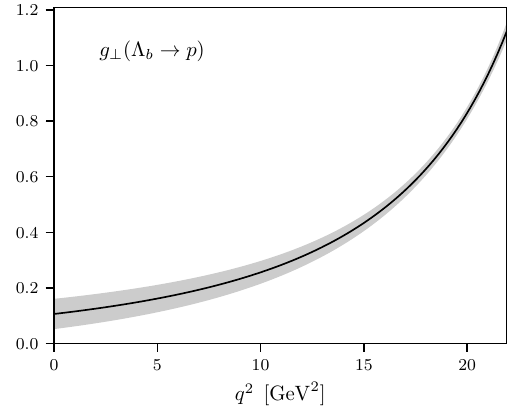}
 
 \vspace{5ex}
 
 \includegraphics[width=0.49\linewidth]{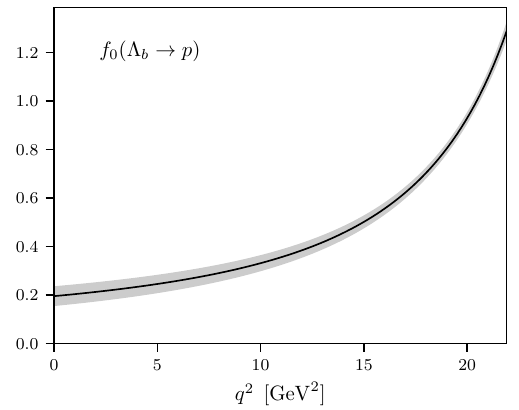}
 \includegraphics[width=0.49\linewidth]{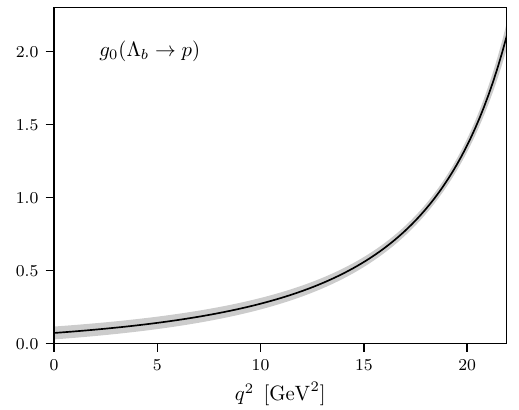}
 
 \caption{\label{fig:Lbpcontinuum}The $\Lambda_b \to p$ form factors in the physical limit, shown in the full semileptonic range.}

\end{figure}

\begin{figure}
 \includegraphics[width=0.49\linewidth]{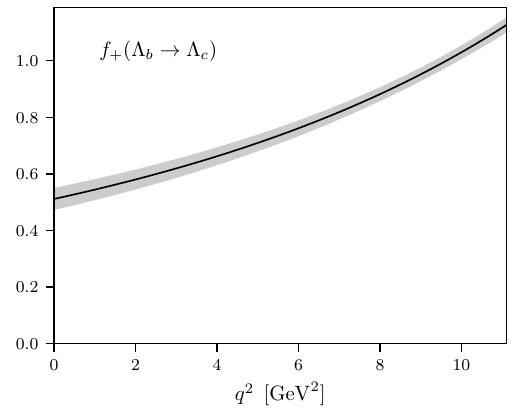}
 \includegraphics[width=0.49\linewidth]{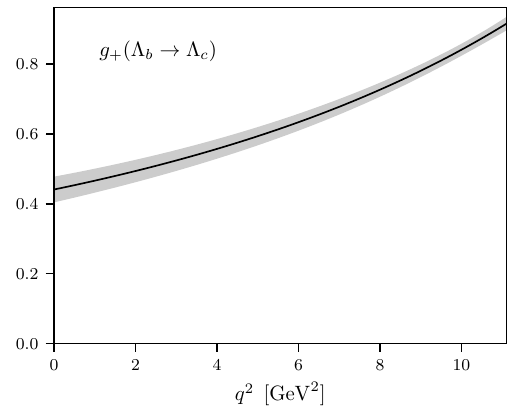}
 
 \vspace{5ex}

 \includegraphics[width=0.49\linewidth]{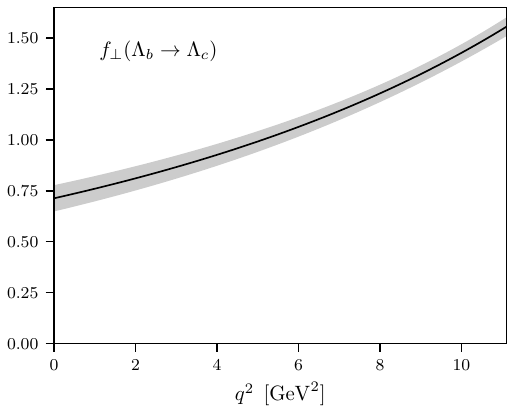}
 \includegraphics[width=0.49\linewidth]{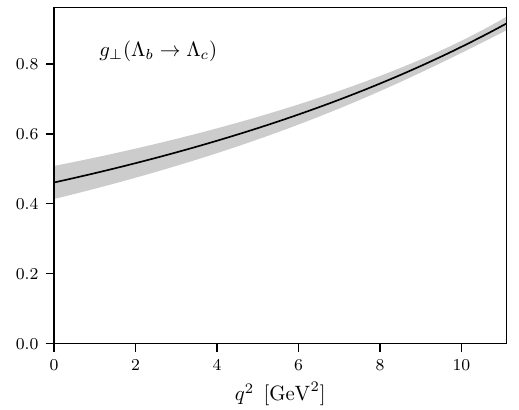}
 
 \vspace{5ex}

 \includegraphics[width=0.49\linewidth]{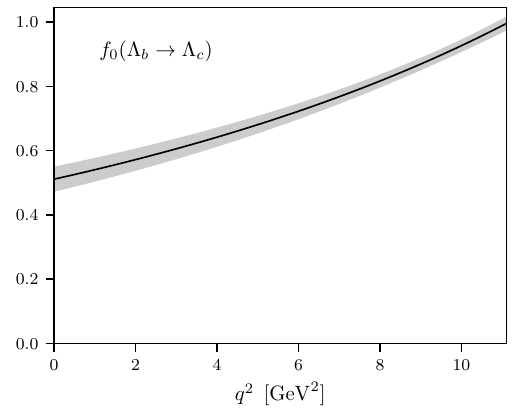}
 \includegraphics[width=0.49\linewidth]{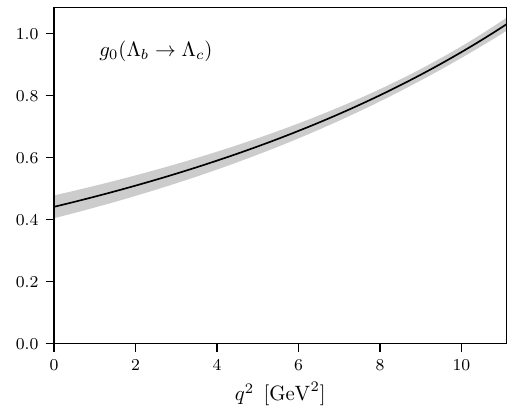}
 
 \caption{\label{fig:LbLccontinuum}The $\Lambda_b \to \Lambda_c$ form factors in the physical limit, shown in the full semileptonic range.}

\end{figure}

\noindent In the Supplemental Material \cite{Supplemental}, I provide a machine-readable HDF5 file containing, for each process,
\begin{enumerate}
\item The accepted samples from the above procedure,
\item The mean vector and covariance matrix of the accepted samples,
\item The best-fit values and covariance matrix from the initial fit in step 1 above. These are included for reproducibility and possibly different statistical processing, and should not be used directly in phenomenological applications.
\end{enumerate}
The mean vectors and standard deviations of the accepted samples are also listed in Tables \ref{tab:zfit_params_proton} and \ref{tab:zfit_params_Lambdac}. Plots of the chiral-continuum-kinematic extrapolations of the form factors are shown in Figs.~\ref{fig:vector_extrap_proton}, \ref{fig:axial_extrap_proton}, \ref{fig:vector_extrap_Lambdac}, and \ref{fig:axial_extrap_Lambdac}. The physical-limit form factors were evaluated using the mean vectors and covariance matrices of the accepted samples. Plots of the physical-limit form factors in the full semileptonic range are given in Figs.~\ref{fig:Lbpcontinuum} and \ref{fig:LbLccontinuum}. Appendix \ref{sec:additional_extrap} shows the chiral-continuum-kinematic extrapolations plotted in the full range. A comparison with results obtained from fits to the current lattice data using parametrizations like in Ref.~\cite{Farrell:2026swf}, which are dispersively bounded using the arc of the unit circle only, is given in Appendix \ref{sec:comparison_arcbounded}. A comparison with the old 2015 results from Ref.~\cite{Detmold:2015aaa} is shown in Appendix \ref{sec:comparison_2015}.

\FloatBarrier

\FloatBarrier
\section{\label{sec:dGamma}Predictions of the \texorpdfstring{$\Lambda_b \to p\ell^-\bar{\nu}_\ell$}{Lambdab to p l nu} and \texorpdfstring{$\Lambda_b \to \Lambda_c\ell^-\bar{\nu}_\ell$}{Lambdab to Lambdac l nu} decay rates and determination of \texorpdfstring{$|V_{ub}/V_{cb}|$}{|V(ub)/V(cb)|}}
\FloatBarrier

\begin{figure}
 \includegraphics[width=0.7\linewidth]{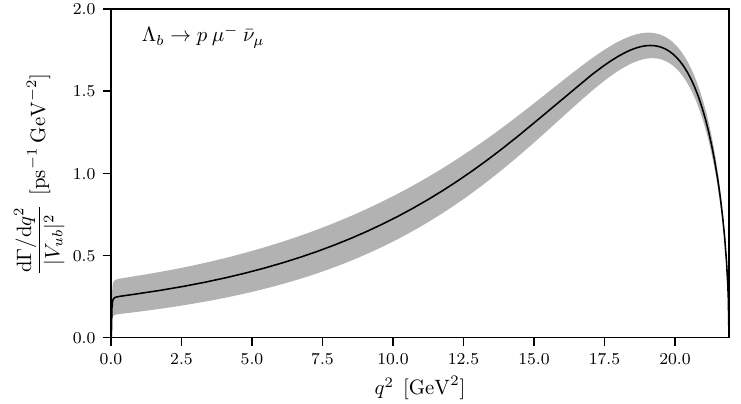}
 
 \vspace{5ex}

 \includegraphics[width=0.7\linewidth]{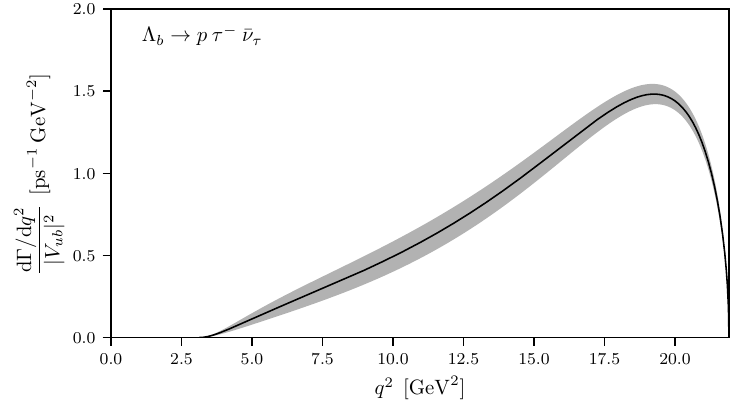}

\caption{\label{fig:dGammap}The new Standard-Model predictions of the differential $\Lambda_b \to p\: \ell^- \bar{\nu}_\ell$ decay rates divided by $|V_{ub}|^2$ for $\ell=\mu$ (top) and $\ell=\tau$ (bottom).}
 
\end{figure}

\begin{figure}
 \includegraphics[width=0.7\linewidth]{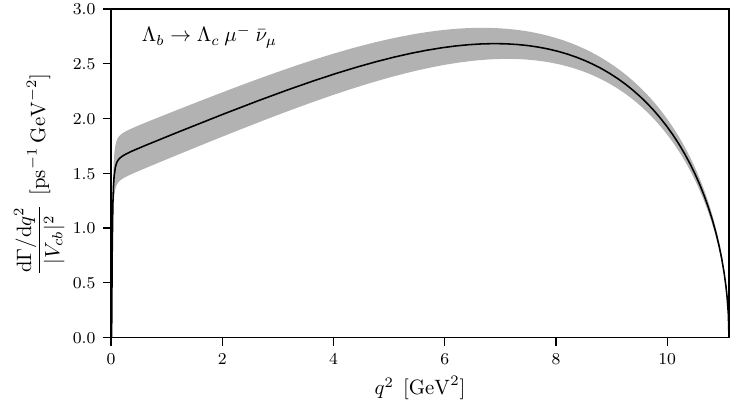}
 
 \vspace{5ex}

 \includegraphics[width=0.7\linewidth]{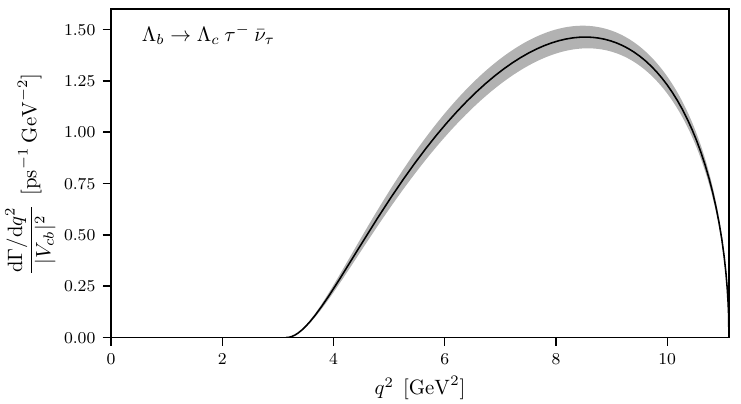}

\caption{\label{fig:dGammaLc}The new Standard-Model predictions of the differential $\Lambda_b \to \Lambda_c\: \ell^- \bar{\nu}_\ell$ decay rates divided by $|V_{cb}|^2$ for $\ell=\mu$ (top) and $\ell=\tau$ (bottom).}

\end{figure}

Plots of the new Standard-Model predictions of the differential $\Lambda_b \to p\: \ell^- \bar{\nu}_\ell$ and $\Lambda_b \to \Lambda_c\: \ell^- \bar{\nu}_\ell$ decay rates divided by the absolute squares of the CKM matrix elements are shown for $\ell=\mu$ and $\ell=\tau$ in Figs.~\ref{fig:dGammap} and \ref{fig:dGammaLc}. I obtained these and the following predictions using the mean vectors and covariance matrices of the accepted samples of the $z$-expansion coefficients.

The integrals of the $\Lambda_b \to p\: \mu^- \bar{\nu}_\mu$ and $\Lambda_b \to \Lambda_c\: \mu^- \bar{\nu}_\mu$ differential decay rates, divided by the absolute squares of the CKM matrix elements, over the high-$q^2$ regions considered by LHCb \cite{LHCb:2015eia} are
\begin{eqnarray}
 \zeta_{p\mu\bar{\nu}}(15\:{\rm GeV}^2)\equiv\frac{1}{|V_{ub}|^2}\int_{15\:{\rm GeV}^2}^{q^2_{\rm max}}
\frac{\mathrm{d}\Gamma (\Lambda_b \to p\: \mu^- \bar{\nu}_\mu)}{\mathrm{d}q^2} \mathrm{d} q^2 &=& (10.52 \pm 0.52)\:\:{\rm ps}^{-1}, \label{eq:zetap} \\
 \zeta_{\Lambda_c\mu\bar{\nu}}(7\:{\rm GeV}^2)\equiv\frac{1}{|V_{cb}|^2}\int_{7\:{\rm GeV}^2}^{q^2_{\rm max}}
\frac{\mathrm{d}\Gamma (\Lambda_b \to \Lambda_c\: \mu^- \bar{\nu}_\mu)}{\mathrm{d}q^2} \mathrm{d} q^2 &=& (8.86 \pm 0.35)\:\:{\rm ps}^{-1}. \label{eq:zetaLc}
\end{eqnarray}
Their ratio is
\begin{eqnarray}
 \frac{\zeta_{p\mu\bar{\nu}}(15\:{\rm GeV}^2)}{\zeta_{\Lambda_c\mu\bar{\nu}}(7\:{\rm GeV}^2)} &=& 1.188 \pm 0.075, \label{eq:zetaratio}
\end{eqnarray}
where the calculation of the uncertainty neglects the correlation between numerator and denominator. This correlation is expected to be positive, so the uncertainty given here is a conservative overestimate. Note that the correlations between the $\Lambda_b \to p$ and $\Lambda_b \to \Lambda_c$ form factors cannot be evaluated from the accepted samples of the $z$-expansion coefficients, which were obtained from independent fits.

The measurement of the ratio of the high-$q^2$ decay rates published by LHCb in 2015 \cite{LHCb:2015eia} used the normalization branching fraction
$\mathcal{B}(\Lambda_c\to p K^-\pi^+)=(6.84 \pm 0.24_{-0.27}^{+0.21})\%$ from Belle \cite{Belle:2013jfq}. Recently, the BESIII collaboration
published a new measurement of this branching fraction: $\mathcal{B}(\Lambda_c\to p K^-\pi^+)=(6.61 \pm 0.11 \pm 0.12)\%$ \cite{BESIII:2026qbp}. Using the average of the Belle and BESIII results, $\mathcal{B}(\Lambda_c\to p K^-\pi^+) = (6.65 \pm 0.15)\%$, to update the LHCb result from Ref.~\cite{LHCb:2015eia} gives
\begin{eqnarray}
 \frac{\displaystyle\int_{15\:{\rm GeV}^2}^{q^2_{\rm max}}
\frac{\mathrm{d}\Gamma (\Lambda_b \to p\: \mu^- \bar{\nu}_\mu)}{\mathrm{d}q^2} \mathrm{d} q^2}{\displaystyle\int_{7\:{\rm GeV}^2}^{q^2_{\rm max}}
\frac{\mathrm{d}\Gamma (\Lambda_b \to \Lambda_c\: \mu^- \bar{\nu}_\mu)}{\mathrm{d}q^2} \mathrm{d} q^2}&=& [0.973 \pm 0.039({\rm stat.}) \pm 0.065({\rm syst.})]\times 10^{-2}. \label{eq:LHCbupdated}
\end{eqnarray}
Dividing Eq.~(\ref{eq:LHCbupdated}) by Eq.~(\ref{eq:zetaratio}) and taking the square root yields
\begin{eqnarray}
\nonumber \frac{|V_{ub}|}{|V_{cb}|} &=& 0.0905 \pm 0.0035({\rm exp.})\pm0.0029({\rm th.})\\
  &=& 0.0905 \pm 0.0045.
\end{eqnarray}
The value of $|V_{ub}|$ obtained by multiplying this result with the 2026 Particle Data Group average $|V_{cb}|=(40.7\pm1.3)\times10^{-3}$ \cite{ParticleDataGroup:2026mpi} is
\begin{eqnarray}
 |V_{ub}| &=&(3.68\pm 0.22)\times 10^{-3}.
\end{eqnarray}
I also obtain the following new Standard-Model predictions: the fully integrated rates divided by the absolute squares of the CKM matrix elements
\begin{eqnarray}
  \Gamma (\Lambda_b \to p\: e^- \bar{\nu}_e)/|V_{ub}|^2 &=& (19.8\pm2.2)\:\:{\rm ps}^{-1}, \\
  \Gamma (\Lambda_b \to p\: \mu^- \bar{\nu}_\mu)/|V_{ub}|^2 &=& (19.8\pm2.2)\:\:{\rm ps}^{-1}, \\
  \Gamma (\Lambda_b \to p\: \tau^- \bar{\nu}_\tau)/|V_{ub}|^2 &=& (14.0\pm1.2)\:\:{\rm ps}^{-1}, \\
  \Gamma (\Lambda_b \to \Lambda_c\: e^- \bar{\nu}_e)/|V_{cb}|^2 &=& (24.8\pm1.5)\:\:{\rm ps}^{-1}, \\
  \Gamma (\Lambda_b \to \Lambda_c\: \mu^- \bar{\nu}_\mu)/|V_{cb}|^2 &=& (24.7\pm1.5)\:\:{\rm ps}^{-1}, \\
  \Gamma (\Lambda_b \to \Lambda_c\: \tau^- \bar{\nu}_\tau)/|V_{cb}|^2 &=& (7.73\pm0.32)\:\:{\rm ps}^{-1},
\end{eqnarray}
the $\tau$-vs-$\mu$ ratios
\begin{eqnarray}
 R(p)=\frac{\Gamma (\Lambda_b \to p\: \tau^- \bar{\nu}_\tau)}{\Gamma (\Lambda_b \to p\: \mu^- \bar{\nu}_\mu)} &=& 0.708 \pm 0.023, \\
 R(\Lambda_c)=\frac{\Gamma (\Lambda_b \to \Lambda_c\: \tau^- \bar{\nu}_\tau)}{\Gamma (\Lambda_b \to \Lambda_c\: \mu^- \bar{\nu}_\mu)} &=& 0.3131 \pm 0.0085,
\end{eqnarray}
and the ratio of the fully integrated and high-$q^2$ $\Lambda_b \to p\: \mu^- \bar{\nu}_\mu$ decay rates
\begin{eqnarray}
 \frac{\displaystyle\int_{m_\mu^2}^{q^2_{\rm max}}
\frac{\mathrm{d}\Gamma (\Lambda_b \to p\: \mu^- \bar{\nu}_\mu)}{\mathrm{d}q^2} \mathrm{d} q^2}{\displaystyle\int_{15\:{\rm GeV}^2}^{q^2_{\rm max}}
\frac{\mathrm{d}\Gamma (\Lambda_b \to p\: \mu^- \bar{\nu}_\mu)}{\mathrm{d}q^2} \mathrm{d} q^2}&=& 1.88 \pm 0.15
\end{eqnarray}
(this ratio can be used to convert a measurement of the high-$q^2$ rate to the full rate \cite{LHCb:2015eia}).

The LHCb collaboration published a measurement of $R(\Lambda_c)$ in 2022 \cite{LHCb:2022piu}, with the result
\begin{equation}
R(\Lambda_c)_{\rm LHCb} \:=\:  0.242 \pm 0.026({\rm stat.}) \pm 0.040({\rm syst.}) \pm 0.059({\rm ext.}),
\end{equation}
where the last uncertainty includes the uncertainty of the external branching fraction $\mathcal{B}(\Lambda_b \to \Lambda_c\: \mu^- \bar{\nu}_\mu)$, taken from DELPHI \cite{DELPHI:2003qft} and updated in Ref.~\cite{ParticleDataGroup:2020ssz}. As pointed out in Refs.~\cite{MeinelLHCP2022,Bernlochner:2022hyz}, assuming that the muonic mode is not affected by physics beyond the Standard Model, a more precise result can be obtained by instead normalizing the LHCb result $\mathcal{B}(\Lambda_b \to \Lambda_c\: \tau^- \bar{\nu}_\tau)=(1.50\pm0.16\pm0.25\pm0.23)\%$ \cite{LHCb:2022piu} to the Standard-Model prediction of $\mathcal{B}(\Lambda_b \to \Lambda_c\: \mu^- \bar{\nu}_\mu)$. Using my prediction of the decay rate together with $|V_{cb}|=(40.7\pm1.3)\times10^{-3}$ and $\tau_{\Lambda_b}=(1.465\pm0.009)\:{\rm ps}$ \cite{ParticleDataGroup:2026mpi} gives
\begin{equation}
 \mathcal{B}(\Lambda_b \to \Lambda_c\: \mu^- \bar{\nu}_\mu) = (5.99 \pm 0.53)\%
\end{equation}
and
\begin{eqnarray}
\nonumber R(\Lambda_c)_{\rm LHCb} &=& 0.250 \pm 0.027({\rm stat.}) \pm 0.042({\rm syst.}) \pm 0.044({\rm ext.}) \\
 &=& 0.250 \pm 0.067,
\end{eqnarray}
where the last uncertainty in the first line combines the uncertainties from $\mathcal{B}(\Lambda_b \to \Lambda_c\pi^-\pi^+\pi^-)$ (0.038) and from the predicted $\mathcal{B}(\Lambda_b \to \Lambda_c\: \mu^- \bar{\nu}_\mu)$ (0.022). This result is consistent with the Standard-Model prediction at the $1\sigma$ level.

\begin{figure}
 \includegraphics[width=0.7\linewidth]{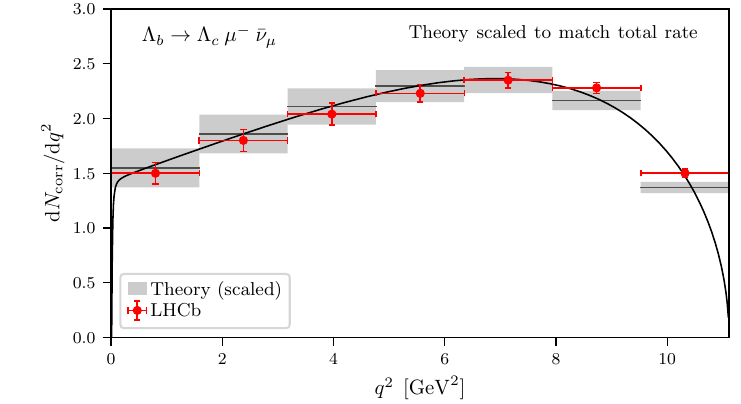}
 
 \vspace{5ex}

 \includegraphics[width=0.7\linewidth]{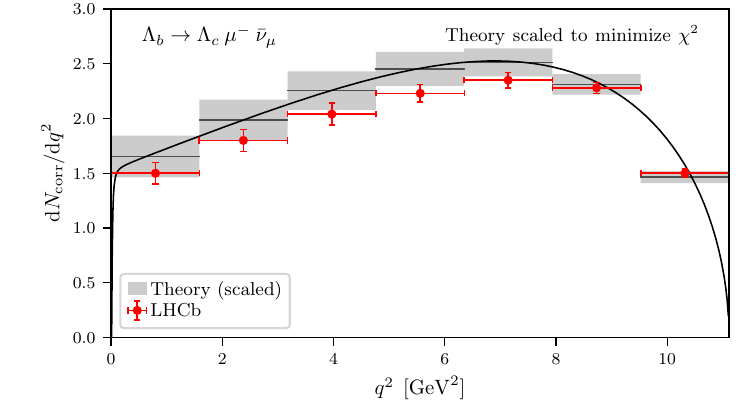}
\caption{\label{fig:shapecomparison}Comparison between the $\Lambda_b \to \Lambda_c\: \mu^- \bar{\nu}_\mu$ binned differential decay-rate shapes predicted by this lattice calculation and measured by LHCb \cite{LHCb:2017vhq}, using either the total rate (upper plot) or a correlated fit that minimizes $\chi^2$ as defined in Eq.~(\ref{eq:chisqrLHCb}) (lower plot) to determine the theory scale factor. The theory uncertainties are strongly correlated between bins, so the common offset at low and intermediate $q^2$ in the fit has low significance.}
\end{figure}

The \emph{shape} of the $\Lambda_b \to \Lambda_c\: \mu^- \bar{\nu}_\mu$ differential decay rate was also measured by LHCb using seven bins \cite{LHCb:2017vhq}. A comparison of my new lattice-QCD prediction of the shape with the LHCb measurement is shown in Fig.~\ref{fig:shapecomparison}. The top plot scales the lattice-QCD prediction to match the total number of events observed by LHCb, while the bottom plot shows a correlated fit in which the lattice-QCD prediction is scaled by the factor $\lambda$ that minimizes
\begin{equation}
 \chi^2(\lambda)=\sum_{i,j}(\text{LHCb}_i-\lambda\:\,\text{LQCD}_i)\left[(\text{CovLHCb} + \lambda^2\:\, \text{CovLQCD})^{-1}\right]_{ij}(\text{LHCb}_j-\lambda\:\,\text{LQCD}_j). \label{eq:chisqrLHCb}
\end{equation}
Here, $\text{LHCb}_i$ and $\text{LQCD}_i$ denote the experimental and theory values in each bin prior to the rescaling, and $\text{CovLHCb}_{ij}$, $\text{CovLQCD}_{ij}$ their covariances. The experimental covariance matrix given in Ref.~\cite{LHCb:2017vhq} is not exactly symmetric and was symmetrized prior to the fit. The fit has $\chi^2/{\rm dof} = 0.47$ and $p=0.83$, indicating excellent agreement.

\FloatBarrier

\section{Comparison with zero-recoil sum rules}
\label{sec:ZRSR}

In this section, I compare the $\Lambda_b \to \Lambda_c$ form-factor results at $q^2=q^2_{\rm max}$ with zero-recoil sum rules using the operator-product expansion \cite{Shifman:1994jh,Bigi:1994ga,Gambino:2010bp,Gambino:2012rd,Mannel:2015osa,Boer:2018vpx,Melic:2025tsr}. I consider the time and spatial components of the vector and axial-vector currents separately, as was also done in Ref.~\cite{Melic:2025tsr}. In the $\Lambda_b$ rest frame, I define
\begin{equation}
 I_{00}^{J}(\varepsilon_M) = \frac12\sum_{s}\sum_{X_c,\,s'} \frac{\big|\langle X_c(s')|J_0|\Lambda_b(s)\rangle\big|^2}{4\,m_{\Lambda_b} m_{X_c}}, \hspace{4ex}
 I_{kk}^{J}(\varepsilon_M) = \frac12\sum_{s}\sum_{X_c,\,s'}\sum_{k=1}^3 \frac{\big|\langle X_c(s')|J_k|\Lambda_b(s)\rangle\big|^2}{4\,m_{\Lambda_b} m_{X_c}},
\end{equation}
where $J_\mu$ is either $V_\mu=\bar{c}\gamma_\mu b$ or $A_\mu=\bar{c}\gamma_\mu\gamma_5 b$, and the sums are over all charm final states $X_c$ at rest with excitation energies $m_{X_c}-m_{\Lambda_c}\leq\varepsilon_M$. All terms in these sums are nonnegative, so that including only a subset of the final states gives a lower limit for the full sum. The contributions from the lightest three $\Lambda_c^{(*)}$ baryons, $\Lambda_c$, $\Lambda_c^*(2595)$, and $\Lambda_c^*(2625)$, are
\begin{eqnarray}
 I_{00}^{V} &=& |f_0|^2, \\
 \tfrac13 I_{kk}^{A} &=& |g_+|^2, \\
 I_{kk}^{V} &=& 3\,\big|f_{+}^{(\frac12^-)}\big|^2 + 2\,\big|f_{\perp^\prime}^{(\frac32^-)}\big|^2, \\
 I_{00}^{A} &=& \big|g_{0}^{(\frac12^-)}\big|^2,
\end{eqnarray}
where the $\Lambda_b\to \Lambda_c^*(2595)$ and $\Lambda_b\to \Lambda_c^*(2625)$ form factors are defined as in Refs.~\cite{Meinel:2021rbm,Meinel:2021mdj}, all form factors are evaluated at $q^2=q^2_{\rm max}$, and the endpoint relations $g_\perp=g_+$ and those given in Ref.~\cite{Meinel:2021mdj} for the $\frac12^-$ and $\frac32^-$ final states were used. Because of parity and rotational symmetry, the $\Lambda_c$ contributes only to $I_{00}^V$ and $I_{kk}^A$, while the negative-parity baryons $\Lambda_c^*(2595)$ and $\Lambda_c^*(2625)$ contribute only to $I_{kk}^V$ and $I_{00}^A$.

Using the $\Lambda_b\to\Lambda_c$ form factors determined here and taking the $\frac12^-$ and $\frac32^-$ contributions from Ref.~\cite{Meinel:2021mdj}, I get
\begin{eqnarray}
 I_{00}^{V} &=& 0.992 \pm 0.044, \\
 \tfrac13 I_{kk}^{A} &=& 0.840 \pm 0.036, \\
 I_{kk}^{V} &=& 0.094 \pm 0.011, \\
 I_{00}^{A} &=& 0.049 \pm 0.007.
\end{eqnarray}

The OPE through order $1/m^3$ gives \cite{Mannel:2015osa,Melic:2025tsr}
\begin{eqnarray}
 I_{00}^{V,\,{\rm OPE}}(\varepsilon_M) &=& \xi_V^{\rm pert}(\varepsilon_M,\mu)-\Delta_{1/m^2}^V(\varepsilon_M,\mu) -\Delta_{1/m^3}^V(\varepsilon_M,\mu),  \\
 \tfrac13 I_{kk}^{A,\,{\rm OPE}}(\varepsilon_M) &=& \xi_A^{\rm pert}(\varepsilon_M,\mu)-\Delta_{1/m^2}^A(\varepsilon_M,\mu) -\Delta_{1/m^3}^A(\varepsilon_M,\mu), \\
 I_{kk}^{V,\,{\rm OPE}} &=& \frac{\mu_\pi^2}{4}\left(\frac{3}{m_c^2}+\frac{3}{m_b^2}-\frac{2}{m_b m_c}\right)-\frac{\rho_D^3}{4}\left(\frac{3}{m_c^3}-\frac{3}{m_b^3}-\frac{1}{m_b m_c^2}+\frac{1}{m_b^2 m_c}\right), \label{eq:IkkVOPE} \\
 I_{00}^{A,\,{\rm OPE}} &=& \frac{\mu_\pi^2}{4}\left(\frac{1}{m_c}+\frac{1}{m_b}\right)^2-\frac{\rho_D^3}{4}\left(\frac{1}{m_c^2}-\frac{1}{m_b^2}\right)\left(\frac{1}{m_c}+\frac{1}{m_b}\right), \label{eq:I00AOPE}
\end{eqnarray}
up to corrections of order $\Lambda_{\rm had}^4/m_{c,b}^4$. The sums $I_{kk}^V$ and $I_{00}^A$ start at order $1/m^2$, and Eqs.~(\ref{eq:IkkVOPE}) and (\ref{eq:I00AOPE}) do not include $\alpha_s$ corrections. For the perturbative terms in the other two sums, I use
\begin{align}
    \xi^{\rm pert}_V(\varepsilon_M = \mu = 0.75\:{\rm GeV}) &= 1.060 \pm 0.030, \\
    \xi^{\rm pert}_A(\varepsilon_M = \mu = 0.75\:{\rm GeV}) &= 0.960  \pm 0.020.
\end{align}
Here, $\xi^{\rm pert}_A$ contains both the $\alpha_s$ and $\alpha_s^2$ corrections \cite{Gambino:2010bp,Gambino:2012rd}, while $\xi^{\rm pert}_V$ is based on the order-$\alpha_s$ short-distance renormalization factor computed in Ref.~\cite{Uraltsev:2003ye}.
That factor was obtained for the $B\to D\ell\bar{\nu}$ decay amplitude near zero recoil, which also receives contributions from the spatial components of the vector current, whereas $I_{00}^V$ contains the squared matrix elements of the time component at zero recoil. I use the square of the factor of Ref.~\cite{Uraltsev:2003ye} as an approximation for $\xi^{\rm pert}_V$. The factor is read off from Fig.~2 of Ref.~\cite{Uraltsev:2003ye}, which gives $1.0294$ at $\mu=0.75\:{\rm GeV}$ and $1.0436$ at $\mu=0$, and I took the resulting change in its square as the uncertainty of $\xi^{\rm pert}_V$.

The power corrections in these two sums are given by \cite{Mannel:2015osa,Melic:2025tsr}
\begin{eqnarray}
 \Delta^V_{1/m^2} &=& \frac{\mu_\pi^2}{4}\left(\frac{1}{m_c}-\frac{1}{m_b}\right)^2, \\
 \Delta^V_{1/m^3} &=& \frac{\rho_D^3}{4}\left(\frac{1}{m_c}-\frac{1}{m_b}\right)^2\left(\frac{1}{m_c}+\frac{1}{m_b}\right), \\
 \Delta^A_{1/m^2} &=& \frac{\mu_\pi^2}{4}\left(\frac{1}{m_c^2}+\frac{1}{m_b^2}+\frac{2}{3\,m_b m_c}\right), \\
 \Delta^A_{1/m^3} &=& \frac{\rho_D^3}{4}\left(\frac{1}{m_c^3}+\frac{1}{m_b^3}+\frac{1}{3\,m_b m_c^2}+\frac{1}{3\,m_b^2 m_c}\right),
\end{eqnarray}
which evaluate to
\begin{align}
\Delta^V_{1/m^2}  (\varepsilon_M = \mu = 0.75\:{\rm GeV}) & = 0.037 \pm 0.005 ,\\
\Delta^V_{1/m^3}  (\varepsilon_M = \mu = 0.75\:{\rm GeV}) & = 0.009 \pm 0.004 , \\
\Delta^A_{1/m^2}  (\varepsilon_M = \mu = 0.75\:{\rm GeV}) & = 0.084 \pm 0.011 ,\\
\Delta^A_{1/m^3}  (\varepsilon_M = \mu = 0.75\:{\rm GeV}) & = 0.015 \pm 0.007 .
\end{align}
Here, I used updated values of the hadronic matrix elements. Reference~\cite{Lenz:2026hby} gives $\mu_\pi^2(\Lambda_b)=(0.483\pm0.046)\:{\rm GeV}^2$ and $\rho_D^3(\Lambda_b)=(0.171^{+0.033}_{-0.024})\:{\rm GeV}^3$ in the kinetic scheme at $\mu=1\:{\rm GeV}$. Evolving to $\mu=0.75\:{\rm GeV}$ using the three-loop relations of Ref.~\cite{Fael:2020njb} (see also Ref.~\cite{Czarnecki:1997sz} for the two-loop relations), and including the differences between the three-loop and two-loop evolution as additional uncertainties, yields $\mu_\pi^2(\Lambda_b)=(0.39\pm0.05)\:{\rm GeV}^2$ and $\rho_D^3(\Lambda_b)=(0.09\pm0.04)\:{\rm GeV}^3$. The kinetic-scheme quark masses are fixed to the central values $m_b^{\rm kin}(0.75\:{\rm GeV})=4.62\:{\rm GeV}$ and $m_c^{\rm kin}(0.75\:{\rm GeV})=1.20\:{\rm GeV}$ given in Ref.~\cite{Mannel:2015osa}.

Adding the perturbative and power-correction uncertainties in quadrature, the OPE results at $\varepsilon_M=0.75\:{\rm GeV}$ are
\begin{eqnarray}
 I_{00}^{V,\,{\rm OPE}}  &=& 1.014 \pm 0.031,  \\
 \tfrac13 I_{kk}^{A,\,{\rm OPE}}  &=& 0.861 \pm 0.024, \\
 I_{kk}^{V,\,{\rm OPE}}  &=& 0.146 \pm 0.028, \\
 I_{00}^{A,\,{\rm OPE}}  &=& 0.092 \pm 0.015,
\end{eqnarray}
where the uncertainties do not include the higher-order power corrections and, for $I_{kk}^V$ and $I_{00}^A$, do not include the missing $\alpha_s$ corrections.

The central values of the lattice results satisfy all four bounds. The $\Lambda_c$ contributions to $I_{00}^V$ and $\tfrac13 I_{kk}^A$ are below the OPE results by about $0.4\sigma$ and $0.5\sigma$, respectively, and saturate the sum rules within the uncertainties. The $\Lambda_c^*(2595)$ and $\Lambda_c^*(2625)$ contributions to $I_{kk}^V$ and $I_{00}^A$ amount to $(65\pm15)\%$ and $(53\pm12)\%$ of the OPE results, respectively, indicating that there are contributions from other final states.

In the case of $B$-meson decays, the size of $1/m^4$ and $1/m^5$ corrections has been found to be approximately 33\% of the size of the $1/m^2$ and $1/m^3$ terms \cite{Gambino:2012rd,Boer:2018vpx}. In that case, which corresponds to the axial-vector sum rule for $B\to D^*$, the $1/m^4$ and $1/m^5$ terms have the opposite sign compared to the $1/m^2$ and $1/m^3$ terms, $\Delta_{1/m^4}\approx-0.023$ and $\Delta_{1/m^5}\approx-0.013$ \cite{Gambino:2010bp,Gambino:2012rd}, and therefore increase the OPE result. If the same pattern holds for the $\Lambda_b$, the upper bound on $\tfrac13 I_{kk}^A$ would be weakened.

\section{\label{sec:conclusions}Conclusions}

I have presented a new lattice-QCD determination of the $\Lambda_b \to p$ and $\Lambda_b \to \Lambda_c$ vector and axial-vector form factors, which makes several improvements over the previous calculation published in 2015. The new calculations include three additional ensembles (one with an approximately physical pion mass, one with a finer lattice spacing, and one with another volume) and use only unitary light-quark masses with large $m_\pi L$. Further improvements include a more accurate tuning of the charm and bottom anisotropic clover action parameters, the use of model averaging in the correlation-function-ratio fits, and the use of dispersive bounds  in the chiral-continuum-kinematic extrapolations to achieve controlled uncertainties in the full kinematic range. To implement the dispersive bounds, I adapted the Gopal-Gubernari approach, which retains diagonal bounds in the presence of subthreshold branch cuts, to the case of the baryon transitions considered here. For $\Lambda_b \to p$, this approach leads to substantially smaller uncertainties at low $q^2$ compared to fits imposing only the non-diagonal arc bounds, as shown in Appendix \ref{sec:comparison_arcbounded}.

Plots comparing the new form-factor results to those from 2015 can be found in Appendix \ref{sec:comparison_2015}. For the Standard-Model predictions of the high-$q^2$ $\Lambda_b \to p \mu^-\bar{\nu}_\mu$ and $\Lambda_b \to \Lambda_c \mu^-\bar{\nu}_\mu$ decay rates without the CKM factors, the uncertainty of $\zeta_{p\mu\bar{\nu}}(15\:{\rm GeV}^2)$ is reduced from 8.8\% to 4.9\%, the uncertainty of $\zeta_{\Lambda_c\mu\bar{\nu}}(7\:{\rm GeV}^2)$ is reduced from 4.5\% to 4.0\%, and the uncertainty of their ratio is reduced from 9.8\% to 6.3\%, which means that the lattice-QCD uncertainty in the $|V_{ub}/V_{cb}|$ determination is reduced from 4.9\% to 3.2\%. The uncertainty of the Standard-Model prediction of $R(\Lambda_c)$ is reduced from 3.1\% to 2.7\%.

From the LHCb measurement of the ratio of high-$q^2$ decay rates published in 2015, with an updated normalization branching fraction that includes a new BESIII result published in 2026, I obtained $|V_{ub}/V_{cb}|=0.0905 \pm 0.0045$, which yields $|V_{ub}|=(3.68\pm 0.22)\times 10^{-3}$ when multiplied by the 2026 Particle Data Group exclusive-inclusive combination of $|V_{cb}|$. For comparison, the 2026 Particle Data Group averages of $|V_{ub}|$ from exclusive and inclusive $B$-meson decays are $|V_{ub}|_{\rm excl.} = (3.75 \pm 0.20) \times 10^{-3}$ and $|V_{ub}|_{\rm incl.} = (4.06 \pm 0.25) \times 10^{-3}$, respectively. The Standard-Model prediction of the $\tau$-vs-$\mu$ ratio $R(\Lambda_c)$ using the new form factors is $0.3131\pm0.0085$, which is consistent with the 2022 LHCb measurement.

The shape of the $\Lambda_b \to \Lambda_c \mu^-\bar{\nu}_\mu$ differential decay rate predicted by the new form factors agrees well with the LHCb measurement published in 2017. In addition, I have compared the new $\Lambda_b \to \Lambda_c$ form factors, as well as the most recent $\Lambda_b \to\Lambda_c^{*}$ form factors from lattice QCD, with zero-recoil sum rules, using updated inputs for the OPE. For $\Lambda_b \to \Lambda_c$, the central values of the relevant form factors are consistent with saturating the OPE results within the uncertainties. The $\Lambda_c^*(2595)$ and $\Lambda_c^*(2625)$ contributions to the relevant sum rules amount to $(65\pm15)\%$ and $(53\pm12)\%$ of the OPE results, respectively, indicating that there are contributions from other final states.

\makeatletter
\def\@ssect@ltx#1#2#3#4#5#6[#7]#8{%
  \def\H@svsec{\phantomsection}%
  \@tempskipa #5\relax
  \@ifdim{\@tempskipa>\z@}{%
    \begingroup
      \interlinepenalty \@M
      #6{%
       \@ifundefined{@hangfroms@#1}{\@hang@froms}{\csname @hangfroms@#1\endcsname}%
       {\hskip#3\relax\H@svsec}{#8}%
      }%
      \@@par
    \endgroup
    \@ifundefined{#1smark}{\@gobble}{\csname #1smark\endcsname}{#7}%
  }{%
    \def\@svsechd{%
      #6{%
       \@ifundefined{@runin@tos@#1}{\@runin@tos}{\csname @runin@tos@#1\endcsname}%
       {\hskip#3\relax\H@svsec}{#8}%
      }%
      \@ifundefined{#1smark}{\@gobble}{\csname #1smark\endcsname}{#7}%
      \addcontentsline{toc}{#1}{\protect\numberline{}#8}%
    }%
  }%
  \@xsect{#5}%
}%
\makeatother

\section*{Acknowledgments}

I thank the RBC and UKQCD collaborations for providing the gauge configurations. I am currently supported by the U.S. Department of Energy, Office of Science, Office of High Energy Physics under Award Number DE-SC0009913, and was supported by National Science Foundation Award Number PHY-1520996 and by the RHIC Physics Fellow Program of the RIKEN BNL Research Center during the early stages of this work. This research used resources of the National Energy Research Scientific Computing Center (NERSC), a U.S.~Department of Energy Office of Science User Facility supported by Contract Number DE-AC02-05CH11231. This research also used resources at Purdue University RCAC and at the University of Texas TACC through the Extreme Science and Engineering Discovery Environment (XSEDE) \cite{XSEDE} and the Advanced Cyberinfrastructure Coordination Ecosystem: Services \& Support (ACCESS) program \cite{10.1145/3569951.3597559}, which are supported by U.S. National Science Foundation grants ACI-1548562, 2138259, 2138286, 2138307, 2137603, and 2138296.

\section*{AI Use Disclosure}

Anthropic's Claude Fable 5.2 was used to adapt the Gopal-Gubernari parametrization to the baryon transitions considered here, and to modify codes for the chiral-continuum-kinematic extrapolations and decay-rate calculations, which were originally written by me for the arc-bounded parametrization, to use the new parametrization instead. Claude Opus 5.6 was used to update the OPE inputs for the zero-recoil sum rules, and suggested the separate treatment of the temporal and spatial components of the currents in these sum rules. Claude Opus 5.6 and 5.5, as well as Claude Sonnet 5, were used to perform straightforward tasks in the fits to the ratios $R_{f,i,n}(t)$, such as transferring parameter start values and fit ranges from one input file to another and running fits using the XMBF fit program that was written by me. Claude Opus 5.6 was used to produce some of the plots and tables, as well as the supplemental HDF5 file, from inputs provided by me. Claude Opus 5.6 was also used to find relevant literature.

\section*{Data Availability}

A machine-readable HDF5 file containing the accepted samples of the $z$-expansion coefficients, their mean values and covariance matrices, as well as the central values and covariance matrices of the $z$-expansion coefficients from the initial fits prior to the ``reweighting'' procedure, is provided in the Supplemental Material \cite{Supplemental}. The other data are available from the author upon reasonable request.

\appendix

\FloatBarrier

\section{Asymptotic-behavior constraints}
\label{sec:asymptotic}

If $\sum_{n=0}^{N+M_f} a_n^f\:[z(q^2,q^2_{\rm max},t_{\rm cut}^f)]^n$ is nonzero for $z\to 1$ ($q^2\to -\infty$), the parametrization (\ref{eq:zphys}) behaves, for $q^2\to-\infty$, like $(-q^2)^{3/4}$ times a power series in $1/\sqrt{-q^2}$ for the form factors $f_+$ and $g_+$, and like $(-q^2)^{1/4}$ times a power series in $1/\sqrt{-q^2}$ for the remaining form factors, which is inconsistent with the fall-off expected from perturbative QCD \cite{Feldmann:2011xf,Wang:2011uv,Khodjamirian:2011jp,Mannel:2011xg,Zhou:2026fui}. I therefore impose the sum rules \cite{Buck:1998kp,Becher:2005bg,Flynn:2023qmi,Farrell:2026swf}
\begin{equation}
 \left(\frac{\mathrm{d}}{\mathrm{d}z}\right)^{\!\!m}\:\sum_{n=0}^{N+M_f} a_n^f\,z^n \bigg|_{z=1}= 0\hspace{4ex}\forall m\in\{0,1,...,M_f-1\},
\end{equation}
where
\begin{equation}
 M_f  = \left\{ \begin{array}{ll} 3 & \text{ for } f=f_0,f_\perp,g_0,g_\perp, \\ 4 & \text{ for } f=f_+, g_+, \end{array}  \right.
\end{equation}
which ensures fall-off of the form factors at least as fast as $1/(-q^2)$ for $q^2\to-\infty$. Because each sum rule lowers the leading power of $-q^2$ by $1/2$, all six form factors then generically fall off like $(-q^2)^{-5/4}$.

For the form factors $f_+$ and $g_+$, the sum rules are used to express the four coefficients $a_{N+1}^f$, $a_{N+2}^f$, $a_{N+3}^f$, $a_{N+4}^f$ in terms of the lower-order coefficients. Writing
\begin{equation}
j=N+1,
\end{equation}
one obtains
\begin{eqnarray}
 a_j^f &=& -\frac{1}{6} (j+1) (j+2) (j+3) s_0^f + \frac{1}{2} (j+1) (j+2) s_1^f - \frac{1}{2} (j+1) s_2^f + \frac{1}{6} s_3^f, \label{eq:M4j} \\
 a_{j+1}^f &=& \frac{1}{2} j (j+2) (j+3) s_0^f -\frac{1}{2} (j+2) (3 j+1) s_1^f +  \frac{1}{2}(3j+2) s_2^f -\frac{1}{2} s_3^f, \\
 a_{j+2}^f &=& -\frac{1}{2} j (j+1) (j+3) s_0^f + \frac{1}{2} j (3 j+5) s_1^f - \frac{1}{2} (3 j+1) s_2^f + \frac{1}{2} s_3^f, \\
 a_{j+3}^f &=& \frac{1}{6} j (j+1) (j+2) s_0^f -\frac{1}{2} j (j+1) s_1^f + \frac{j}{2} s_2^f -\frac{1}{6} s_3^f, \label{eq:M4jp3}
\end{eqnarray}
where
\begin{eqnarray}
s_0^f &=& \sum_{n=0}^N a_n^f, \\
s_1^f &=& \sum_{n=1}^N n\,a_n^f, \\
s_2^f &=& \sum_{n=2}^N n(n-1)\,a_n^f, \\
s_3^f &=& \sum_{n=3}^N n(n-1)(n-2)\,a_n^f.
\end{eqnarray}
For the form factors $f_0$, $f_\perp$, $g_0$, and $g_\perp$, the sum rules are used to express the three coefficients $a_{N+1}^f$, $a_{N+2}^f$, $a_{N+3}^f$ in terms of the lower-order coefficients, and the solution is given by
\begin{eqnarray}
 a_j^f &=&-\frac{1}{2} (j+1) (j+2) s_0^f+(j+1) s_1^f-\frac{1}{2}s_2^f, \label{eq:M3j} \\
 a_{j+1}^f &=& j (j+2) s_0^f-(2 j+1) s_1^f+s_2^f, \\
 a_{j+2}^f&=& -\frac{1}{2} j (j+1) s_0^f+j s_1^f-\frac{1}{2}s_2^f. \label{eq:M3jp2}
\end{eqnarray}

\FloatBarrier

\section{\label{sec:additional_extrap}Additional plots of chiral-continuum-kinematic extrapolations}

\begin{figure}
\includegraphics[width=\linewidth]{figures/ensemble_legend.pdf}
\includegraphics[width=\linewidth]{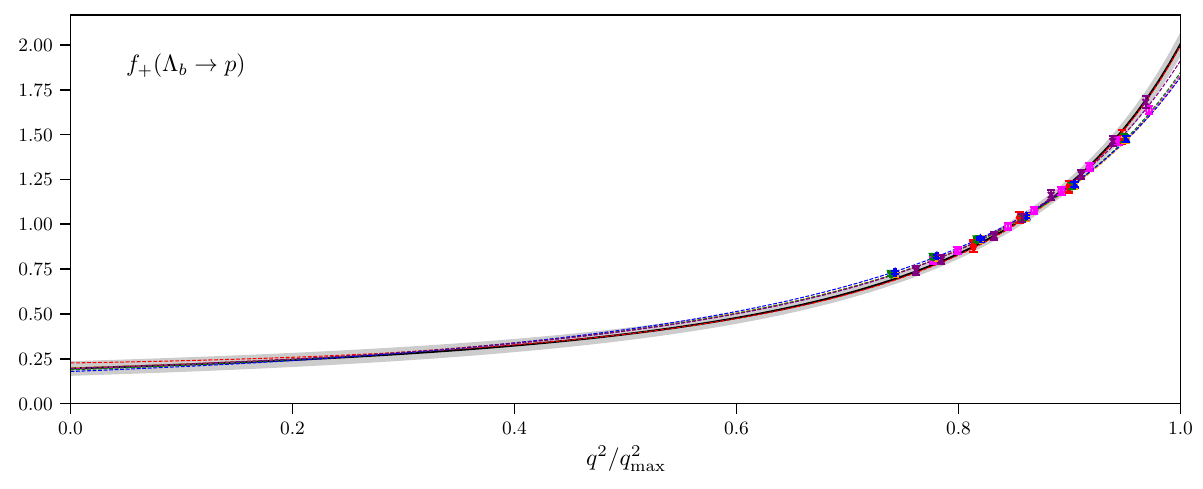}
\includegraphics[width=\linewidth]{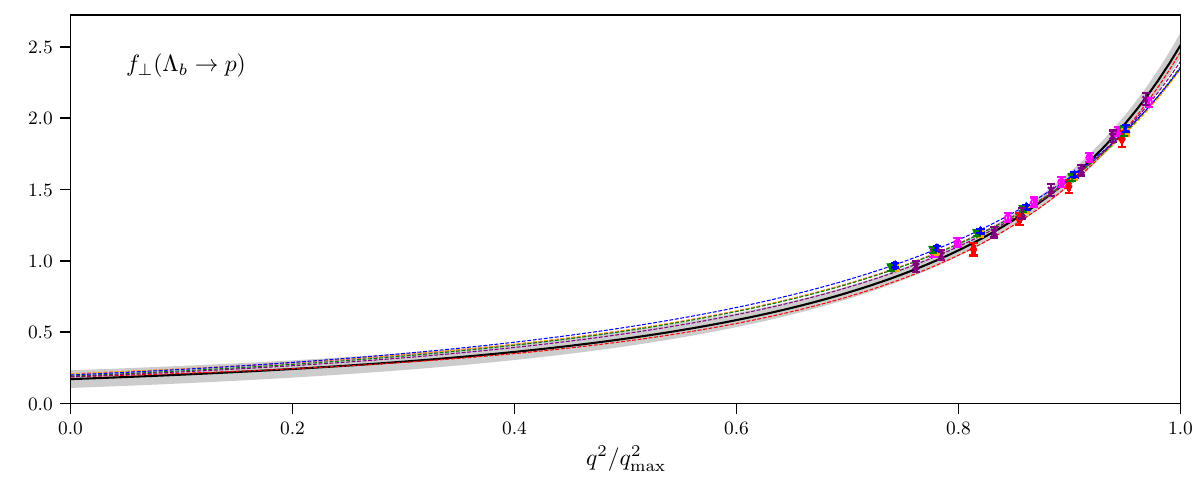}
\includegraphics[width=\linewidth]{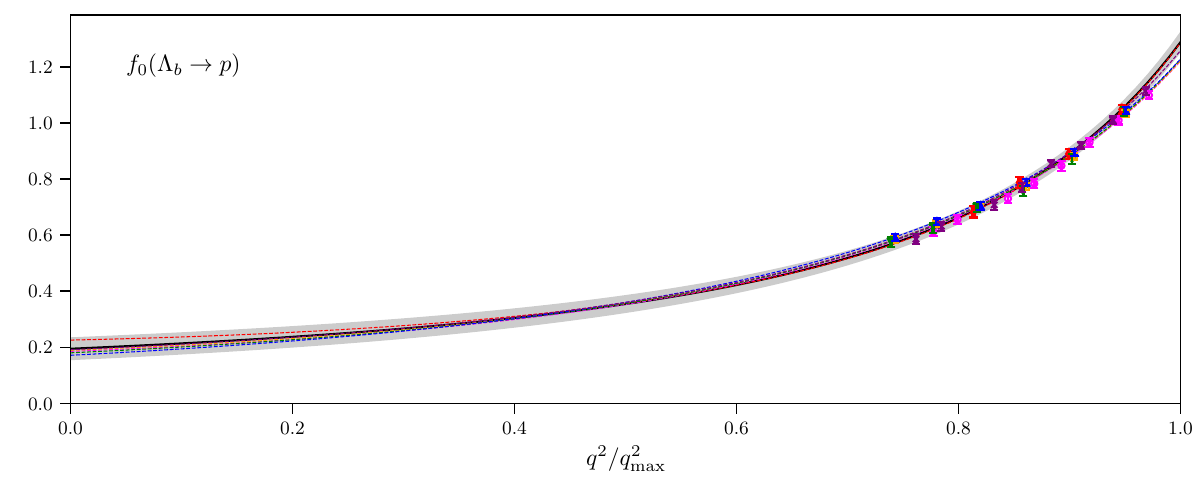}

\caption{\label{fig:vector_extrap_proton_full}Like Fig.~\protect\ref{fig:vector_extrap_proton}, but plotted in the full semileptonic range.}
\end{figure}

\begin{figure}
\includegraphics[width=\linewidth]{figures/ensemble_legend.pdf}
\includegraphics[width=\linewidth]{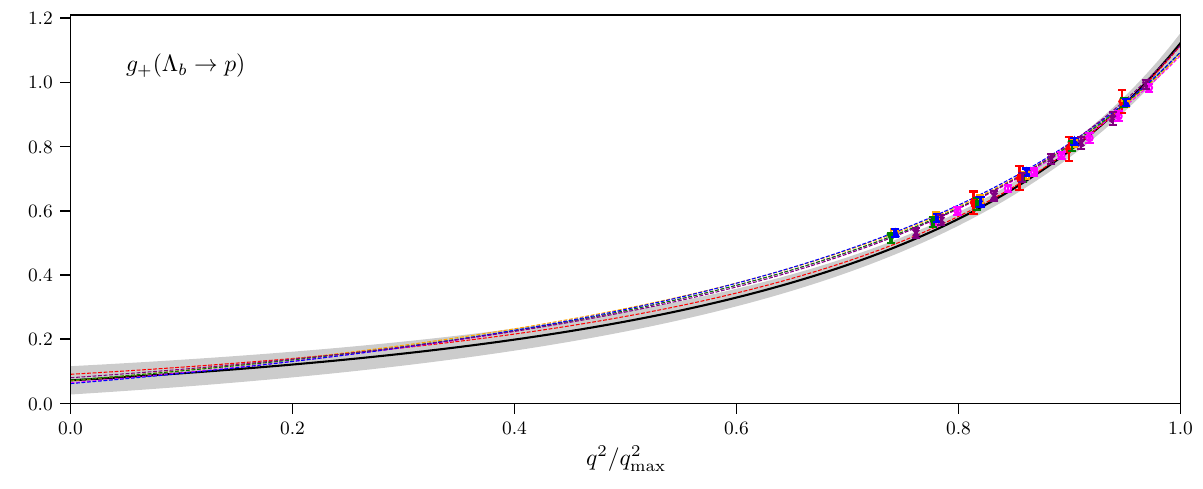}
\includegraphics[width=\linewidth]{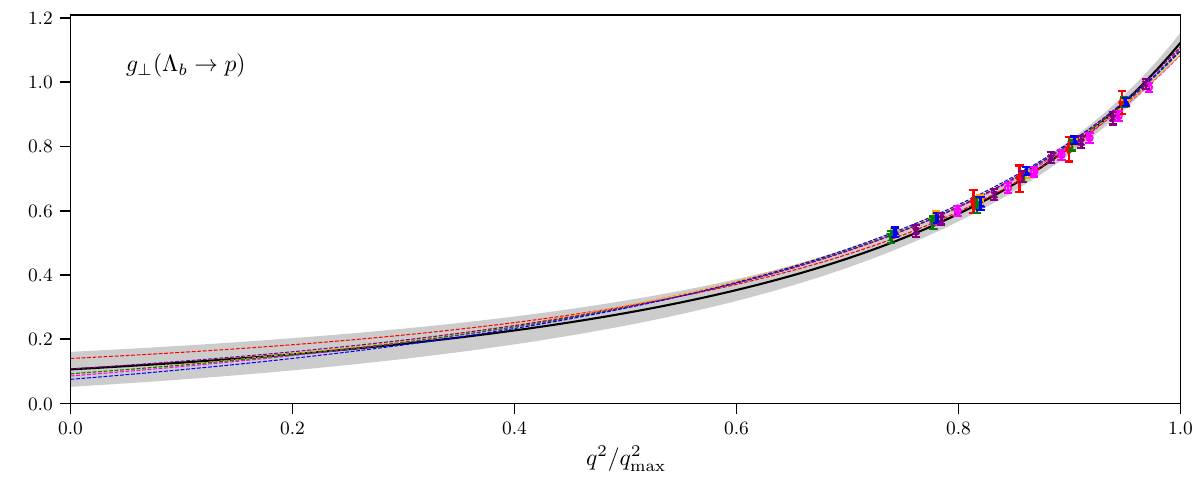}
\includegraphics[width=\linewidth]{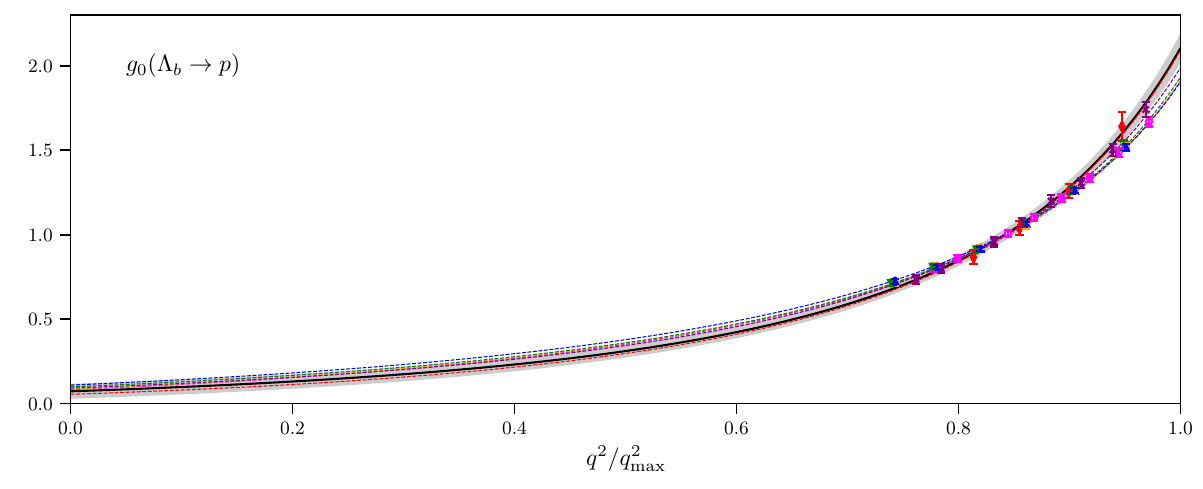}

\caption{\label{fig:axial_extrap_proton_full}Like Fig.~\protect\ref{fig:axial_extrap_proton}, but plotted in the full semileptonic range.}
\end{figure}

\begin{figure}
\includegraphics[width=\linewidth]{figures/ensemble_legend.pdf}
\includegraphics[width=\linewidth]{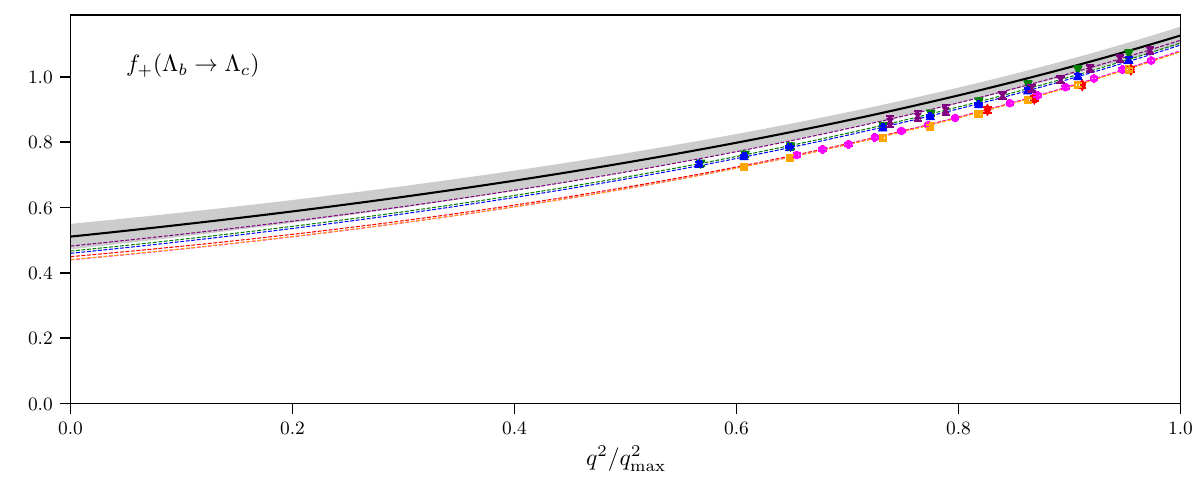}
\includegraphics[width=\linewidth]{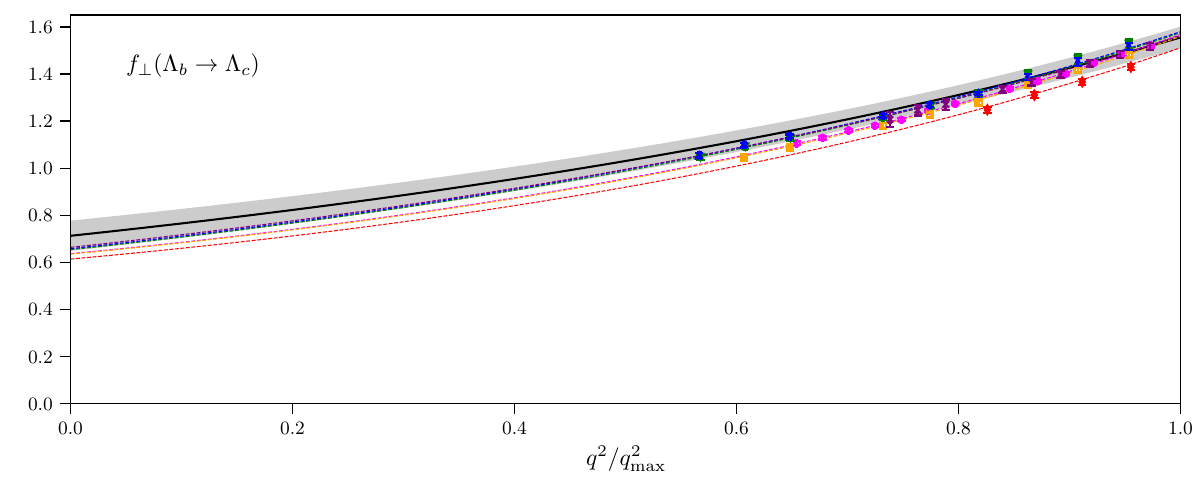}
\includegraphics[width=\linewidth]{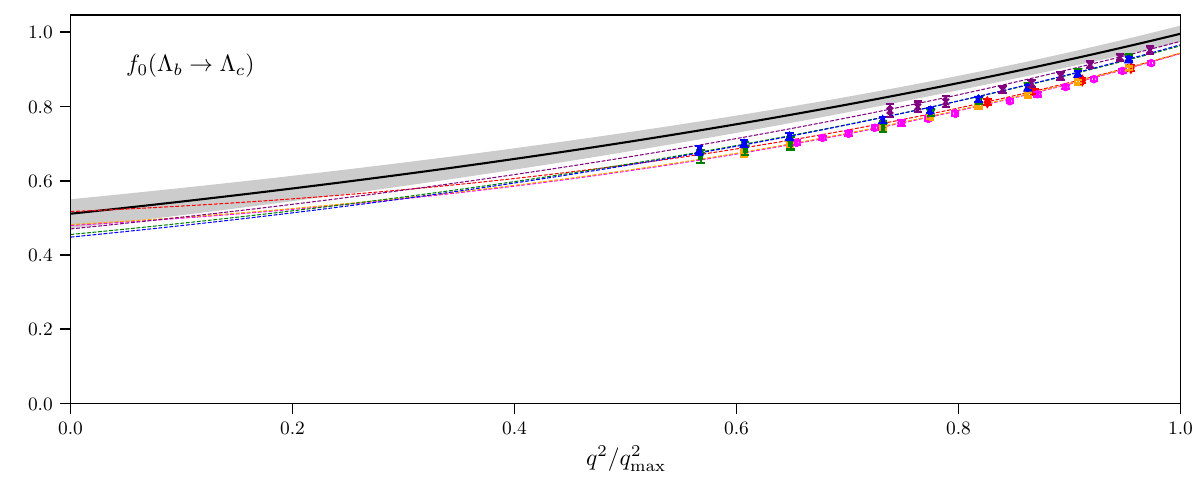}

\caption{\label{fig:vector_extrap_Lambdac_full}Like Fig.~\protect\ref{fig:vector_extrap_Lambdac}, but plotted in the full semileptonic range.}

\end{figure}

\begin{figure}
\includegraphics[width=\linewidth]{figures/ensemble_legend.pdf}
\includegraphics[width=\linewidth]{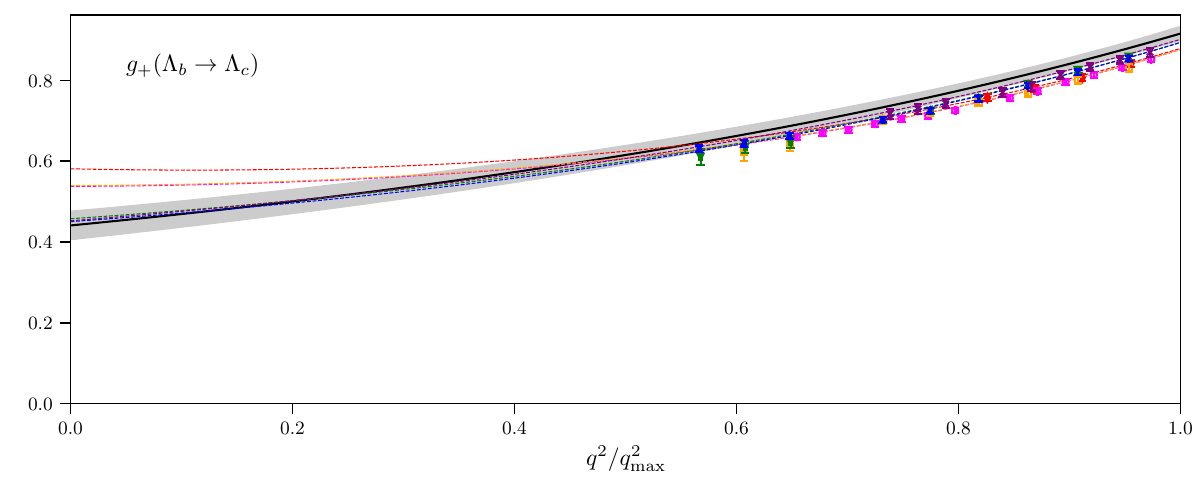}
\includegraphics[width=\linewidth]{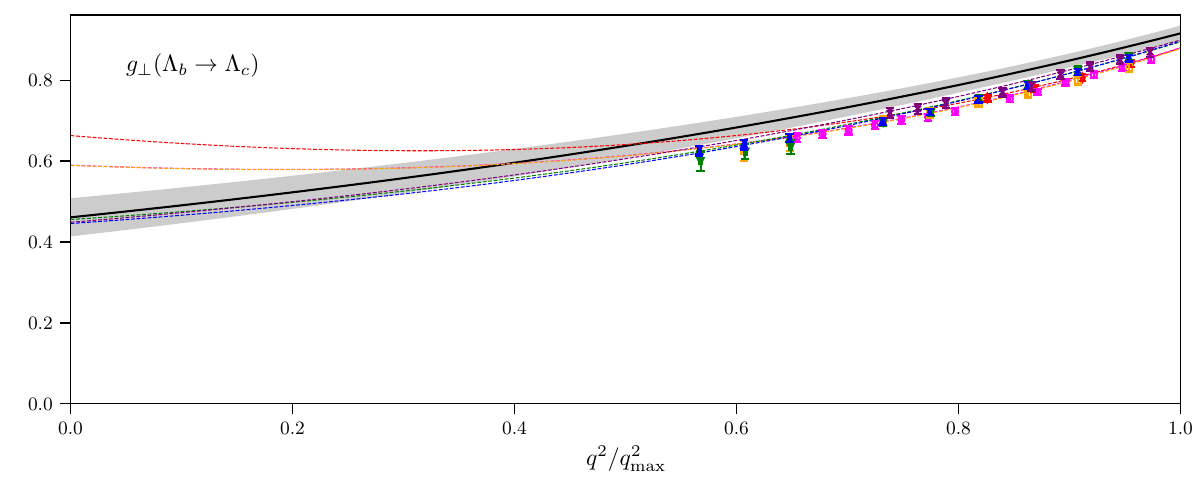}
\includegraphics[width=\linewidth]{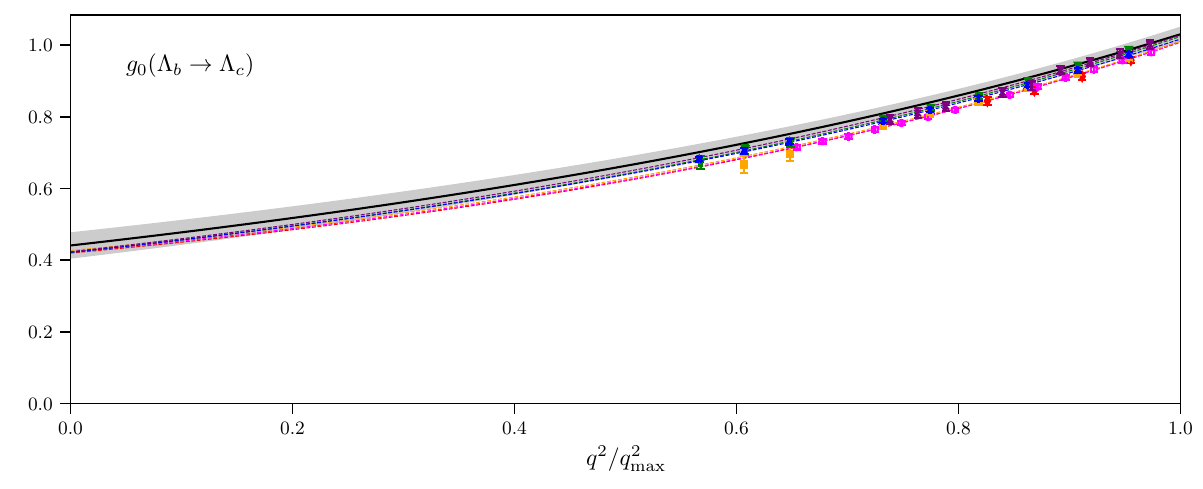}

\caption{\label{fig:axial_extrap_Lambdac_full}Like Fig.~\protect\ref{fig:axial_extrap_Lambdac}, but plotted in the full semileptonic range.}

\end{figure}

Figures \ref{fig:vector_extrap_proton_full}, \ref{fig:axial_extrap_proton_full}, \ref{fig:vector_extrap_Lambdac_full}, and \ref{fig:axial_extrap_Lambdac_full} show the chiral-continuum-kinematic extrapolations plotted in the full semileptonic range.

\FloatBarrier

\section{\label{sec:comparison_arcbounded}Comparison with the arc-bounded \texorpdfstring{$z$}{z} expansion}
\FloatBarrier
 
\begin{figure}
 \includegraphics[width=0.49\linewidth]{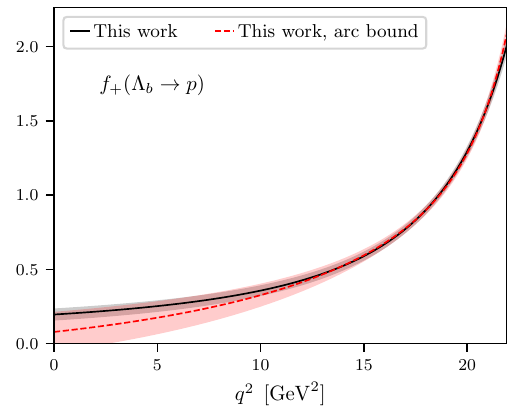}
 \includegraphics[width=0.49\linewidth]{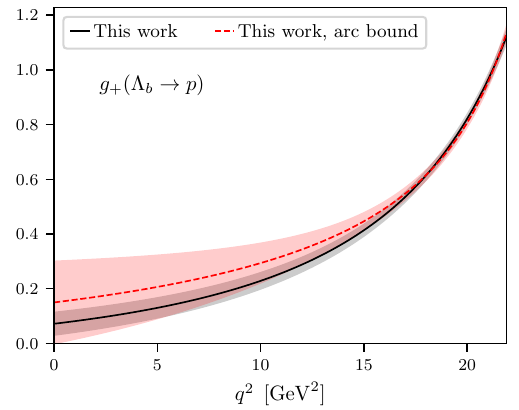}
 
 \vspace{5ex}

 \includegraphics[width=0.49\linewidth]{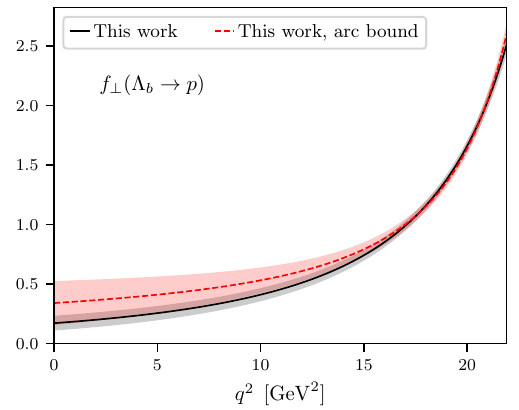}
 \includegraphics[width=0.49\linewidth]{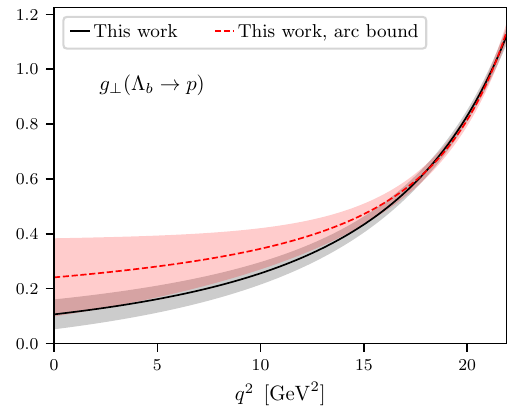}

 \vspace{5ex}

 \includegraphics[width=0.49\linewidth]{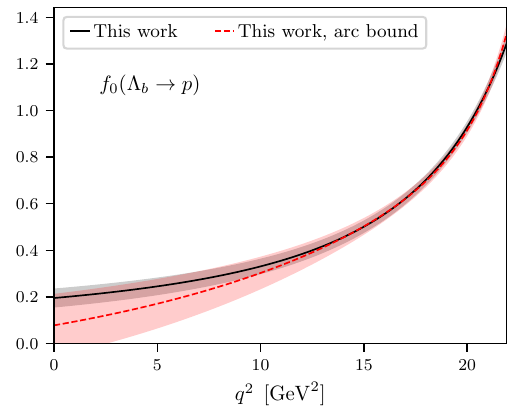}
 \includegraphics[width=0.49\linewidth]{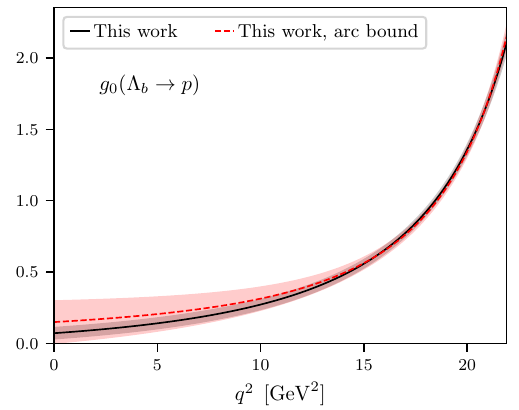}
 
 \caption{\label{fig:comparison_arcbound_Lbp}Comparison of the main results for the $\Lambda_b\to p$ form factors with those obtained from a fit to the same lattice data using a parametrization like in Ref.~\cite{Farrell:2026swf}, which is dispersively bounded using the arc of the unit circle only. }

\end{figure}

\begin{figure}
 \includegraphics[width=0.49\linewidth]{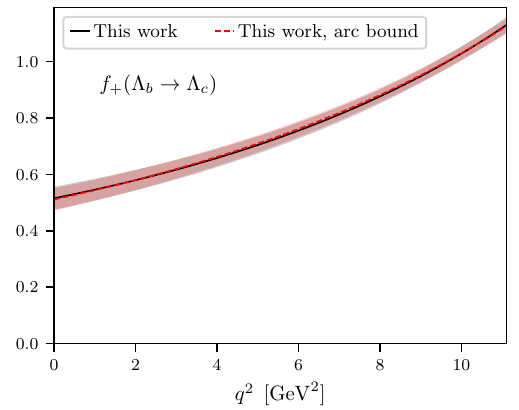}
 \includegraphics[width=0.49\linewidth]{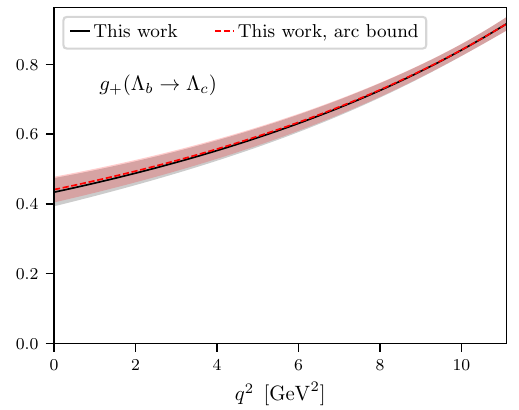}
 
 \vspace{5ex}

 \includegraphics[width=0.49\linewidth]{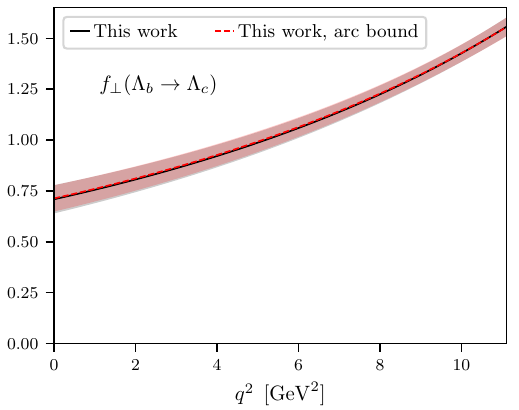}
 \includegraphics[width=0.49\linewidth]{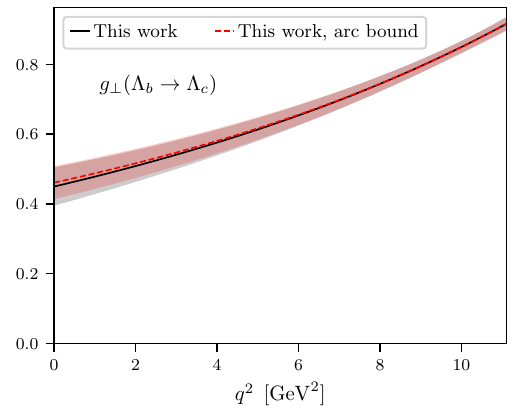}
 
 \vspace{5ex}

 \includegraphics[width=0.49\linewidth]{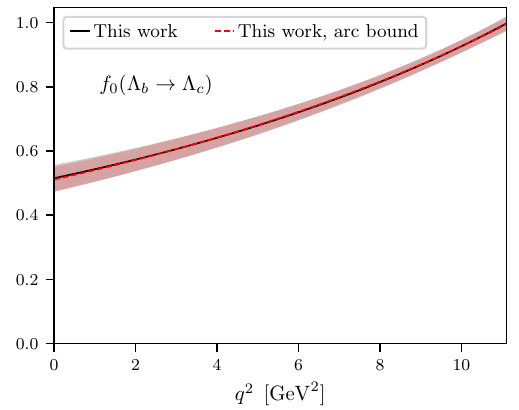}
 \includegraphics[width=0.49\linewidth]{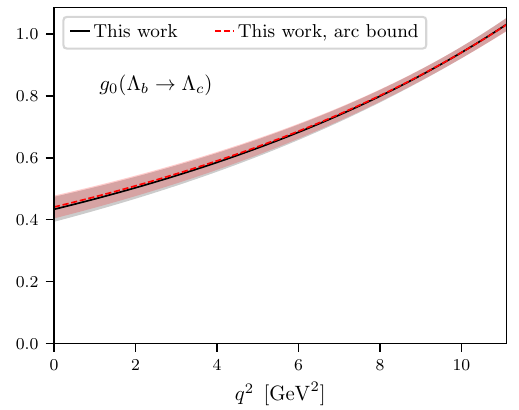}

 \caption{\label{fig:comparison_arcbound_LbLc}Like Fig.~\protect\ref{fig:comparison_arcbound_Lbp}, but for the $\Lambda_b \to \Lambda_c$ form factors.}

\end{figure}

In this section, I compare the main results for the form factors obtained in this work using the Gopal-Gubernari parametrization with results obtained from fits to the same lattice data using parametrizations like in Ref.~\cite{Farrell:2026swf}, which are dispersively bounded using the arc of the unit circle only, and which I refer to as ``arc-bounded'' here. The arc-bounded fits use functions of the same form as Eq.~(\ref{eq:FFfit}) and with the same Blaschke factors and asymptotic-behavior sum rules, but with the outer functions of Ref.~\cite{Blake:2022vfl} (which are also given in Appendix C of Ref.~\cite{Farrell:2026swf} for the form-factor names used here), and with the non-diagonal dispersive bounds as explained in Ref.~\cite{Farrell:2026swf}. For the arc-bounded fits, which do not require higher OPE moments, I used susceptibilities computed nonperturbatively in lattice QCD \cite{Martinelli:2022tte,Harrison:2024iad}, and subtracted the same one-particle contributions as in the main analysis. This gives the effective susceptibilities $\tilde{\chi}_f$ listed in Table \ref{tab:arcboundedsusceptibilities}, which can be directly inserted in place of $\chi_f$ in the outer functions in Appendix C of Ref.~\cite{Farrell:2026swf} (Refs.~\cite{Blake:2022vfl,Farrell:2026swf} use the notation $t_+$ for $t_{\rm cut}$, and these values, as well as the baryon masses, need to be replaced according to the values given in Sec.~\ref{sec:ccextrap}). The minor differences between the susceptibilities used here and in the main analysis have a negligible effect on the conclusions of this comparison. For the arc-bounded fits, I found that $N=5$ is sufficient for both $\Lambda_b\to p$ and $\Lambda_b \to \Lambda_c$. The mean values and standard deviations of the accepted samples for the $z$-expansion parameters of the arc-bounded fits are given in Tables \ref{tab:zfit_params_proton_arcbound} and \ref{tab:zfit_params_Lambdac_arcbound}, while plots comparing these fits to the main results are shown in Figs.~\ref{fig:comparison_arcbound_Lbp} and \ref{fig:comparison_arcbound_LbLc}. For the arc-bounded fits, the $z$-expansion parameters are no longer restricted to have magnitude smaller than 1, and exhibit a growth with $n$ that is permitted by the non-diagonal bounds. As can be seen in the figures, the two parametrizations yield nearly identical results for $\Lambda_b \to \Lambda_c$, but the Gopal-Gubernari parametrization yields substantially smaller uncertainties in the $\Lambda_b \to p$ form factors at low $q^2$.

\begin{table}[h]
    \begin{tabular}{ccc}
    \hline\hline
        $f$   & $\tilde{\chi}_f(\Lambda_b \to p)$ & $\tilde{\chi}_f(\Lambda_b \to \Lambda_c)$ \\
        \hline
        $f_0$ & 0.0204 & 0.00609\\ 
        $f_+$, $f_\perp$ & 0.000443068 ${\rm GeV}^{-2}$ & 0.000555908  ${\rm GeV}^{-2}$\\
        $g_0$ & 0.0221046 & 0.0196759 \\
        $g_+$, $g_\perp$ & 0.000465 ${\rm GeV}^{-2}$  & 0.000406  ${\rm GeV}^{-2}$\\ 
        \hline\hline
    \end{tabular}
    \caption{\label{tab:arcboundedsusceptibilities}Effective susceptibilities used in the outer functions for the arc-bounded fits.}
    \label{tab:OuterFunction_BMRD}
\end{table}

\begin{table}[h]
\begin{tabular}{cr@{\,$\pm$\,}lr@{\,$\pm$\,}lr@{\,$\pm$\,}lr@{\,$\pm$\,}lr@{\,$\pm$\,}lr@{\,$\pm$\,}l}
\hline\hline
$f$ & \multicolumn{2}{c}{$a_0^f$} & \multicolumn{2}{c}{$a_1^f$} & \multicolumn{2}{c}{$a_2^f$} & \multicolumn{2}{c}{$a_3^f$} & \multicolumn{2}{c}{$a_4^f$} & \multicolumn{2}{c}{$a_5^f$} \\
\hline
$f_+$ & $0.0580$ & $0.0020$ & $-0.414$ & $0.033$ & $2.27$ & $0.46$ & $-10.0$ & $3.7$ & $27$ & $13$ & $-45$ & $24$ \\
$f_\perp$ & $0.1273$ & $0.0046$ & $-0.708$ & $0.073$ & $2.45$ & $0.94$ & $-5.1$ & $6.7$ & $6$ & $19$ & $-5$ & $30$ \\
$f_0$ & $0.0989$ & $0.0030$ & $-0.624$ & $0.066$ & $3.29$ & $0.88$ & $-13.5$ & $5.8$ & $31$ & $16$ & $-43$ & $25$ \\
$g_+$ & $0.0385$ & $0.0011$ & $-0.246$ & $0.025$ & $1.01$ & $0.41$ & $-3.4$ & $3.3$ & $8$ & $11$ & $-12$ & $21$ \\
$g_\perp$ & \multicolumn{2}{c}{} & $-0.523$ & $0.063$ & $1.80$ & $0.87$ & $-3.8$ & $5.9$ & $5$ & $16$ & $-4$ & $25$ \\
$g_0$ & $0.0874$ & $0.0037$ & $-0.432$ & $0.063$ & $0.79$ & $0.83$ & $-0.1$ & $5.9$ & $-2$ & $17$ & $4$ & $25$ \\
\hline\hline
\end{tabular}
\caption{\label{tab:zfit_params_proton_arcbound}Mean values and standard deviations of the accepted samples for the $z$-expansion parameters for $\Lambda_b \to p$, using the arc-bounded parametrization.
The parameter $a_0^{g_\perp}$ is determined from $a_0^{g_+}$ using Eq.~(\protect\ref{eq:a0gperp}), and the parameters $\{ a_{N+1}^f,...,a_{N+M_f}^f \}$ with $N=5$ and $M_f$ defined in Eq.~(\protect\ref{eq:Mf}) are evaluated using the equations given in Appendix \ref{sec:asymptotic}.}
\end{table}

\begin{table}[h]
\begin{tabular}{cr@{\,$\pm$\,}lr@{\,$\pm$\,}lr@{\,$\pm$\,}lr@{\,$\pm$\,}lr@{\,$\pm$\,}lr@{\,$\pm$\,}l}
\hline\hline
$f$ & \multicolumn{2}{c}{$a_0^f$} & \multicolumn{2}{c}{$a_1^f$} & \multicolumn{2}{c}{$a_2^f$} & \multicolumn{2}{c}{$a_3^f$} & \multicolumn{2}{c}{$a_4^f$} & \multicolumn{2}{c}{$a_5^f$} \\
\hline
$f_+$ & $0.00683$ & $0.00017$ & $-0.063$ & $0.009$ & $0.32$ & $0.13$ & $-0.8$ & $0.5$ & $1.0$ & $1.0$ & $-0.9$ & $1.3$ \\
$f_\perp$ & $0.02267$ & $0.00067$ & $-0.167$ & $0.028$ & $0.47$ & $0.31$ & $-0.7$ & $0.8$ & $0.8$ & $1.1$ & $-0.7$ & $1.2$ \\
$f_0$ & $0.03133$ & $0.00069$ & $-0.235$ & $0.037$ & $0.79$ & $0.40$ & $-1.4$ & $1.0$ & $1.4$ & $1.4$ & $-1.3$ & $1.4$ \\
$g_+$ & $0.00151$ & $0.00003$ & $-0.012$ & $0.003$ & $0.05$ & $0.05$ & $-0.1$ & $0.3$ & $0.2$ & $0.9$ & $-0.2$ & $1.2$ \\
$g_\perp$ & \multicolumn{2}{c}{} & $-0.046$ & $0.015$ & $0.01$ & $0.28$ & $0.1$ & $0.7$ & $-0.1$ & $1.0$ & $0.1$ & $1.1$ \\
$g_0$ & $0.03058$ & $0.00063$ & $-0.260$ & $0.036$ & $0.67$ & $0.41$ & $-0.9$ & $1.0$ & $1.0$ & $1.3$ & $-1.0$ & $1.3$ \\
\hline\hline
\end{tabular}
\caption{\label{tab:zfit_params_Lambdac_arcbound}Like Table~\protect\ref{tab:zfit_params_proton_arcbound}, but for $\Lambda_b \to \Lambda_c$.}
\end{table}

\FloatBarrier

\section{\label{sec:comparison_2015}Comparison with the 2015 results}
\FloatBarrier

\begin{figure}[!h]
 \includegraphics[width=0.46\linewidth]{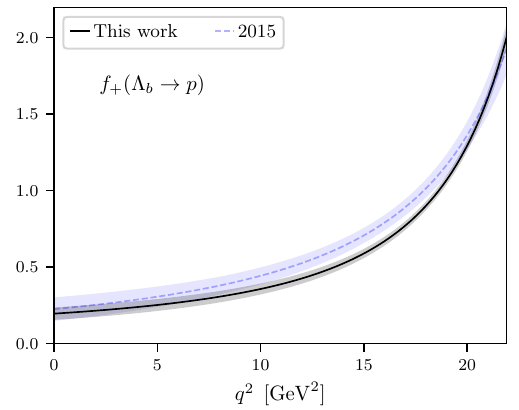}
 \includegraphics[width=0.46\linewidth]{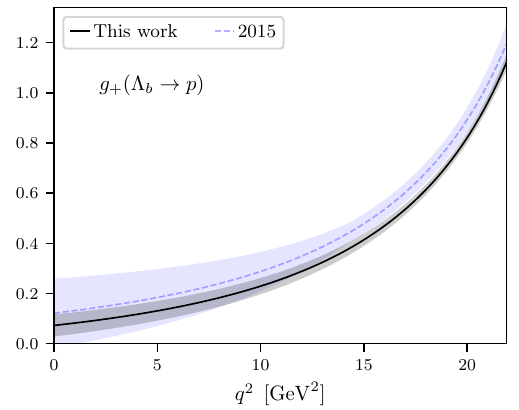}
 
 \vspace{2ex}

 \includegraphics[width=0.46\linewidth]{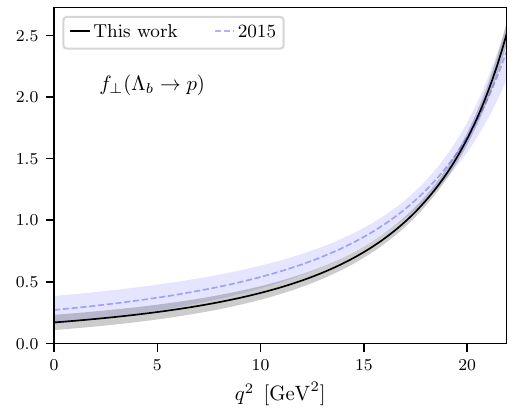}
 \includegraphics[width=0.46\linewidth]{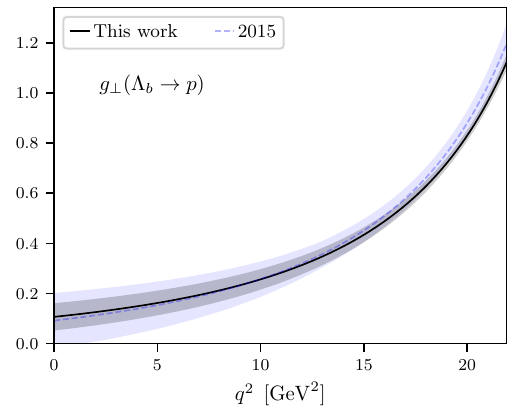}
 
 \vspace{2ex}

 \includegraphics[width=0.46\linewidth]{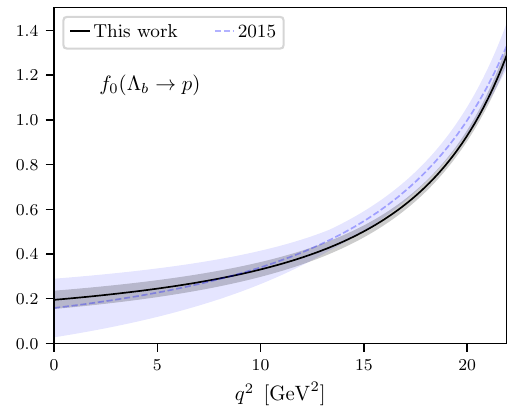}
 \includegraphics[width=0.46\linewidth]{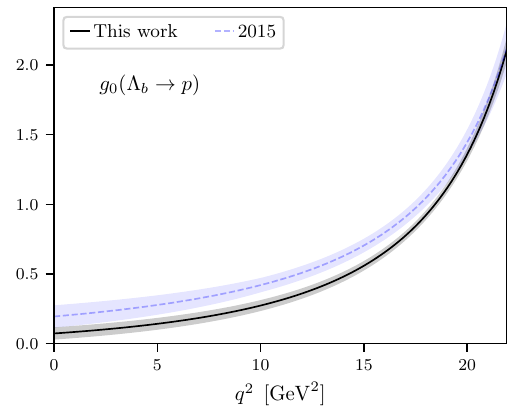}
 
  \caption{\label{fig:comparison_2015_Lbp}Comparison of the present results for the $\Lambda_b\to p$ form factors with those from Ref.~\cite{Detmold:2015aaa}.}

\end{figure}

\begin{figure}
 \includegraphics[width=0.46\linewidth]{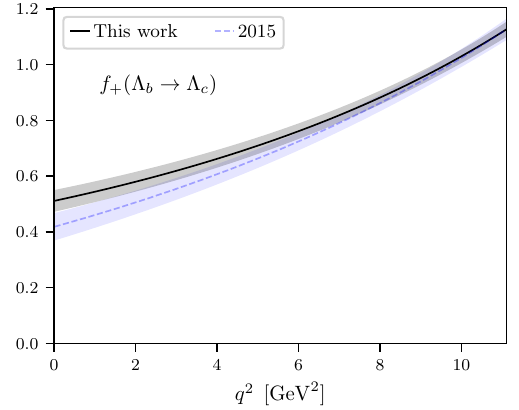}
 \includegraphics[width=0.46\linewidth]{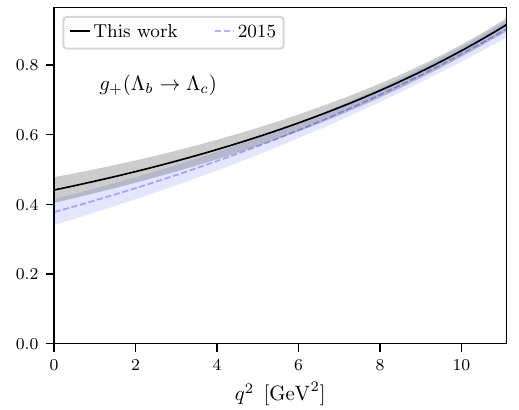}
 
 \vspace{2ex}

 \includegraphics[width=0.46\linewidth]{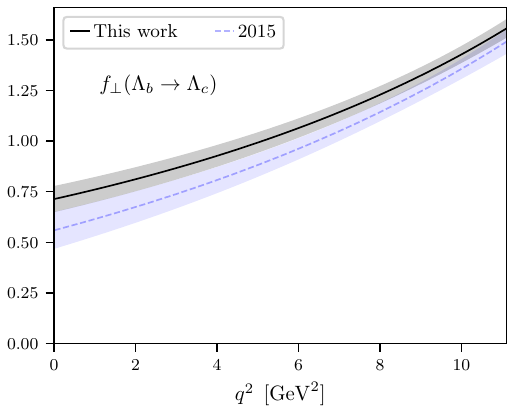}
 \includegraphics[width=0.46\linewidth]{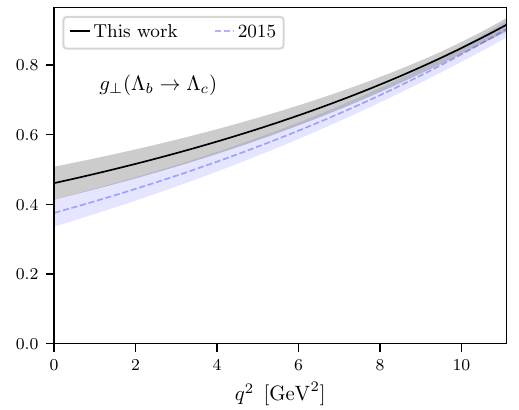}
 
 \vspace{2ex}

 \includegraphics[width=0.46\linewidth]{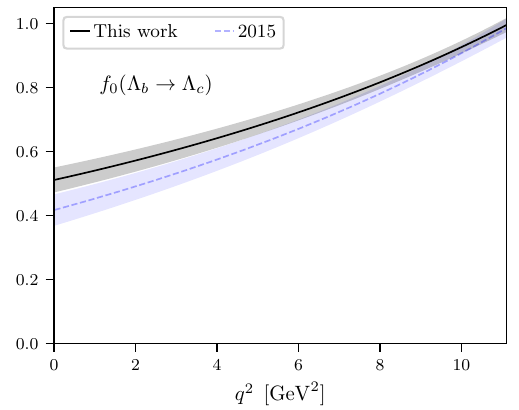}
 \includegraphics[width=0.46\linewidth]{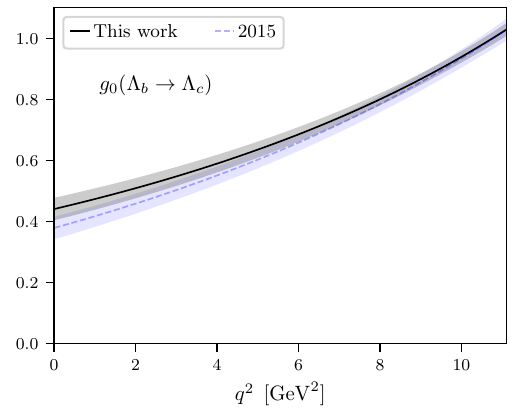}

  \caption{\label{fig:comparison_2015_LbLc}Comparison of the present results for the $\Lambda_b\to \Lambda_c$ form factors with those from Ref.~\cite{Detmold:2015aaa}.}

\end{figure}

Figures \ref{fig:comparison_2015_Lbp} and \ref{fig:comparison_2015_LbLc} provide comparisons of the form factors determined here with the results of Ref.~\cite{Detmold:2015aaa}, where the bands show the total uncertainties.

\FloatBarrier

\section{Initial choices of \texorpdfstring{$t_{\rm min}$}{tmin} used in the extraction of the form factors}
\label{sec:tmin}

The initial choices of $t_{\rm min}$ are listed in Tables \ref{tab:tmin_proton} and \ref{tab:tmin_Lambdac} for the $\Lambda_b \to p$ and $\Lambda_b \to \Lambda_c$ form factors, respectively.

\begin{table*}
\footnotesize\renewcommand{\arraystretch}{1.2}\setlength{\tabcolsep}{4pt}
\begin{tabular}{llccccccccc lcccccccc}
\hline\hline
 & \multicolumn{9}{c}{Vector current} & \hspace{1ex} & \multicolumn{9}{c}{Axial-vector current} \\
 & & \multicolumn{8}{c}{$n$} & & & \multicolumn{8}{c}{$n$} \\
Ensemble & $f$ & $1$ & $2$ & $3$ & $4$ & $5$ & $6$ & $8$ & $9$ & & $f$ & $1$ & $2$ & $3$ & $4$ & $5$ & $6$ & $8$ & $9$ \\
\hline
\multirow{6}{*}{CP} & $f_+$ & $6$ & $6$ & $5$ & $5$ & -- & -- & -- & -- & & $g_+$ & $6$ & $6$ & $6$ & $6$ & -- & -- & -- & -- \\
 & $f_\perp$ & $6$ & $6$ & $6$ & $5$ & -- & -- & -- & -- & & $g_\perp$ & $6$ & $6$ & $6$ & $6$ & -- & -- & -- & -- \\
 & $f_0$ & $4$ & $4$ & $4$ & $4$ & -- & -- & -- & -- & & $g_0$ & $5$ & $5$ & $5$ & $5$ & -- & -- & -- & -- \\
 & $f_1^V$ & $6$ & $6$ & $6$ & $5$ & -- & -- & -- & -- & & $f_1^A$ & $5$ & $5$ & $5$ & $5$ & -- & -- & -- & -- \\
 & $f_2^V$ & $6$ & $6$ & $5$ & $5$ & -- & -- & -- & -- & & $f_2^A$ & $6$ & $6$ & $6$ & $6$ & -- & -- & -- & -- \\
 & $f_3^V$ & $6$ & $6$ & $6$ & $5$ & -- & -- & -- & -- & & $f_3^A$ & $6$ & $6$ & $6$ & $6$ & -- & -- & -- & -- \\
\hline
\multirow{6}{*}{CPB} & $f_+$ & $6$ & $6$ & $5$ & $5$ & -- & -- & -- & -- & & $g_+$ & $6$ & $6$ & $6$ & $6$ & -- & -- & -- & -- \\
 & $f_\perp$ & $6$ & $6$ & $6$ & $5$ & -- & -- & -- & -- & & $g_\perp$ & $6$ & $6$ & $6$ & $6$ & -- & -- & -- & -- \\
 & $f_0$ & $4$ & $4$ & $4$ & $4$ & -- & -- & -- & -- & & $g_0$ & $6$ & $6$ & $6$ & $6$ & -- & -- & -- & -- \\
 & $f_1^V$ & $6$ & $6$ & $6$ & $5$ & -- & -- & -- & -- & & $f_1^A$ & $6$ & $6$ & $6$ & $6$ & -- & -- & -- & -- \\
 & $f_2^V$ & $6$ & $6$ & $5$ & $5$ & -- & -- & -- & -- & & $f_2^A$ & $6$ & $6$ & $6$ & $6$ & -- & -- & -- & -- \\
 & $f_3^V$ & $6$ & $6$ & $6$ & $5$ & -- & -- & -- & -- & & $f_3^A$ & $6$ & $6$ & $6$ & $6$ & -- & -- & -- & -- \\
\hline
\multirow{6}{*}{C005LV} & $f_+$ & $5$ & $5$ & $5$ & $5$ & $5$ & $5$ & $5$ & $5$ & & $g_+$ & $5$ & $5$ & $5$ & $5$ & $5$ & $5$ & $5$ & $5$ \\
 & $f_\perp$ & $5$ & $5$ & $5$ & $5$ & $5$ & $5$ & $5$ & $5$ & & $g_\perp$ & $5$ & $5$ & $5$ & $5$ & $5$ & $5$ & $5$ & $5$ \\
 & $f_0$ & \cf{10} & $5$ & $5$ & $5$ & $5$ & $5$ & $5$ & $5$ & & $g_0$ & $5$ & $5$ & $5$ & $5$ & $5$ & $5$ & $5$ & $5$ \\
 & $f_1^V$ & $5$ & $5$ & $5$ & $5$ & $5$ & $5$ & $5$ & $5$ & & $f_1^A$ & $5$ & $5$ & $5$ & \cf{8} & \cf{8} & \cf{8} & \cf{8} & \cf{8} \\
 & $f_2^V$ & $5$ & $5$ & $5$ & $5$ & $5$ & $5$ & $5$ & $5$ & & $f_2^A$ & $5$ & $5$ & $5$ & $5$ & $5$ & $5$ & $5$ & $5$ \\
 & $f_3^V$ & $5$ & $5$ & $5$ & $5$ & $5$ & $5$ & $5$ & $5$ & & $f_3^A$ & $5$ & $5$ & $5$ & $5$ & $5$ & $5$ & $5$ & $5$ \\
\hline
\multirow{6}{*}{C005} & $f_+$ & $5$ & $5$ & $5$ & $5$ & $5$ & $5$ & -- & -- & & $g_+$ & $6$ & $6$ & $6$ & $6$ & $6$ & $6$ & -- & -- \\
 & $f_\perp$ & $5$ & $5$ & $5$ & $5$ & $5$ & $5$ & -- & -- & & $g_\perp$ & $6$ & $6$ & $6$ & $6$ & $6$ & $6$ & -- & -- \\
 & $f_0$ & $6$ & $6$ & $6$ & $6$ & $6$ & $6$ & -- & -- & & $g_0$ & $5$ & $5$ & $5$ & $5$ & $5$ & $5$ & -- & -- \\
 & $f_1^V$ & $5$ & $5$ & $5$ & $5$ & $5$ & $5$ & -- & -- & & $f_1^A$ & $6$ & $6$ & $6$ & $6$ & $6$ & $6$ & -- & -- \\
 & $f_2^V$ & $5$ & $5$ & $5$ & $5$ & $5$ & $5$ & -- & -- & & $f_2^A$ & $5$ & $5$ & $5$ & $5$ & $5$ & $5$ & -- & -- \\
 & $f_3^V$ & $5$ & $5$ & $5$ & $5$ & $5$ & $5$ & -- & -- & & $f_3^A$ & $5$ & $5$ & $5$ & $5$ & $5$ & $5$ & -- & -- \\
\hline
\multirow{6}{*}{F004} & $f_+$ & $7$ & $7$ & $7$ & $7$ & $7$ & $7$ & -- & -- & & $g_+$ & $6$ & $6$ & $6$ & $6$ & $6$ & $6$ & -- & -- \\
 & $f_\perp$ & $7$ & $7$ & $7$ & $7$ & $7$ & $7$ & -- & -- & & $g_\perp$ & $6$ & $6$ & $6$ & $6$ & $6$ & $6$ & -- & -- \\
 & $f_0$ & $7$ & $7$ & $7$ & $7$ & $7$ & $7$ & -- & -- & & $g_0$ & $6$ & $6$ & $6$ & $6$ & $6$ & $6$ & -- & -- \\
 & $f_1^V$ & $7$ & $7$ & $7$ & $7$ & $7$ & $7$ & -- & -- & & $f_1^A$ & $6$ & $6$ & $6$ & $6$ & $6$ & $6$ & -- & -- \\
 & $f_2^V$ & $8$ & $8$ & $8$ & $8$ & $8$ & $8$ & -- & -- & & $f_2^A$ & $6$ & $6$ & $6$ & $6$ & $6$ & $6$ & -- & -- \\
 & $f_3^V$ & $8$ & $8$ & $8$ & $8$ & $8$ & $8$ & -- & -- & & $f_3^A$ & $6$ & $6$ & $6$ & $6$ & $6$ & $6$ & -- & -- \\
\hline
\multirow{6}{*}{F006} & $f_+$ & $7$ & $7$ & $7$ & $7$ & $7$ & $7$ & -- & -- & & $g_+$ & $6$ & $6$ & $6$ & $6$ & $6$ & $6$ & -- & -- \\
 & $f_\perp$ & $7$ & $7$ & $7$ & $7$ & $7$ & $7$ & -- & -- & & $g_\perp$ & $6$ & $6$ & $6$ & $6$ & $6$ & $6$ & -- & -- \\
 & $f_0$ & $7$ & $7$ & $7$ & $7$ & $7$ & $7$ & -- & -- & & $g_0$ & $6$ & $6$ & $6$ & $6$ & $6$ & $6$ & -- & -- \\
 & $f_1^V$ & $7$ & $7$ & $7$ & $7$ & $7$ & $7$ & -- & -- & & $f_1^A$ & $6$ & $6$ & $6$ & $6$ & $6$ & $6$ & -- & -- \\
 & $f_2^V$ & $8$ & $8$ & $8$ & $8$ & $8$ & $8$ & -- & -- & & $f_2^A$ & $6$ & $6$ & $6$ & $6$ & $6$ & $6$ & -- & -- \\
 & $f_3^V$ & $8$ & $8$ & $8$ & $8$ & $8$ & $8$ & -- & -- & & $f_3^A$ & $6$ & $6$ & $6$ & $6$ & $6$ & $6$ & -- & -- \\
\hline
\multirow{6}{*}{F1M} & $f_+$ & $8$ & $8$ & $8$ & $7$ & $7$ & $7$ & $7$ & $7$ & & $g_+$ & $7$ & $7$ & $7$ & $7$ & $7$ & $7$ & $7$ & $7$ \\
 & $f_\perp$ & $8$ & $8$ & $8$ & $7$ & $7$ & $7$ & $7$ & $7$ & & $g_\perp$ & $7$ & $7$ & $7$ & $7$ & $7$ & $7$ & $7$ & $7$ \\
 & $f_0$ & \cf{12} & \cf{13} & \cf{14} & \cf{14} & $6$ & $6$ & $6$ & $6$ & & $g_0$ & $8$ & $8$ & $8$ & $8$ & $8$ & $8$ & $8$ & $8$ \\
 & $f_1^V$ & $8$ & $8$ & $8$ & $7$ & $7$ & $7$ & $7$ & $7$ & & $f_1^A$ & $7$ & $7$ & $7$ & $7$ & $7$ & $7$ & $7$ & $7$ \\
 & $f_2^V$ & $8$ & $8$ & $8$ & $8$ & $8$ & $8$ & $8$ & $8$ & & $f_2^A$ & $7$ & $7$ & $7$ & $7$ & $7$ & $7$ & $7$ & $7$ \\
 & $f_3^V$ & $8$ & $8$ & $8$ & $8$ & $8$ & $8$ & $8$ & $8$ & & $f_3^A$ & $7$ & $7$ & $7$ & $7$ & $7$ & $7$ & $7$ & $7$ \\
\hline\hline
\end{tabular}
\caption{\label{tab:tmin_proton}Initial choices of the minimum source-sink separations, $t_{\rm min}^{(0)}/a$, used in the fits of the ratios $R_{f,i,n}(t)$ for the $\Lambda_b \to p$ form factors, for each ensemble $i$ and each momentum index $n$. Bold entries denote constant fits; all other fits include an exponential excited-state term. The values of $t_{\rm min}/a$ for each $f$, $i$, $n$ were then randomly sampled from the ranges $[t_{\rm min}^{(0)}/a-2, t_{\rm min}^{(0)}/a+2]$, where random choices with $t_{\rm min}/a$ below the minimum value where data exist were rejected.}
\end{table*}

\begin{table*}
\footnotesize\renewcommand{\arraystretch}{1.2}\setlength{\tabcolsep}{2.5pt}
\begin{tabular}{llcccccccccccccc lccccccccccccc}
\hline\hline
 & \multicolumn{14}{c}{Vector current} & \hspace{1ex} & \multicolumn{14}{c}{Axial-vector current} \\
 & & \multicolumn{13}{c}{$n$} & & & \multicolumn{13}{c}{$n$} \\
Ensemble & $f$ & $1$ & $2$ & $3$ & $4$ & $5$ & $6$ & $8$ & $9$ & $10$ & $11$ & $12$ & $13$ & $14$ & & $f$ & $1$ & $2$ & $3$ & $4$ & $5$ & $6$ & $8$ & $9$ & $10$ & $11$ & $12$ & $13$ & $14$ \\
\hline
\multirow{6}{*}{CP} & $f_+$ & $5$ & $5$ & $5$ & $5$ & $5$ & $5$ & $5$ & $5$ & -- & -- & -- & -- & -- & & $g_+$ & $5$ & $5$ & $5$ & $5$ & $5$ & $5$ & $5$ & $5$ & -- & -- & -- & -- & -- \\
 & $f_\perp$ & $5$ & $5$ & $5$ & $5$ & $5$ & $5$ & $5$ & $5$ & -- & -- & -- & -- & -- & & $g_\perp$ & $5$ & $5$ & $5$ & $5$ & $5$ & $5$ & $5$ & $5$ & -- & -- & -- & -- & -- \\
 & $f_0$ & $5$ & $5$ & $5$ & $5$ & $5$ & $5$ & $5$ & $5$ & -- & -- & -- & -- & -- & & $g_0$ & $5$ & $5$ & $5$ & $5$ & $5$ & $5$ & $5$ & $5$ & -- & -- & -- & -- & -- \\
 & $f_1^V$ & $5$ & $5$ & $5$ & $5$ & $5$ & $5$ & $5$ & $5$ & -- & -- & -- & -- & -- & & $f_1^A$ & $5$ & $5$ & $5$ & $5$ & $5$ & $5$ & $5$ & $5$ & -- & -- & -- & -- & -- \\
 & $f_2^V$ & $5$ & $5$ & $5$ & $5$ & $5$ & $5$ & $5$ & $5$ & -- & -- & -- & -- & -- & & $f_2^A$ & $5$ & $5$ & $5$ & $5$ & $5$ & $5$ & $5$ & $5$ & -- & -- & -- & -- & -- \\
 & $f_3^V$ & $6$ & $6$ & $6$ & $6$ & $6$ & $6$ & $6$ & $6$ & -- & -- & -- & -- & -- & & $f_3^A$ & $6$ & $6$ & $6$ & $6$ & $6$ & $6$ & $6$ & $6$ & -- & -- & -- & -- & -- \\
\hline
\multirow{6}{*}{CPB} & $f_+$ & $5$ & $5$ & $5$ & $5$ & $5$ & $5$ & $5$ & $5$ & -- & -- & -- & -- & -- & & $g_+$ & $5$ & $5$ & $5$ & $5$ & $5$ & $5$ & $5$ & $5$ & -- & -- & -- & -- & -- \\
 & $f_\perp$ & $5$ & $5$ & $5$ & $5$ & $5$ & $5$ & $5$ & $5$ & -- & -- & -- & -- & -- & & $g_\perp$ & $5$ & $5$ & $5$ & $5$ & $5$ & $5$ & $5$ & $5$ & -- & -- & -- & -- & -- \\
 & $f_0$ & $5$ & $5$ & $5$ & $5$ & $5$ & $5$ & $5$ & $5$ & -- & -- & -- & -- & -- & & $g_0$ & $5$ & $5$ & $5$ & $5$ & $5$ & $5$ & $5$ & $5$ & -- & -- & -- & -- & -- \\
 & $f_1^V$ & $5$ & $5$ & $5$ & $5$ & $5$ & $5$ & $5$ & $5$ & -- & -- & -- & -- & -- & & $f_1^A$ & $5$ & $5$ & $5$ & $5$ & $5$ & $5$ & $5$ & $5$ & -- & -- & -- & -- & -- \\
 & $f_2^V$ & $5$ & $5$ & $5$ & $5$ & $5$ & $5$ & $5$ & $5$ & -- & -- & -- & -- & -- & & $f_2^A$ & $5$ & $5$ & $5$ & $5$ & $5$ & $5$ & $5$ & $5$ & -- & -- & -- & -- & -- \\
 & $f_3^V$ & $6$ & $6$ & $6$ & $6$ & $6$ & $6$ & $6$ & $6$ & -- & -- & -- & -- & -- & & $f_3^A$ & $6$ & $6$ & $6$ & $6$ & $6$ & $6$ & $6$ & $6$ & -- & -- & -- & -- & -- \\
\hline
\multirow{6}{*}{C005LV} & $f_+$ & \cf{11} & \cf{11} & \cf{11} & \cf{11} & \cf{11} & \cf{11} & \cf{11} & \cf{11} & \cf{11} & \cf{11} & \cf{11} & \cf{11} & \cf{11} & & $g_+$ & $6$ & $6$ & $6$ & $6$ & $6$ & $6$ & $5$ & $5$ & $5$ & $5$ & $5$ & $5$ & $5$ \\
 & $f_\perp$ & \cf{12} & \cf{11} & \cf{11} & \cf{11} & \cf{11} & \cf{11} & \cf{11} & \cf{11} & \cf{11} & \cf{11} & \cf{11} & \cf{11} & \cf{11} & & $g_\perp$ & $6$ & $6$ & $6$ & $6$ & $6$ & $6$ & $5$ & $5$ & $5$ & $5$ & $5$ & $5$ & $5$ \\
 & $f_0$ & \cf{11} & \cf{11} & \cf{11} & \cf{11} & \cf{11} & \cf{11} & \cf{11} & \cf{11} & \cf{11} & \cf{11} & \cf{11} & \cf{11} & \cf{11} & & $g_0$ & $6$ & $6$ & $6$ & $6$ & \cf{12} & \cf{12} & \cf{12} & \cf{12} & \cf{12} & \cf{12} & \cf{12} & \cf{12} & \cf{12} \\
 & $f_1^V$ & \cf{11} & \cf{11} & \cf{11} & \cf{11} & \cf{11} & \cf{11} & \cf{11} & \cf{11} & \cf{11} & \cf{11} & \cf{11} & \cf{11} & \cf{11} & & $f_1^A$ & \cf{12} & \cf{12} & \cf{12} & \cf{12} & \cf{12} & \cf{12} & \cf{12} & \cf{12} & \cf{12} & \cf{12} & \cf{12} & \cf{12} & \cf{12} \\
 & $f_2^V$ & $6$ & $6$ & \cf{11} & \cf{11} & \cf{11} & \cf{11} & \cf{11} & \cf{11} & \cf{11} & \cf{11} & \cf{11} & \cf{11} & \cf{11} & & $f_2^A$ & $5$ & $5$ & $5$ & $5$ & $5$ & $5$ & $5$ & $5$ & $5$ & $5$ & $5$ & $5$ & $5$ \\
 & $f_3^V$ & $5$ & $5$ & $5$ & $5$ & $5$ & $5$ & $5$ & $5$ & $5$ & $5$ & $5$ & $5$ & $5$ & & $f_3^A$ & $5$ & $5$ & $5$ & $5$ & $5$ & $5$ & $5$ & $4$ & \cf{12} & \cf{12} & \cf{12} & \cf{12} & \cf{12} \\
\hline
\multirow{6}{*}{C005} & $f_+$ & \cf{11} & \cf{11} & \cf{11} & \cf{11} & \cf{11} & \cf{11} & \cf{11} & \cf{11} & \cf{11} & -- & -- & -- & -- & & $g_+$ & $5$ & $5$ & $5$ & $5$ & $5$ & $5$ & $6$ & $6$ & -- & -- & -- & -- & -- \\
 & $f_\perp$ & \cf{11} & \cf{11} & \cf{11} & \cf{11} & \cf{11} & \cf{11} & \cf{11} & \cf{11} & \cf{11} & -- & -- & -- & -- & & $g_\perp$ & $5$ & $5$ & $5$ & $5$ & $5$ & $5$ & $6$ & $6$ & -- & -- & -- & -- & -- \\
 & $f_0$ & \cf{11} & \cf{11} & \cf{11} & \cf{11} & \cf{11} & \cf{11} & \cf{11} & \cf{11} & \cf{11} & -- & -- & -- & -- & & $g_0$ & $5$ & $5$ & $5$ & $5$ & $5$ & $5$ & $6$ & $6$ & -- & -- & -- & -- & -- \\
 & $f_1^V$ & \cf{11} & \cf{11} & \cf{11} & \cf{11} & \cf{11} & \cf{11} & \cf{11} & \cf{11} & \cf{11} & -- & -- & -- & -- & & $f_1^A$ & $5$ & $5$ & $5$ & $5$ & $5$ & $5$ & $6$ & $6$ & -- & -- & -- & -- & -- \\
 & $f_2^V$ & \cf{11} & \cf{11} & \cf{11} & \cf{11} & \cf{11} & \cf{11} & \cf{11} & \cf{11} & \cf{11} & -- & -- & -- & -- & & $f_2^A$ & $5$ & $5$ & $5$ & $5$ & $5$ & $5$ & $6$ & $6$ & -- & -- & -- & -- & -- \\
 & $f_3^V$ & \cf{11} & \cf{11} & \cf{11} & \cf{11} & \cf{11} & \cf{11} & \cf{11} & \cf{11} & \cf{11} & -- & -- & -- & -- & & $f_3^A$ & $5$ & $5$ & $5$ & $5$ & $5$ & $5$ & $6$ & $6$ & -- & -- & -- & -- & -- \\
\hline
\multirow{6}{*}{F004} & $f_+$ & $5$ & $5$ & $5$ & \cf{13} & \cf{13} & \cf{13} & \cf{13} & \cf{13} & \cf{13} & -- & -- & -- & -- & & $g_+$ & $5$ & $5$ & $5$ & $5$ & $5$ & $5$ & $7$ & $7$ & $7$ & -- & -- & -- & -- \\
 & $f_\perp$ & $5$ & $5$ & $5$ & $5$ & \cf{12} & \cf{12} & \cf{12} & \cf{12} & \cf{12} & -- & -- & -- & -- & & $g_\perp$ & $5$ & $5$ & $5$ & $5$ & $5$ & $5$ & $7$ & $7$ & $7$ & -- & -- & -- & -- \\
 & $f_0$ & $5$ & $5$ & $5$ & $5$ & $5$ & $6$ & $6$ & $6$ & $6$ & -- & -- & -- & -- & & $g_0$ & $5$ & $5$ & $5$ & $5$ & $5$ & $5$ & $7$ & $7$ & $7$ & -- & -- & -- & -- \\
 & $f_1^V$ & $5$ & $5$ & $5$ & \cf{13} & \cf{13} & \cf{13} & \cf{13} & \cf{13} & \cf{13} & -- & -- & -- & -- & & $f_1^A$ & $5$ & $5$ & $5$ & $5$ & $5$ & $5$ & $7$ & $7$ & $7$ & -- & -- & -- & -- \\
 & $f_2^V$ & $5$ & $5$ & $5$ & \cf{13} & \cf{13} & \cf{13} & \cf{13} & \cf{13} & \cf{13} & -- & -- & -- & -- & & $f_2^A$ & $5$ & $5$ & $5$ & $5$ & $5$ & $5$ & $7$ & $7$ & $7$ & -- & -- & -- & -- \\
 & $f_3^V$ & $5$ & $5$ & $5$ & $5$ & $5$ & $5$ & $5$ & $5$ & $5$ & -- & -- & -- & -- & & $f_3^A$ & $5$ & $5$ & $5$ & $5$ & $5$ & $5$ & $7$ & $7$ & $7$ & -- & -- & -- & -- \\
\hline
\multirow{6}{*}{F006} & $f_+$ & $5$ & $5$ & $5$ & \cf{12} & \cf{12} & \cf{12} & \cf{12} & \cf{12} & \cf{12} & -- & -- & -- & -- & & $g_+$ & $5$ & $5$ & $5$ & $5$ & $5$ & $5$ & $7$ & $7$ & $7$ & -- & -- & -- & -- \\
 & $f_\perp$ & $5$ & $5$ & $5$ & $5$ & \cf{12} & \cf{12} & \cf{12} & \cf{12} & \cf{12} & -- & -- & -- & -- & & $g_\perp$ & $5$ & $5$ & $5$ & $5$ & $5$ & $5$ & $7$ & $7$ & $7$ & -- & -- & -- & -- \\
 & $f_0$ & $6$ & $6$ & $6$ & $6$ & $6$ & $7$ & $7$ & $7$ & $7$ & -- & -- & -- & -- & & $g_0$ & $5$ & $5$ & $5$ & $5$ & $5$ & $5$ & $7$ & $7$ & $7$ & -- & -- & -- & -- \\
 & $f_1^V$ & $5$ & $5$ & $5$ & \cf{12} & \cf{12} & \cf{12} & \cf{12} & \cf{12} & \cf{12} & -- & -- & -- & -- & & $f_1^A$ & $5$ & $5$ & $5$ & $5$ & $5$ & $5$ & $7$ & $7$ & $7$ & -- & -- & -- & -- \\
 & $f_2^V$ & $5$ & $5$ & $5$ & \cf{14} & \cf{14} & \cf{14} & \cf{14} & \cf{14} & \cf{14} & -- & -- & -- & -- & & $f_2^A$ & $5$ & $5$ & $5$ & $5$ & $5$ & $5$ & $7$ & $7$ & $7$ & -- & -- & -- & -- \\
 & $f_3^V$ & $5$ & $5$ & $5$ & $5$ & $5$ & $5$ & $5$ & $5$ & $5$ & -- & -- & -- & -- & & $f_3^A$ & $5$ & $5$ & $5$ & $5$ & $5$ & $5$ & $7$ & $7$ & $7$ & -- & -- & -- & -- \\
\hline
\multirow{6}{*}{F1M} & $f_+$ & \cf{16} & \cf{16} & $6$ & $6$ & $6$ & $6$ & $8$ & $8$ & $8$ & $8$ & $8$ & $8$ & $8$ & & $g_+$ & $6$ & $6$ & $6$ & $6$ & $7$ & $7$ & $7$ & $7$ & $6$ & $6$ & $6$ & $6$ & $6$ \\
 & $f_\perp$ & \cf{16} & \cf{16} & $6$ & $6$ & $6$ & $6$ & $8$ & $7$ & $7$ & $7$ & $7$ & $7$ & $7$ & & $g_\perp$ & $6$ & $6$ & $6$ & $6$ & $7$ & $7$ & $7$ & $7$ & $6$ & $6$ & $6$ & $6$ & $6$ \\
 & $f_0$ & $7$ & $7$ & $7$ & $7$ & $7$ & $7$ & $9$ & $8$ & $8$ & $8$ & $8$ & $8$ & $8$ & & $g_0$ & $6$ & \cf{16} & \cf{16} & \cf{16} & $7$ & $7$ & $7$ & $7$ & $6$ & $6$ & $6$ & $6$ & $6$ \\
 & $f_1^V$ & \cf{16} & \cf{16} & \cf{16} & $6$ & $6$ & $6$ & $8$ & $7$ & $7$ & $7$ & $7$ & $7$ & $7$ & & $f_1^A$ & $6$ & $6$ & $6$ & $6$ & $7$ & $7$ & $7$ & $7$ & $6$ & $6$ & $6$ & $6$ & $6$ \\
 & $f_2^V$ & $6$ & \cf{16} & \cf{16} & $6$ & $6$ & $6$ & $8$ & $7$ & $7$ & $7$ & $7$ & $7$ & $7$ & & $f_2^A$ & \cf{16} & \cf{16} & \cf{16} & \cf{16} & \cf{17} & \cf{17} & \cf{17} & \cf{17} & \cf{16} & \cf{16} & \cf{16} & \cf{16} & \cf{16} \\
 & $f_3^V$ & \cf{16} & \cf{16} & \cf{16} & \cf{16} & \cf{16} & \cf{16} & \cf{17} & \cf{17} & \cf{17} & \cf{17} & \cf{17} & \cf{17} & \cf{17} & & $f_3^A$ & $6$ & $6$ & $6$ & $6$ & $7$ & $7$ & $7$ & $7$ & $6$ & $6$ & $6$ & $6$ & $6$ \\
\hline\hline
\end{tabular}
\caption{\label{tab:tmin_Lambdac}Like Table \protect\ref{tab:tmin_proton}, but for the $\Lambda_b\to\Lambda_c$ form factors.}
\end{table*}

\FloatBarrier
\section{Form-factor results on the individual ensembles}
\FloatBarrier

\label{sec:FFresults}

The form-factor results on the individual ensembles are given in Tables \ref{tab:FF_proton_vector} and \ref{tab:FF_proton_axial} for $\Lambda_b \to p$ and in Tables \ref{tab:FF_Lambdac_vector} and \ref{tab:FF_Lambdac_axial} for $\Lambda_b \to \Lambda_c$.

\begin{table*}
\footnotesize\renewcommand{\arraystretch}{1.0}
\begin{tabular}{llcccccc}
\hline\hline
Ensemble & $n$ & $f_+$ & $f_\perp$ & $f_0$ & $f_1^V$ & $f_2^V$ & $f_3^V$ \\
\hline
\multirow{4}{*}{CP} & $1$ & $1.487(39)$ & $1.854(57)$ & $1.0485(79)(\bm{167})$ & $1.146(31)$ & $0.606(42)$ & $-0.124(38)$ \\
 & $2$ & $1.209(32)$ & $1.522(46)$ & $0.889(15)(\bm{17})$ & $0.945(27)(\bm{29})$ & $0.494(31)$ & $-0.075(27)(\bm{36})$ \\
 & $3$ & $1.038(32)$ & $1.292(39)(\bm{43})$ & $0.788(18)$ & $0.842(31)$ & $0.385(25)(\bm{28})$ & $-0.076(38)$ \\
 & $4$ & $0.877(19)(\bm{32})$ & $1.080(31)(\bm{43})$ & $0.684(21)$ & $0.734(15)(\bm{29})$ & $0.296(23)(\bm{28})$ & $-0.074(33)(\bm{36})$ \\
\hline
\multirow{8}{*}{C005LV} & $1$ & $1.637(23)$ & $2.113(31)(\bm{32})$ & $1.0988(65)(\bm{147})$ & $1.279(20)$ & $0.694(18)(\bm{19})$ & $-0.232(24)$ \\
 & $2$ & $1.464(24)$ & $1.907(34)$ & $1.009(11)(\bm{15})$ & $1.146(20)$ & $0.634(20)$ & $-0.182(21)(\bm{22})$ \\
 & $3$ & $1.319(23)$ & $1.725(33)$ & $0.930(13)(\bm{15})$ & $1.042(20)$ & $0.569(19)$ & $-0.152(20)(\bm{22})$ \\
 & $4$ & $1.187(23)$ & $1.553(32)$ & $0.848(18)$ & $0.949(19)$ & $0.503(19)$ & $-0.142(24)$ \\
 & $5$ & $1.077(16)(\bm{19})$ & $1.413(23)(\bm{32})$ & $0.784(16)$ & $0.868(13)(\bm{16})$ & $0.453(13)(\bm{19})$ & $-0.122(21)(\bm{22})$ \\
 & $6$ & $0.990(13)(\bm{19})$ & $1.302(20)(\bm{32})$ & $0.730(16)$ & $0.804(11)(\bm{16})$ & $0.415(13)(\bm{19})$ & $-0.109(21)(\bm{22})$ \\
 & $8$ & $0.852(11)(\bm{19})$ & $1.126(24)(\bm{32})$ & $0.656(14)(\bm{15})$ & $0.7032(71)(\bm{162})$ & $0.352(19)$ & $-0.074(22)$ \\
 & $9$ & $0.795(13)(\bm{19})$ & $1.061(32)$ & $0.613(16)$ & $0.6563(81)(\bm{162})$ & $0.337(26)$ & $-0.071(25)$ \\
\hline
\multirow{6}{*}{C005} & $1$ & $1.469(18)$ & $1.900(25)$ & $1.0346(92)(\bm{121})$ & $1.160(15)$ & $0.615(14)$ & $-0.166(16)(\bm{18})$ \\
 & $2$ & $1.216(12)$ & $1.589(19)$ & $0.881(12)$ & $0.9708(96)$ & $0.514(12)$ & $-0.125(16)(\bm{18})$ \\
 & $3$ & $1.0368(89)$ & $1.357(15)$ & $0.772(13)$ & $0.8427(68)(\bm{74})$ & $0.428(11)$ & $-0.103(19)$ \\
 & $4$ & $0.9156(86)(\bm{89})$ & $1.193(15)$ & $0.702(14)$ & $0.7600(65)(\bm{74})$ & $0.360(11)$ & $-0.088(22)$ \\
 & $5$ & $0.8128(76)(\bm{89})$ & $1.064(15)$ & $0.641(12)$ & $0.6820(56)(\bm{74})$ & $0.318(11)$ & $-0.066(18)$ \\
 & $6$ & $0.7212(88)(\bm{89})$ & $0.949(15)$ & $0.585(12)$ & $0.6113(81)$ & $0.281(11)$ & $-0.044(18)$ \\
\hline
\multirow{6}{*}{F004} & $1$ & $1.479(22)$ & $1.910(33)$ & $1.0404(68)(\bm{171})$ & $1.155(19)$ & $0.631(22)$ & $-0.151(22)(\bm{25})$ \\
 & $2$ & $1.214(15)$ & $1.585(25)$ & $0.871(17)$ & $0.958(12)$ & $0.525(17)$ & $-0.119(22)(\bm{25})$ \\
 & $3$ & $1.036(11)$ & $1.362(22)$ & $0.757(18)$ & $0.8297(74)(\bm{88})$ & $0.445(16)$ & $-0.105(26)$ \\
 & $4$ & $0.915(10)(\bm{11})$ & $1.194(20)(\bm{21})$ & $0.698(17)$ & $0.7514(72)(\bm{88})$ & $0.370(15)(\bm{16})$ & $-0.081(26)$ \\
 & $5$ & $0.8174(89)(\bm{109})$ & $1.075(20)(\bm{21})$ & $0.625(18)$ & $0.6775(54)(\bm{88})$ & $0.333(16)$ & $-0.085(28)$ \\
 & $6$ & $0.722(11)$ & $0.953(20)(\bm{21})$ & $0.575(17)$ & $0.606(10)$ & $0.290(16)$ & $-0.052(25)$ \\
\hline
\multirow{6}{*}{F006} & $1$ & $1.477(17)$ & $1.927(24)$ & $1.0442(64)(\bm{119})$ & $1.162(14)$ & $0.635(15)$ & $-0.155(16)(\bm{17})$ \\
 & $2$ & $1.221(12)$ & $1.604(18)$ & $0.895(12)$ & $0.974(10)$ & $0.522(11)$ & $-0.110(14)(\bm{17})$ \\
 & $3$ & $1.0451(87)$ & $1.378(15)$ & $0.788(12)$ & $0.8467(70)(\bm{73})$ & $0.441(11)$ & $-0.086(16)(\bm{17})$ \\
 & $4$ & $0.9179(75)(\bm{83})$ & $1.209(15)$ & $0.705(14)$ & $0.7574(53)(\bm{73})$ & $0.374(11)$ & $-0.081(21)$ \\
 & $5$ & $0.8218(65)(\bm{83})$ & $1.088(15)$ & $0.648(11)(\bm{12})$ & $0.6856(43)(\bm{73})$ & $0.334(11)$ & $-0.061(18)$ \\
 & $6$ & $0.7310(79)(\bm{83})$ & $0.969(15)$ & $0.592(13)$ & $0.6180(76)$ & $0.291(12)$ & $-0.044(19)$ \\
\hline
\multirow{8}{*}{F1M} & $1$ & $1.681(33)$ & $2.132(42)$ & $1.1143(49)(\bm{130})$ & $1.291(31)$ & $0.711(26)$ & $-0.224(38)$ \\
 & $2$ & $1.463(29)$ & $1.874(40)$ & $1.0100(66)(\bm{130})$ & $1.128(25)$ & $0.631(27)$ & $-0.154(30)$ \\
 & $3$ & $1.278(25)$ & $1.634(35)(\bm{36})$ & $0.9196(76)(\bm{130})$ & $1.004(22)$ & $0.533(24)$ & $-0.113(26)(\bm{27})$ \\
 & $4$ & $1.163(29)$ & $1.495(43)$ & $0.855(10)(\bm{13})$ & $0.920(24)$ & $0.487(28)$ & $-0.089(28)$ \\
 & $5$ & $1.034(20)(\bm{23})$ & $1.333(29)(\bm{36})$ & $0.770(17)$ & $0.827(17)(\bm{20})$ & $0.427(19)(\bm{24})$ & $-0.082(24)(\bm{27})$ \\
 & $6$ & $0.934(18)(\bm{23})$ & $1.200(25)(\bm{36})$ & $0.708(18)$ & $0.759(17)(\bm{20})$ & $0.373(16)(\bm{24})$ & $-0.075(26)(\bm{27})$ \\
 & $8$ & $0.803(22)(\bm{23})$ & $1.040(34)(\bm{36})$ & $0.632(16)$ & $0.660(18)(\bm{20})$ & $0.322(24)$ & $-0.044(25)(\bm{27})$ \\
 & $9$ & $0.742(22)(\bm{23})$ & $0.961(36)$ & $0.586(18)$ & $0.617(18)(\bm{20})$ & $0.291(25)$ & $-0.051(29)$ \\
\hline\hline
\end{tabular}
\caption{\label{tab:FF_proton_vector}AIC-averaged results for the vector $\Lambda_b \to p$ form factors on each ensemble, for each momentum index $n$. Where two uncertainties are given, the second (bold) uncertainty is the one obtained with median clipping, in which all uncertainties below the median uncertainty (computed separately for each form factor and ensemble over the momenta shown) are replaced by this median; where only one uncertainty is given, median clipping has no effect at the displayed precision.}
\end{table*}

\begin{table*}
\footnotesize\renewcommand{\arraystretch}{1.0}
\begin{tabular}{llcccccc}
\hline\hline
Ensemble & $n$ & $g_+$ & $g_\perp$ & $g_0$ & $f_1^A$ & $f_2^A$ & $f_3^A$ \\
\hline
\multirow{4}{*}{CP} & $1$ & $0.940(33)(\bm{35})$ & $0.936(34)(\bm{36})$ & $1.641(87)$ & $1.012(78)$ & $0.091(97)$ & $-1.12(16)$ \\
 & $2$ & $0.793(36)$ & $0.791(38)$ & $1.259(42)$ & $0.804(42)$ & $0.015(53)(\bm{54})$ & $-0.852(64)$ \\
 & $3$ & $0.702(37)$ & $0.700(41)$ & $1.038(40)(\bm{41})$ & $0.711(39)(\bm{40})$ & $0.013(54)$ & $-0.644(55)(\bm{61})$ \\
 & $4$ & $0.626(18)(\bm{35})$ & $0.629(21)(\bm{36})$ & $0.867(30)(\bm{41})$ & $0.612(22)(\bm{40})$ & $-0.020(32)(\bm{54})$ & $-0.526(58)(\bm{61})$ \\
\hline
\multirow{8}{*}{C005LV} & $1$ & $0.983(10)(\bm{12})$ & $0.984(11)(\bm{15})$ & $1.670(29)$ & $0.974(20)$ & $-0.012(24)$ & $-1.349(58)$ \\
 & $2$ & $0.895(16)$ & $0.894(16)$ & $1.486(26)$ & $0.905(22)$ & $0.014(25)$ & $-1.159(40)$ \\
 & $3$ & $0.827(16)$ & $0.826(17)$ & $1.337(24)$ & $0.834(23)$ & $0.009(26)$ & $-1.033(37)$ \\
 & $4$ & $0.7726(98)(\bm{120})$ & $0.774(11)(\bm{15})$ & $1.216(23)$ & $0.7629(53)$ & $-0.014(15)(\bm{22})$ & $-0.956(49)$ \\
 & $5$ & $0.7199(95)(\bm{120})$ & $0.721(11)(\bm{15})$ & $1.100(17)(\bm{20})$ & $0.7124(44)(\bm{52})$ & $-0.011(14)(\bm{22})$ & $-0.842(35)(\bm{36})$ \\
 & $6$ & $0.670(11)(\bm{12})$ & $0.670(13)(\bm{15})$ & $1.007(14)(\bm{20})$ & $0.6669(39)(\bm{52})$ & $-0.004(17)(\bm{22})$ & $-0.760(31)(\bm{36})$ \\
 & $8$ & $0.599(13)$ & $0.600(16)$ & $0.858(12)(\bm{20})$ & $0.5976(45)(\bm{52})$ & $-0.003(21)(\bm{22})$ & $-0.614(28)(\bm{36})$ \\
 & $9$ & $0.563(14)$ & $0.563(18)$ & $0.800(14)(\bm{20})$ & $0.5627(51)(\bm{52})$ & $-0.000(24)$ & $-0.576(32)(\bm{36})$ \\
\hline
\multirow{6}{*}{C005} & $1$ & $0.9340(82)(\bm{97})$ & $0.9337(83)(\bm{108})$ & $1.518(23)$ & $0.941(18)$ & $0.009(22)$ & $-1.151(42)$ \\
 & $2$ & $0.8097(95)(\bm{97})$ & $0.8108(99)(\bm{108})$ & $1.260(17)$ & $0.799(13)$ & $-0.014(16)$ & $-0.966(30)$ \\
 & $3$ & $0.7102(91)(\bm{97})$ & $0.712(10)(\bm{11})$ & $1.055(13)$ & $0.702(10)(\bm{11})$ & $-0.013(16)$ & $-0.778(24)(\bm{26})$ \\
 & $4$ & $0.636(12)$ & $0.635(15)$ & $0.919(12)$ & $0.6451(71)(\bm{110})$ & $0.013(20)$ & $-0.634(26)$ \\
 & $5$ & $0.5856(99)$ & $0.586(12)$ & $0.814(12)$ & $0.5826(94)(\bm{110})$ & $-0.005(16)$ & $-0.562(24)(\bm{26})$ \\
 & $6$ & $0.531(11)$ & $0.534(13)$ & $0.717(12)$ & $0.523(12)$ & $-0.014(15)(\bm{16})$ & $-0.496(27)$ \\
\hline
\multirow{6}{*}{F004} & $1$ & $0.9377(69)(\bm{148})$ & $0.9376(71)(\bm{164})$ & $1.530(31)$ & $0.941(20)$ & $0.004(26)$ & $-1.147(61)$ \\
 & $2$ & $0.803(14)(\bm{15})$ & $0.804(14)(\bm{16})$ & $1.261(22)$ & $0.793(15)$ & $-0.014(20)(\bm{23})$ & $-0.960(43)$ \\
 & $3$ & $0.704(12)(\bm{15})$ & $0.706(14)(\bm{16})$ & $1.063(17)$ & $0.6933(90)(\bm{146})$ & $-0.016(19)(\bm{23})$ & $-0.797(35)$ \\
 & $4$ & $0.620(18)$ & $0.616(22)$ & $0.911(12)(\bm{16})$ & $0.6395(54)(\bm{146})$ & $0.029(28)$ & $-0.615(27)(\bm{35})$ \\
 & $5$ & $0.565(16)$ & $0.563(19)$ & $0.810(15)(\bm{16})$ & $0.573(14)(\bm{15})$ & $0.012(24)$ & $-0.565(30)(\bm{35})$ \\
 & $6$ & $0.516(16)$ & $0.518(18)$ & $0.714(13)(\bm{16})$ & $0.511(15)$ & $-0.009(22)(\bm{23})$ & $-0.508(34)(\bm{35})$ \\
\hline
\multirow{6}{*}{F006} & $1$ & $0.9378(67)(\bm{111})$ & $0.9377(68)(\bm{123})$ & $1.518(21)$ & $0.940(17)$ & $0.003(22)$ & $-1.162(42)$ \\
 & $2$ & $0.8172(95)(\bm{111})$ & $0.8185(96)(\bm{123})$ & $1.261(16)$ & $0.805(13)$ & $-0.017(14)(\bm{18})$ & $-0.965(29)$ \\
 & $3$ & $0.7207(90)(\bm{111})$ & $0.7228(98)(\bm{123})$ & $1.065(13)$ & $0.7080(97)(\bm{121})$ & $-0.019(14)(\bm{18})$ & $-0.792(25)(\bm{27})$ \\
 & $4$ & $0.627(16)$ & $0.623(19)$ & $0.916(10)(\bm{12})$ & $0.6475(61)(\bm{121})$ & $0.031(25)$ & $-0.627(23)(\bm{27})$ \\
 & $5$ & $0.578(13)$ & $0.577(15)$ & $0.810(12)$ & $0.581(12)$ & $0.004(18)$ & $-0.561(23)(\bm{27})$ \\
 & $6$ & $0.531(13)$ & $0.533(15)$ & $0.723(10)(\bm{12})$ & $0.525(12)$ & $-0.009(17)(\bm{18})$ & $-0.508(29)$ \\
\hline
\multirow{8}{*}{F1M} & $1$ & $0.993(14)(\bm{15})$ & $0.994(14)(\bm{17})$ & $1.742(43)$ & $0.966(23)$ & $-0.035(28)$ & $-1.417(82)$ \\
 & $2$ & $0.888(19)$ & $0.888(20)$ & $1.503(35)$ & $0.885(26)$ & $-0.004(32)$ & $-1.166(60)$ \\
 & $3$ & $0.811(18)$ & $0.813(19)$ & $1.305(28)$ & $0.800(22)$ & $-0.016(29)$ & $-0.982(50)$ \\
 & $4$ & $0.762(11)(\bm{15})$ & $0.765(13)(\bm{17})$ & $1.200(35)$ & $0.741(13)(\bm{16})$ & $-0.029(21)(\bm{23})$ & $-0.919(70)$ \\
 & $5$ & $0.704(11)(\bm{15})$ & $0.707(12)(\bm{17})$ & $1.073(26)(\bm{27})$ & $0.688(15)(\bm{16})$ & $-0.024(20)(\bm{23})$ & $-0.794(50)$ \\
 & $6$ & $0.647(15)$ & $0.649(16)(\bm{17})$ & $0.957(22)(\bm{27})$ & $0.634(17)$ & $-0.019(23)$ & $-0.686(41)(\bm{50})$ \\
 & $8$ & $0.571(15)$ & $0.574(17)$ & $0.800(20)(\bm{27})$ & $0.559(15)(\bm{16})$ & $-0.019(23)$ & $-0.543(37)(\bm{50})$ \\
 & $9$ & $0.532(15)$ & $0.537(18)$ & $0.736(20)(\bm{27})$ & $0.516(13)(\bm{16})$ & $-0.025(23)$ & $-0.512(41)(\bm{50})$ \\
\hline\hline
\end{tabular}
\caption{\label{tab:FF_proton_axial}Like Table~\ref{tab:FF_proton_vector}, but for the axial-vector $\Lambda_b \to p$ form factors.}
\end{table*}

\begin{table*}
\footnotesize\renewcommand{\arraystretch}{1.0}
\begin{tabular}{llcccccc}
\hline\hline
Ensemble & $n$ & $f_+$ & $f_\perp$ & $f_0$ & $f_1^V$ & $f_2^V$ & $f_3^V$ \\
\hline
\multirow{4}{*}{CP} & $1$ & $1.0227(79)$ & $1.431(12)$ & $0.9036(71)$ & $0.9397(74)(\bm{75})$ & $0.3489(55)$ & $-0.0638(98)(\bm{104})$ \\
 & $2$ & $0.9749(77)(\bm{79})$ & $1.368(12)$ & $0.8701(65)(\bm{68})$ & $0.8993(73)(\bm{75})$ & $0.3329(51)$ & $-0.0541(97)(\bm{104})$ \\
 & $3$ & $0.9337(79)$ & $1.312(12)$ & $0.8392(66)(\bm{68})$ & $0.8650(75)$ & $0.3173(52)$ & $-0.050(11)$ \\
 & $4$ & $0.8995(95)$ & $1.249(12)$ & $0.8115(83)$ & $0.8397(93)$ & $0.2910(49)(\bm{51})$ & $-0.058(15)$ \\
\hline
\multirow{13}{*}{C005LV} & $1$ & $1.0501(49)$ & $1.5222(84)$ & $0.9167(61)$ & $0.9579(45)$ & $0.3978(41)$ & $-0.073(10)(\bm{12})$ \\
 & $2$ & $1.0226(41)$ & $1.4852(68)$ & $0.8959(53)(\bm{59})$ & $0.9351(38)$ & $0.3878(32)$ & $-0.0711(94)(\bm{121})$ \\
 & $3$ & $0.9951(40)$ & $1.4482(59)(\bm{63})$ & $0.8735(55)(\bm{59})$ & $0.9121(38)$ & $0.3778(24)(\bm{29})$ & $-0.072(10)(\bm{12})$ \\
 & $4$ & $0.9684(36)(\bm{40})$ & $1.4023(54)(\bm{63})$ & $0.8522(62)$ & $0.8915(34)(\bm{38})$ & $0.3600(23)(\bm{29})$ & $-0.075(12)$ \\
 & $5$ & $0.9436(35)(\bm{40})$ & $1.3705(53)(\bm{63})$ & $0.8327(59)$ & $0.8704(33)(\bm{38})$ & $0.3525(22)(\bm{29})$ & $-0.074(12)$ \\
 & $6$ & $0.9195(34)(\bm{40})$ & $1.3388(52)(\bm{63})$ & $0.8141(58)(\bm{59})$ & $0.8501(32)(\bm{38})$ & $0.3445(22)(\bm{29})$ & $-0.073(12)$ \\
 & $8$ & $0.8744(36)(\bm{40})$ & $1.2739(59)(\bm{63})$ & $0.7808(66)$ & $0.8127(35)(\bm{38})$ & $0.3251(28)(\bm{29})$ & $-0.069(14)$ \\
 & $9$ & $0.8526(39)(\bm{40})$ & $1.2447(61)(\bm{63})$ & $0.7668(67)$ & $0.7942(37)(\bm{38})$ & $0.3175(28)(\bm{29})$ & $-0.061(15)$ \\
 & $10$ & $0.8347(40)$ & $1.2065(63)$ & $0.7557(78)$ & $0.7813(38)$ & $0.2997(29)$ & $-0.059(18)$ \\
 & $11$ & $0.8150(40)$ & $1.1809(65)$ & $0.7427(67)$ & $0.7644(39)$ & $0.2936(31)$ & $-0.051(16)$ \\
 & $12$ & $0.7937(45)$ & $1.1614(76)$ & $0.7269(51)(\bm{59})$ & $0.7446(43)$ & $0.2938(36)$ & $-0.044(11)(\bm{12})$ \\
 & $13$ & $0.7784(46)$ & $1.1300(77)$ & $0.7155(57)(\bm{59})$ & $0.7333(44)$ & $0.2796(37)$ & $-0.045(13)$ \\
 & $14$ & $0.7607(51)$ & $1.1063(87)$ & $0.7025(55)(\bm{59})$ & $0.7180(49)$ & $0.2737(41)$ & $-0.041(12)$ \\
\hline
\multirow{8}{*}{C005} & $1$ & $1.0226(57)$ & $1.4820(87)(\bm{88})$ & $0.9029(48)$ & $0.9356(53)$ & $0.3849(34)(\bm{38})$ & $-0.0591(67)$ \\
 & $2$ & $0.9748(52)(\bm{54})$ & $1.4173(81)(\bm{88})$ & $0.8668(37)(\bm{41})$ & $0.8958(48)(\bm{51})$ & $0.3673(33)(\bm{38})$ & $-0.0550(57)(\bm{66})$ \\
 & $3$ & $0.9295(49)(\bm{54})$ & $1.3543(80)(\bm{88})$ & $0.8321(33)(\bm{41})$ & $0.8580(45)(\bm{51})$ & $0.3496(35)(\bm{38})$ & $-0.0518(58)(\bm{66})$ \\
 & $4$ & $0.8857(50)(\bm{54})$ & $1.2795(83)(\bm{88})$ & $0.8020(33)(\bm{41})$ & $0.8234(46)(\bm{51})$ & $0.3212(36)(\bm{38})$ & $-0.0450(63)(\bm{66})$ \\
 & $5$ & $0.8485(51)(\bm{54})$ & $1.2287(90)$ & $0.7715(37)(\bm{41})$ & $0.7920(47)(\bm{51})$ & $0.3076(41)$ & $-0.0455(65)(\bm{66})$ \\
 & $6$ & $0.8134(58)$ & $1.181(10)$ & $0.7433(46)$ & $0.7623(54)$ & $0.2947(46)$ & $-0.0445(72)$ \\
 & $8$ & $0.7524(79)$ & $1.089(14)$ & $0.6955(71)$ & $0.7116(74)$ & $0.2656(60)$ & $-0.0428(92)$ \\
 & $9$ & $0.7236(85)$ & $1.046(15)$ & $0.6731(79)$ & $0.6872(80)$ & $0.2530(70)$ & $-0.040(10)$ \\
\hline
\multirow{9}{*}{F004} & $1$ & $1.071(11)$ & $1.530(18)$ & $0.9310(36)(\bm{91})$ & $0.982(11)$ & $0.3875(86)$ & $-0.091(18)(\bm{22})$ \\
 & $2$ & $1.021(12)$ & $1.465(23)$ & $0.8922(61)(\bm{91})$ & $0.940(11)$ & $0.371(13)$ & $-0.090(19)(\bm{22})$ \\
 & $3$ & $0.976(12)$ & $1.399(20)$ & $0.8539(83)(\bm{91})$ & $0.903(12)$ & $0.351(11)$ & $-0.097(22)$ \\
 & $4$ & $0.9251(52)(\bm{62})$ & $1.320(10)$ & $0.8170(85)(\bm{91})$ & $0.8610(48)(\bm{60})$ & $0.3241(54)$ & $-0.092(17)(\bm{22})$ \\
 & $5$ & $0.8869(48)(\bm{62})$ & $1.2660(79)(\bm{103})$ & $0.7827(91)$ & $0.8292(45)(\bm{60})$ & $0.3086(35)(\bm{41})$ & $-0.102(19)(\bm{22})$ \\
 & $6$ & $0.8497(39)(\bm{62})$ & $1.2162(63)(\bm{103})$ & $0.746(14)$ & $0.7974(37)(\bm{60})$ & $0.2959(30)(\bm{41})$ & $-0.120(34)$ \\
 & $8$ & $0.7868(51)(\bm{62})$ & $1.1278(76)(\bm{103})$ & $0.701(17)$ & $0.7443(49)(\bm{60})$ & $0.2710(33)(\bm{41})$ & $-0.114(43)$ \\
 & $9$ & $0.7616(62)$ & $1.0925(88)(\bm{103})$ & $0.686(17)$ & $0.7233(60)$ & $0.2609(37)(\bm{41})$ & $-0.104(44)$ \\
 & $10$ & $0.7344(73)$ & $1.048(10)$ & $0.666(17)$ & $0.7008(71)$ & $0.2451(41)$ & $-0.104(47)$ \\
\hline
\multirow{9}{*}{F006} & $1$ & $1.0529(83)$ & $1.519(14)$ & $0.9276(39)(\bm{65})$ & $0.9647(77)$ & $0.3905(74)$ & $-0.067(12)(\bm{14})$ \\
 & $2$ & $1.0030(66)$ & $1.452(15)$ & $0.8884(55)(\bm{65})$ & $0.9230(60)$ & $0.3726(93)$ & $-0.066(11)(\bm{14})$ \\
 & $3$ & $0.9595(52)$ & $1.389(12)$ & $0.8512(65)$ & $0.8874(48)$ & $0.3533(72)$ & $-0.072(14)$ \\
 & $4$ & $0.9170(26)(\bm{41})$ & $1.3181(64)(\bm{78})$ & $0.8192(63)(\bm{65})$ & $0.8536(23)(\bm{39})$ & $0.3271(37)(\bm{39})$ & $-0.072(13)(\bm{14})$ \\
 & $5$ & $0.8805(28)(\bm{41})$ & $1.2690(57)(\bm{78})$ & $0.7891(62)(\bm{65})$ & $0.8229(26)(\bm{39})$ & $0.3141(30)(\bm{39})$ & $-0.075(14)$ \\
 & $6$ & $0.8461(29)(\bm{41})$ & $1.2230(58)(\bm{78})$ & $0.7641(80)$ & $0.7938(27)(\bm{39})$ & $0.3023(31)(\bm{39})$ & $-0.070(19)$ \\
 & $8$ & $0.7856(37)(\bm{41})$ & $1.1361(70)(\bm{78})$ & $0.7198(92)$ & $0.7432(34)(\bm{39})$ & $0.2767(36)(\bm{39})$ & $-0.062(22)$ \\
 & $9$ & $0.7581(41)$ & $1.0998(78)$ & $0.7000(92)$ & $0.7196(39)$ & $0.2677(39)$ & $-0.056(23)$ \\
 & $10$ & $0.7343(53)$ & $1.0543(92)$ & $0.682(11)$ & $0.7009(51)$ & $0.2488(45)$ & $-0.059(27)$ \\
\hline
\multirow{9}{*}{F1M} & $1$ & $1.0811(45)(\bm{106})$ & $1.5179(76)(\bm{147})$ & $0.9520(41)(\bm{98})$ & $0.9924(42)(\bm{104})$ & $0.3722(37)(\bm{69})$ & $-0.0707(57)(\bm{69})$ \\
 & $2$ & $1.0556(42)(\bm{106})$ & $1.4849(71)(\bm{147})$ & $0.9324(39)(\bm{98})$ & $0.9714(39)(\bm{104})$ & $0.3637(35)(\bm{69})$ & $-0.0701(58)(\bm{69})$ \\
 & $3$ & $1.0262(61)(\bm{106})$ & $1.446(10)(\bm{15})$ & $0.9125(45)(\bm{98})$ & $0.9466(57)(\bm{104})$ & $0.3538(46)(\bm{69})$ & $-0.0632(69)$ \\
 & $4$ & $0.991(11)$ & $1.399(15)$ & $0.8820(98)$ & $0.916(10)$ & $0.3418(72)$ & $-0.0654(62)(\bm{69})$ \\
 & $5$ & $0.966(11)$ & $1.367(15)$ & $0.8627(98)$ & $0.895(10)$ & $0.3343(68)(\bm{69})$ & $-0.0637(65)(\bm{69})$ \\
 & $6$ & $0.943(11)$ & $1.337(15)$ & $0.845(10)$ & $0.876(11)$ & $0.3267(69)$ & $-0.0619(70)$ \\
 & $8$ & $0.898(15)$ & $1.272(24)$ & $0.813(15)$ & $0.839(15)$ & $0.307(13)$ & $-0.056(11)$ \\
 & $9$ & $0.880(15)$ & $1.248(23)$ & $0.799(14)$ & $0.824(15)$ & $0.300(13)$ & $-0.056(12)$ \\
 & $10$ & $0.864(17)$ & $1.208(31)$ & $0.789(17)$ & $0.813(17)$ & $0.280(20)$ & $-0.056(12)$ \\
\hline\hline
\end{tabular}
\caption{\label{tab:FF_Lambdac_vector}Like Table~\ref{tab:FF_proton_vector}, but for the vector $\Lambda_b \to \Lambda_c$ form factors.}
\end{table*}

\begin{table*}
\footnotesize\renewcommand{\arraystretch}{1.0}
\begin{tabular}{llcccccc}
\hline\hline
Ensemble & $n$ & $g_+$ & $g_\perp$ & $g_0$ & $f_1^A$ & $f_2^A$ & $f_3^A$ \\
\hline
\multirow{4}{*}{CP} & $1$ & $0.8420(83)$ & $0.8419(84)(\bm{85})$ & $0.9584(91)(\bm{92})$ & $0.8441(95)$ & $0.004(14)$ & $-0.480(25)$ \\
 & $2$ & $0.8070(85)$ & $0.8064(87)$ & $0.9126(93)$ & $0.8132(91)(\bm{93})$ & $0.012(12)(\bm{13})$ & $-0.438(16)(\bm{21})$ \\
 & $3$ & $0.7802(75)(\bm{81})$ & $0.7796(77)(\bm{85})$ & $0.8734(85)(\bm{92})$ & $0.7847(85)(\bm{93})$ & $0.009(11)(\bm{13})$ & $-0.410(18)(\bm{21})$ \\
 & $4$ & $0.7574(80)(\bm{81})$ & $0.7562(85)$ & $0.844(11)$ & $0.763(11)$ & $0.011(19)$ & $-0.395(25)$ \\
\hline
\multirow{13}{*}{C005LV} & $1$ & $0.8523(58)(\bm{70})$ & $0.8523(59)(\bm{85})$ & $0.9801(79)$ & $0.8540(71)$ & $0.003(12)(\bm{16})$ & $-0.544(19)$ \\
 & $2$ & $0.8325(56)(\bm{70})$ & $0.8322(58)(\bm{85})$ & $0.9578(76)$ & $0.8390(66)$ & $0.012(13)(\bm{16})$ & $-0.527(16)(\bm{19})$ \\
 & $3$ & $0.8139(55)(\bm{70})$ & $0.8134(58)(\bm{85})$ & $0.9322(74)$ & $0.8196(64)$ & $0.011(13)(\bm{16})$ & $-0.513(22)$ \\
 & $4$ & $0.7963(60)(\bm{70})$ & $0.7959(65)(\bm{85})$ & $0.9094(78)$ & $0.8000(64)$ & $0.007(14)(\bm{16})$ & $-0.512(29)$ \\
 & $5$ & $0.7731(73)$ & $0.7712(82)(\bm{85})$ & $0.8842(49)(\bm{61})$ & $0.7861(47)(\bm{61})$ & $0.026(15)(\bm{16})$ & $-0.4729(68)(\bm{186})$ \\
 & $6$ & $0.7564(70)$ & $0.7540(81)(\bm{85})$ & $0.8614(48)(\bm{61})$ & $0.7693(47)(\bm{61})$ & $0.026(15)(\bm{16})$ & $-0.4573(66)(\bm{186})$ \\
 & $8$ & $0.7259(70)$ & $0.7227(85)$ & $0.8194(49)(\bm{61})$ & $0.7382(49)(\bm{61})$ & $0.027(16)$ & $-0.4283(59)(\bm{186})$ \\
 & $9$ & $0.7122(70)$ & $0.7091(87)$ & $0.7993(51)(\bm{61})$ & $0.7228(51)(\bm{61})$ & $0.024(16)$ & $-0.4159(58)(\bm{186})$ \\
 & $10$ & $0.7051(71)$ & $0.7021(91)$ & $0.7829(55)(\bm{61})$ & $0.7141(55)(\bm{61})$ & $0.021(17)$ & $-0.386(21)$ \\
 & $11$ & $0.6921(72)$ & $0.6889(95)$ & $0.7649(54)(\bm{61})$ & $0.7005(54)(\bm{61})$ & $0.020(18)$ & $-0.373(18)(\bm{19})$ \\
 & $12$ & $0.6782(75)$ & $0.676(10)$ & $0.7452(62)$ & $0.6831(65)$ & $0.012(20)$ & $-0.372(24)$ \\
 & $13$ & $0.6696(77)$ & $0.667(10)$ & $0.7318(61)$ & $0.6750(61)$ & $0.014(19)$ & $-0.352(21)$ \\
 & $14$ & $0.6594(76)$ & $0.658(11)$ & $0.7153(64)$ & $0.6626(64)$ & $0.008(20)$ & $-0.338(21)$ \\
\hline
\multirow{8}{*}{C005} & $1$ & $0.8319(98)$ & $0.831(10)(\bm{11})$ & $0.9622(37)$ & $0.8408(31)$ & $0.016(18)(\bm{19})$ & $-0.537(14)$ \\
 & $2$ & $0.8006(93)$ & $0.799(10)(\bm{11})$ & $0.9197(25)(\bm{30})$ & $0.8137(22)(\bm{31})$ & $0.025(17)(\bm{19})$ & $-0.4927(65)(\bm{83})$ \\
 & $3$ & $0.7697(80)(\bm{93})$ & $0.7672(92)(\bm{112})$ & $0.8802(20)(\bm{30})$ & $0.7856(18)(\bm{31})$ & $0.032(16)(\bm{19})$ & $-0.4624(48)(\bm{83})$ \\
 & $4$ & $0.7460(87)(\bm{93})$ & $0.744(11)$ & $0.8414(30)$ & $0.7541(34)$ & $0.017(19)$ & $-0.450(11)$ \\
 & $5$ & $0.7221(93)$ & $0.720(12)$ & $0.8075(29)(\bm{30})$ & $0.7300(30)(\bm{31})$ & $0.018(20)$ & $-0.4219(75)(\bm{83})$ \\
 & $6$ & $0.7018(87)(\bm{93})$ & $0.700(12)$ & $0.7756(26)(\bm{30})$ & $0.7070(27)(\bm{31})$ & $0.012(20)$ & $-0.3958(54)(\bm{83})$ \\
 & $8$ & $0.644(19)$ & $0.646(20)$ & $0.696(19)$ & $0.642(19)$ & $-0.008(21)$ & $-0.3574(91)$ \\
 & $9$ & $0.624(24)$ & $0.625(25)$ & $0.667(23)$ & $0.622(24)$ & $-0.006(20)$ & $-0.315(80)$ \\
\hline
\multirow{9}{*}{F004} & $1$ & $0.8589(28)(\bm{73})$ & $0.8588(29)(\bm{93})$ & $0.9862(68)(\bm{71})$ & $0.8622(66)(\bm{68})$ & $0.006(11)(\bm{16})$ & $-0.539(14)$ \\
 & $2$ & $0.8257(41)(\bm{73})$ & $0.8252(41)(\bm{93})$ & $0.9423(77)$ & $0.8308(73)$ & $0.010(11)(\bm{16})$ & $-0.509(11)$ \\
 & $3$ & $0.7912(58)(\bm{73})$ & $0.7900(61)(\bm{93})$ & $0.8990(71)$ & $0.7982(68)$ & $0.014(11)(\bm{16})$ & $-0.484(12)$ \\
 & $4$ & $0.7566(75)$ & $0.7543(90)(\bm{93})$ & $0.8576(41)(\bm{71})$ & $0.7668(35)(\bm{68})$ & $0.021(15)(\bm{16})$ & $-0.459(11)$ \\
 & $5$ & $0.7252(73)$ & $0.7200(93)$ & $0.8247(36)(\bm{71})$ & $0.7430(30)(\bm{68})$ & $0.039(16)$ & $-0.4365(91)(\bm{109})$ \\
 & $6$ & $0.7024(70)(\bm{73})$ & $0.6958(93)$ & $0.7943(39)(\bm{71})$ & $0.7205(33)(\bm{68})$ & $0.042(16)$ & $-0.417(10)(\bm{11})$ \\
 & $8$ & $0.648(14)$ & $0.635(17)$ & $0.729(13)$ & $0.671(13)$ & $0.060(24)$ & $-0.376(10)(\bm{11})$ \\
 & $9$ & $0.636(15)$ & $0.623(19)$ & $0.709(12)$ & $0.656(12)$ & $0.055(28)$ & $-0.366(21)$ \\
 & $10$ & $0.611(20)$ & $0.600(24)$ & $0.673(19)$ & $0.626(19)$ & $0.045(32)$ & $-0.338(11)$ \\
\hline
\multirow{9}{*}{F006} & $1$ & $0.8548(35)(\bm{64})$ & $0.8550(35)(\bm{82})$ & $0.9741(63)$ & $0.8524(59)$ & $-0.0044(84)(\bm{142})$ & $-0.539(12)$ \\
 & $2$ & $0.8209(44)(\bm{64})$ & $0.8211(45)(\bm{82})$ & $0.9300(62)$ & $0.8193(58)$ & $-0.0031(76)(\bm{142})$ & $-0.5151(87)(\bm{90})$ \\
 & $3$ & $0.7874(46)(\bm{64})$ & $0.7872(51)(\bm{82})$ & $0.8886(35)(\bm{62})$ & $0.7883(33)(\bm{58})$ & $0.0019(88)(\bm{142})$ & $-0.491(10)$ \\
 & $4$ & $0.7551(67)$ & $0.7535(82)$ & $0.8516(25)(\bm{62})$ & $0.7625(21)(\bm{58})$ & $0.016(14)$ & $-0.4600(85)(\bm{90})$ \\
 & $5$ & $0.7252(64)$ & $0.7214(82)$ & $0.8192(29)(\bm{62})$ & $0.7384(28)(\bm{58})$ & $0.029(14)$ & $-0.4408(75)(\bm{90})$ \\
 & $6$ & $0.7029(61)(\bm{64})$ & $0.6983(80)(\bm{82})$ & $0.7886(33)(\bm{62})$ & $0.7155(34)(\bm{58})$ & $0.030(14)$ & $-0.4222(89)(\bm{90})$ \\
 & $8$ & $0.6626(75)$ & $0.6573(98)$ & $0.7307(63)$ & $0.6724(62)$ & $0.026(16)$ & $-0.3801(92)$ \\
 & $9$ & $0.6443(91)$ & $0.640(12)$ & $0.7043(81)$ & $0.6510(83)$ & $0.019(19)$ & $-0.371(24)$ \\
 & $10$ & $0.6305(85)$ & $0.626(12)$ & $0.6824(67)$ & $0.6370(66)$ & $0.020(20)$ & $-0.3382(90)$ \\
\hline
\multirow{9}{*}{F1M} & $1$ & $0.8697(50)(\bm{109})$ & $0.8697(51)(\bm{109})$ & $1.0013(46)(\bm{117})$ & $0.8689(54)(\bm{115})$ & $-0.0014(66)(\bm{67})$ & $-0.556(17)$ \\
 & $2$ & $0.8508(55)(\bm{109})$ & $0.8508(55)(\bm{109})$ & $0.9764(54)(\bm{117})$ & $0.8520(57)(\bm{115})$ & $0.0020(58)(\bm{67})$ & $-0.537(14)$ \\
 & $3$ & $0.8336(56)(\bm{109})$ & $0.8334(56)(\bm{109})$ & $0.9538(54)(\bm{117})$ & $0.8354(61)(\bm{115})$ & $0.0033(62)(\bm{67})$ & $-0.526(19)$ \\
 & $4$ & $0.8136(82)(\bm{109})$ & $0.8140(81)(\bm{109})$ & $0.9303(64)(\bm{117})$ & $0.8104(97)(\bm{115})$ & $-0.0062(67)$ & $-0.549(44)$ \\
 & $5$ & $0.786(11)$ & $0.786(11)$ & $0.888(12)$ & $0.783(12)$ & $-0.0042(67)$ & $-0.4914(70)(\bm{77})$ \\
 & $6$ & $0.771(11)$ & $0.771(11)$ & $0.868(12)$ & $0.770(12)$ & $-0.0025(73)$ & $-0.4762(61)(\bm{77})$ \\
 & $8$ & $0.743(12)$ & $0.743(12)$ & $0.829(13)$ & $0.742(12)$ & $-0.0027(87)$ & $-0.4517(59)(\bm{77})$ \\
 & $9$ & $0.730(12)$ & $0.730(12)$ & $0.811(13)$ & $0.728(13)$ & $-0.003(10)$ & $-0.4390(56)(\bm{77})$ \\
 & $10$ & $0.718(13)$ & $0.719(13)$ & $0.792(13)$ & $0.714(13)$ & $-0.0078(85)$ & $-0.4312(77)$ \\
\hline\hline
\end{tabular}
\caption{\label{tab:FF_Lambdac_axial}Like Table~\ref{tab:FF_proton_vector}, but for the axial-vector $\Lambda_b \to \Lambda_c$ form factors.}
\end{table*}

\FloatBarrier

\providecommand{\href}[2]{#2}\begingroup\raggedright\endgroup

\end{document}